\documentclass[5p,times]{elsarticle}

\usepackage{amsmath,amssymb,bm}
\usepackage{graphicx}
\usepackage{tikz}
\usepackage{placeins}
\usetikzlibrary{positioning,arrows.meta,calc}
\usepackage{xcolor}
\usepackage{multirow}
\usepackage{colortbl}
\definecolor{maroon}{RGB}{128,0,0}
\usepackage[colorlinks=true,linkcolor=blue,urlcolor=blue,citecolor=maroon]{hyperref}
\usepackage[normalem]{ulem}
\usepackage{verbatim}

\newcommand{\E}{\mathbb{E}}
\newcommand{\Cov}{\operatorname{Cov}}
\newcommand{\Var}{\operatorname{Var}}

\makeatletter
\renewcommand\paragraph{\@startsection{paragraph}{4}{\z@}{1.2ex plus .4ex}{-0.8em}{\normalfont\normalsize\bfseries}}
\makeatother

\allowdisplaybreaks
\usepackage{placeins}
\begin{document}
\setcitestyle{numbers,square,comma,sort&compress}

\begin{frontmatter}

\title{A General Signal-Agnostic Test for Narrow Signals on Unknown Backgrounds}

\author[a,b]{Sutirtha Mukherjee}
\ead{sutirtham@tifrh.res.in}
\ead{25f3005339@ds.study.iitm.ac.in}
\author[c]{Allen Caldwell}
\ead{caldwell@mpp.mpg.de}

\address[a]{Tata Institute of Fundamental Research (TIFR), Hyderabad, India}
\address[b]{Indian Institute of Technology (IIT) Madras, India}
\address[c]{Max Planck Institute for Physics (Werner-Heisenberg-Institut), Garching b. München, Germany }

\begin{abstract}
We present a general method for searching for narrow spectral signals (strictly positive), which appear as a small excess on a large but slowly varying background of unknown shape. The background is assumed to have Gaussian noise fluctuations which are known, or, if unknown, to be constant or have at most a linear dependence on the background amplitude. For the test, we use the runs statistic SQUARES which is applied
 when the background has been removed by a smoothing filter. Since the correlation that such a filter introduces between neighbouring bins is determined by the filter alone, it can be removed 
 in Fourier space, up to a threshold that regularises the modes suppressed by the filter. 
 
 The resulting frequentist test requires neither a line shape nor a background model. We apply it to simulated data from the planned dielectric axion haloscope MADMAX .
\end{abstract}

\begin{keyword}
axions \sep haloscope \sep bump hunt \sep runs statistic \sep background subtraction \sep whitening \sep frequentist statistics
\end{keyword}

\end{frontmatter}


\section{Introduction}
\label{sec:intro}

In this paper, we
present a general method for searching for narrow spectral signals (strictly positive in this application), which appear as a small excess on a large but slowly varying background of unknown shape. We assume that the data is in the form of an ordered sequence of real numbers with equal spacing and with independent Gaussian noise fluctuations on top of the background (and signal). The standard deviations ($\sigma$) of the background fluctuations are assumed initially known or, if unknown, constant or at most linearly dependent on the background amplitude, as is the case in radiometer settings. 
  Our goal is to achieve an easily interpretable result, characterized by a flat p-value distribution in the absence of a signal and a peaked distribution when a signal is present
allowing for straightforward frequentist error rate calculations.
Because the smoothing procedure used to determine and remove the background introduces correlations among the initially uncorrelated data, we remove these prior to statistical testing.

  We employ the run statistic SQUARES for our signal search. The SQUARES statistic~\citep{Beaujean2011,Beaujean2018} needs no line shape, but it assumes that the background is known and centered around zero and that the fluctuations in different bins are independent and identically distributed (i.i.d.) and with known $\sigma$. When the background and noise level have to be estimated from the same spectrum, the conditions for use of the SQUARES statistic must first be set. Three issues appear. First, when the noise amplitude is dependent upon background amplitude as in realistic cases, the noise itself mixes different frequency scales, and correcting for the filter alone is no longer enough. 
Second, the filter correlates neighbouring bins, and the test no longer has the false-positive rate it claims, even without a signal. 
Third, the filter removes the slowly varying part of the spectrum completely, and acts to reduce the signal amplitude. We address these points as follows;

\paragraph*{First:} We estimate the noise level from the data and divide the raw spectrum bin-by-bin by the standard deviation of the noise extracted for that bin. This normalizes the fluctuations to unit standard deviation. The Fourier modes are then divided by the transfer function of the filter.  
\paragraph*{Second:} We remove the filter-induced correlation in Fourier space; the filter acts on each Fourier mode separately, so for constant noise the Fourier modes of the residual are uncorrelated, and dividing each mode by the known filter response removes the correlation. 
\paragraph*{Third:} We discard the low-frequency Fourier modes, which represent the slowly varying background and have already been suppressed by the filter, by imposing a threshold fixed by the filter alone. We investigate further whether this threshold is adequate for the different noise models in our study.
\paragraph*{Fourth:} The removal of low-frequency modes can affect the corrected residual behavior near the ends of the spectrum.  We remove this boundary effect using a procedure based on singular-value decomposition.  This is applied after whitening but before calculation of the test statistic.

In this way the filter-induced correlation is removed from the data on every Fourier mode that the filter retains, exactly for constant noise and up to the accuracy of the estimated noise level otherwise. The method applies to any linear filter and to noise that varies linearly with the background, and it needs no line shape. Once the data are normalized and whitened, the SQUARES statistics is used to evaluate consistency with a null (background only) hypothesis and an analytically known distribution of the statistic is used to calculate a $p$-value. The analysis is fully frequentist: the false-positive rate is fixed by construction, and no prior on the signal or the background is needed.

We have developed and tested our analysis strategy in the context of an axion search experiment, MADMAX.
The axion, introduced to solve the strong CP problem~\citep{PQ1977,Weinberg1978,Wilczek1978}, is one of the best-motivated dark matter candidates. MADMAX searches for the QCD motivated axion with a dielectric haloscope~\citep{Caldwell2017,MADMAX2019}.
First results based on prototypes have recently been published~\citep{MADMAX2025,MADMAX:2024jnp}.
 With current background levels in MADMAX, an axion would appear as a narrow excess with amplitude several orders of magnitude below a large, smooth, and unknown background. Its line shape has significant uncertainty: it depends on how dark matter moves through our Galaxy; it may change with time, for example, through the motion of the Earth or local substructure in the halo~\citep{Foster2018}. The expected signal strength is also unknown and depends on a combination of several factors: the density of the source, possibly varying in time, its coupling to photons in the magnetic field and possibly other factors.

\section{Methodology}
\label{sec:method}

\subsection{\textbf{The SQUARES statistic}}

\label{sec:squares}

The SQUARES statistic is part of the RunStatistics.jl package~\citep{runstats}. It is a test statistic based on runs of deviations from a baseline expectation and assumes Gaussian distributed fluctuations of the data. It supplements the classic $\chi^2$ test which ignores the ordering of observations and provides sensitivity to local deviations from expectations. The exact distribution of the statistic in the non-parametric case is derived and an algorithm to compute $p$-values is presented in~\citep{Beaujean2011}. Its application to long sequences of data, as will be the case for MADMAX, is described in~\citep{Beaujean2018}.

Specifically we assume there are $N$ observations $x_i$ and the index $i$ provides an ordering for the data. We assume the observations independently follow a Gaussian or Normal distribution
\begin{equation}
x_i\sim\mathcal N(b_i,\sigma_i),
\label{eq:gauss}
\end{equation}
where the expectation $b_i$ and the standard deviation $\sigma_i$ are known for every $i$. In the MADMAX analyses to date, the $b_i$ are determined using a Savitzky--Golay filter~\citep{SG1964} as the shape of the background is not known. The runs statistic does not require a signal model and does not rely on asymptotic normality of the likelihood~\citep{Cowan2011}, but assumes the background is known exactly.

Consider the sequence of $L$ observations as consisting of success and failure runs, where the observation $i$ is a success if it is above the background expectation, $x_i\geq b_i$. The runs statistic $T$ is defined as the largest value of $\chi^2$ for any success run,
\begin{equation}
T\equiv\max_R\sum_{i\in R}\left(\frac{x_i-b_i}{\sigma_i}\right)^2,
\label{eq:T}
\end{equation}
where $R$ represents the set of indices in an individual success run. Using the cumulative $F(T\,|\,L)$, the $p$ value is the tail-area probability to find $T$ larger than the observed value $T_{\rm obs}$,
\begin{equation}
p\equiv1-F(T_{\rm obs}\,|\,L).
\label{eq:p}
\end{equation}

\subsection{\textbf{Background filters correlate neighbouring bins} }

\label{sec:filters}

The measured spectrum is $\mathbf x=\mathbf b+\mathbf n$, where in each bin $i$, $x_i=b_i+n_i$ is the sum of the smooth background $b_i$ and the noise $n_i$, with $\E[n_i]=0$ and variance $\sigma_i^2$. In the MADMAX experiment, the bins are in frequency. The background is estimated by a linear smoother $S$, and we intend to apply the runs test to the residual $\mathbf r=G\mathbf x$ with $G=I-S$.

\begin{figure}[t]
\centering
\includegraphics[width=0.88\columnwidth]{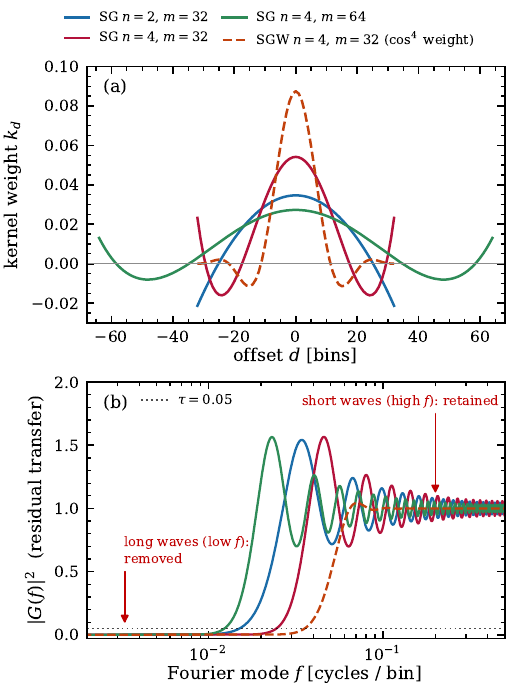}
\caption{(a) Smoothing kernels of the SG filter for $(n,m)=(2,32)$, $(4,32)$ and $(4,64)$ and of the SG filter with $\cos^4$ fitting weights (SGW, $n=4$, $m=32$)~\citep{Schmid2022}. (b) Residual transfer functions $|G(f)|^2=|1-S(f)|^2$, with $|G(f)|^2=0.05$ marked by the dotted line. The filter removes low frequencies and keeps high frequencies. Its cut-off moves to lower $f$ for larger $m$ and lower $n$, and SGW suppresses the ripples above the cut-off.}
\label{fig:filter}
\end{figure}

For this study, we use the Savitzky--Golay filter (SG)~\citep{SG1964}, which fits a polynomial in a sliding window. Its kernel and residual transfer function are shown in Fig.~\ref{fig:filter} for three combinations of the degree $n$ and the half-width $m$, together with the SG filter with fitting weights (SGW)~\citep{Schmid2022}.

Even without background and taking fixed variance $\sigma^2$, the residual noise has the covariance
\begin{equation}
\Cov(\mathbf r)=\sigma^2GG^{\top}\neq\sigma^2 I .
\label{eq:covr}
\end{equation}
Because $G$ is a high-pass filter, neighbouring residuals are negatively correlated. Negative correlation introduces additional sign changes, so the success runs become shorter, the statistic $T$ of Eq.~(\ref{eq:T}) becomes smaller, and the $p$ values pile up towards $1.0$ if the analytic distribution of the SQUARES statistic is used: the test is no longer calibrated. For a test on the total power in a few bins, a single factor on the noise level would correct this; the runs statistic, however, depends on the sign pattern itself, so the correlation has to be removed. This correlation depends only on the filter and on $\sigma$, not on the unknown background, and can therefore be removed even analytically, as we discuss below.

\subsection{\textbf{Going to the Fourier space:}}
\label{sec:fourier}
\subsubsection{\textbf{Whitening for homoscedastic noise}}
To decorrelate the residual one needs the inverse square root of its covariance (\ref{eq:covr}), an $N\times N$ matrix. In bin space this is expensive. Moreover, it is numerically unstable as some eigenvalues of the covariance matrix are close to zero as the filter removes the slowly varying background. Using the notation $f$ to represent a Fourier mode, where $f=0,\ldots, N-1$ where $N$ is the total number of bins being analyzed, the factor we need to whiten the filtered data is $1/(\sigma|G(f)|)$. This factor amplifies the low frequency bins and any error on the eigenvalues will generate large spurious signals. Going to Fourier space allows to mitigate this effect. Away from the edges, $G$ applies the same kernel at every position, $G_{ij}=g_{i-j}$; each row of its matrix is the row above shifted by one place. With periodic boundary conditions this shift is cyclic, $G_{ij}=g_{(i-j)\bmod N}$, and $G$ is a circulant matrix. Every circulant matrix is diagonalised exactly by the unitary discrete Fourier transform $F$~\citep{Gray2006},\footnote{A circulant matrix is a polynomial in the cyclic shift matrix $P$, $(P\mathbf v)_i=v_{i-1}$: $G=\sum_dg_dP^d$. The Fourier vectors $e_f(j)=N^{-1/2}e^{2\pi\mathrm{i}fj/N}$ are eigenvectors of $P$, $Pe_f=e^{-2\pi\mathrm{i}f/N}e_f$, and therefore of every polynomial in $P$: $Ge_f=G(f)\,e_f$ with $G(f)=\sum_dg_d\,e^{-2\pi\mathrm{i}fd/N}$, the DFT of the kernel. Since the $e_f$ are the columns of $F^\dagger$, $G=F^\dagger\mathrm{diag}\big(G(f)\big)F$.} $G=F^\dagger\mathrm{diag}\big(G(f)\big)F$, so each Fourier mode passes through the filter unchanged except for multiplication by the transfer function $G(f)$. The Fourier transform of a vector $\bm v$ in bin space is denoted by a tilde,
\begin{equation}
\tilde v(f)=(F\bm v)(f)=\frac{1}{\sqrt N}\sum_{j=0}^{N-1} v_j\,e^{-2\pi\mathrm{i}fj/N},\qquad f=0,\dots,N-1,
\label{C8}
\end{equation}
and $(FG\bm v)(f)=G(f)\tilde v(f)$; with periodic boundaries this holds exactly, otherwise it holds approximately for the interior bins. For homoscedastic noise, i.e.\ noise with the same variance $\sigma^2$ in every bin, $\Cov(\mathbf n)=\sigma^2I$ is also diagonal in Fourier space, and the covariance of the residual becomes
\begin{equation}
\Cov(\mathbf r)=F^\dagger\mathrm{diag}\big(\sigma^2|G(f)|^2\big)F .
\label{eq:covF}
\end{equation}
Different modes are uncorrelated, and the inverse square root is simply $1/(\sigma|G(f)|)$, mode by mode. We therefore divide each Fourier mode of the residual vector, $\tilde r(f)$, by $\sigma|G(f)|$, retaining only the modes that the filter transmits,
\begin{equation}
\begin{gathered}
\tilde c(f)=\frac{\tilde r(f)}{\sigma\,|G(f)|},\qquad f\in\mathcal M,\\
\mathcal M=\Big\{f:\ |G(f)|^2\geq\tau\max_{f'}|G(f')|^2\Big\},
\end{gathered}
\label{eq:whiten}
\end{equation}
and transform back to the original bin space. The operator $P_{\mathcal M}$ keeps the Fourier modes in $\mathcal M$ and sets the discarded ones to zero, $(P_{\mathcal M}\tilde{\bm v})(f)=\tilde v(f)$ for $f\in\mathcal M$ and 0 otherwise. In matrix form,
\begin{equation}
\begin{gathered}
P_{\mathcal M}=\mathrm{diag}\big(\chi_{\mathcal M}(f)\big),\qquad \chi_{\mathcal M}(f)=\begin{cases}1,& f\in\mathcal M,\\ 0,& f\notin\mathcal M,\end{cases}\\
Q_{\mathcal M}\equiv F^\dagger P_{\mathcal M}F,\qquad Q_{\mathcal M}^2=Q_{\mathcal M}=Q_{\mathcal M}^\dagger ,
\end{gathered}
\label{eq:PM}
\end{equation}
i.e.\ $P_{\mathcal M}$ is the identity with zeros on the diagonal at the discarded modes, and $Q_{\mathcal M}$ is the same projection written in bin space, a circulant $N\times N$ matrix. Writing $G(f)=|G(f)|e^{i\theta(f)}$, the phase only rotates each coefficient, and white Fourier noise is invariant under such a rotation, so without signal the retained coefficients are independent unit Gaussians. The threshold $\tau$ removes the low-frequency band, where $|G(f)|\approx0$. With $\mathbf r=G\mathbf b+G\mathbf n$, Eq.~(\ref{eq:whiten}) gives on each mode
\begin{equation}
\tilde c(f)=\frac{G(f)\big[\tilde b(f)+\tilde n(f)\big]}{\sigma|G(f)|}=e^{\mathrm{i}\theta(f)}\,\frac{\tilde b(f)+\tilde n(f)}{\sigma}.
\label{eq:cleak}
\end{equation}
The division by $|G(f)|$ undoes the suppression of the background by the filter as well as that of the noise: on every retained mode the whitened spectrum contains the full background $\tilde b(f)/\sigma$, not the filtered $G(f)\tilde b(f)/\sigma$. The background is concentrated at low frequencies, where $|G(f)|\approx0$; on these modes the inversion would restore it and would amplify everything in $\tilde r(f)$ that is not exactly proportional to $G(f)$, for example the contribution $\tilde e(f)$ of the edge bins, where $G$ is not circulant:
\begin{equation}
\tilde c(f)=e^{\mathrm{i}\theta(f)}\frac{\tilde b(f)+\tilde n(f)}{\sigma}+\frac{\tilde e(f)}{\sigma|G(f)|}.
\label{eq:d1}
\end{equation}
Every smoother has unit gain at zero frequency, $G(0)=0$, and for the SG filter $|G(f)|^2\propto f^{2p_*}$ as $f\to0$, with $p_*=n+2$ for even degree $n$ (derived in \ref{app:tol}), so $\tilde e(f)$ is amplified by $1/|G(f)|\propto f^{-p_*}$. The threshold $\tau$ removes these modes and its dependence on the filter is quantified in Sec.~\ref{sec:res_corr}. The retained fraction is $\kappa=|\mathcal M|/N$. A narrow line consists mostly of high-frequency modes and is hardly affected by the cut.

\subsection{\textbf{Whitening for heteroscedastic noise}}
\label{sec:hetero}

For heteroscedastic noise, the noise covariance $\Cov(\mathbf n)=\mathrm{diag}(\sigma_i^2)$ is not proportional to the identity, and it is therefore not diagonal in Fourier space. The covariance of the residual, $\Cov(\mathbf r)=G\,\mathrm{diag}(\sigma_i^2)\,G^{\rm T}$, couples different Fourier modes, and dividing each mode by $\sigma|G(f)|$ with a single $\sigma$, as in Eq.~(\ref{eq:whiten}), no longer gives unit Gaussians. Without background, the whitened spectrum is the noise with the discarded modes removed, divided by $\sigma$; its variance in bin $i$ is approximately $\sigma_i^2/\sigma^2$ and follows the background along the spectrum, so no single $\sigma$ normalises every bin. A test that assumes unit Gaussians in every bin is then not calibrated: the excursions are too large where $\sigma_i>\sigma$ and too small where $\sigma_i<\sigma$.

\subsubsection{\textbf{Why per-bin normalisation alone is not enough}}

Dividing each bin by its own noise level, $x_i/\sigma_i$, makes the noise homoscedastic with unit variance, and the Fourier whitening of Sec.~\ref{sec:fourier} then applies again. The normalisation, however, breaks the circulant structure of the filter. On the normalised spectrum the residual operator is $G'=DGD^{-1}$ with $D=\mathrm{diag}(\sigma_i^{-1})$, whose element $G'_{ij}=g_{i-j}\,\sigma_j/\sigma_i$ depends on the position and not only on $i-j$, so $G'$ is not circulant and $F$ does not diagonalise it. The inversion in Fourier space is therefore done with the original circulant and the result is multiplied by $D$ afterwards (Sec.~\ref{sec:whiten}). The noise level $\sigma_i$ is not known, however, and has to be estimated from the original spectrum.

\subsubsection{\textbf{Heteroscedastic noise-variance estimation from one spectrum}}
\label{sec:sigma}

In bin $i$ of the spectrum to be analyzed, we have,
\begin{equation}
\begin{gathered}
x_i=b_i+n_i,\qquad \E[n_i]=0,\\
\E[n_in_j]=\sigma_i^2\delta_{ij},\qquad \sigma_i=\sigma_0+b_i\sigma_1 ,
\end{gathered}
\label{C1}
\end{equation}
where the $n_i$ are taken to be independent Gaussian variables. Our goal is to turn the background-subtracted residual $\mathbf r$ into a whitened spectrum $\bm c$ that is i.i.d.\ without signal. The background is estimated by the smoother $S$, and the residual is
\begin{equation}
\widehat{\mathbf b}=S\mathbf x, \qquad G\equiv I-S,\qquad \mathbf r=\mathbf x-\widehat{\mathbf b}=G\mathbf x ,
\label{C2}
\end{equation}
where the hat denotes an estimated quantity, $\widehat b_i=\sum_jS_{ij}x_j$ is the fitted background in bin $i$ and $S_{ij}$ is the weight of the raw value $x_j$ in $\widehat b_i$. The smoother is assumed to remove the background and the background to vary slowly within the filter window,
\begin{equation}
G\mathbf b\simeq 0,\qquad b_j\simeq b_i\ \ \text{for } G_{ij}\neq0,\qquad \widehat b_i\simeq b_i ,
\label{C3}
\end{equation}
and, away from the edges, $G$ applies the same kernel $g$ in every bin. With $d=i-j$ the offset between bins $i$ and $j$, which ranges from $-m$ to $m$ for a window of $2m+1$ bins,
\begin{equation}
\begin{gathered}
G_{ij}=g_{i-j}\quad\text{(shift-invariant/interior bins)},\\
q\equiv\sum_j G_{ij}^2=\sum_d g_d^2=\|g\|_2^2 ,
\end{gathered}
\label{C4}
\end{equation}
where $q$ is the fraction of the noise variance that passes the residual filter. Under the conditions (\ref{C1})--(\ref{C4}) the expected squared residual is $\E[r_i^2\mid\widehat b_i]\simeq q\,(\sigma_0+\sigma_1\widehat b_i)^2$, derived in \ref{app:sigma}; the tolerance of the local-smoothness condition $b_j\simeq b_i$ in (\ref{C3}) is quantified in \ref{app:tol}.

We want to normalize the bin residual noise to proceed. To achieve this, we need to extract the parameters $\sigma_0, \sigma_1 $ from the spectrum so that 
\begin{equation}
r_i^2=q\,(\sigma_0+\sigma_1\widehat b_i)^2+\varepsilon_i,\qquad \E[\varepsilon_i\mid\widehat b_i]\simeq0 .
\label{eq:s5}
\end{equation}
The two global parameters can be obtained by a least squares evaluation over all bins,
\begin{equation}
(\widehat\sigma_0,\widehat\sigma_1)=\arg\min_{\sigma_0,\sigma_1}\sum_i\Big[r_i^2-q\,(\sigma_0+\sigma_1\widehat b_i)^2\Big]^2 ,
\label{eq:s6}
\end{equation}
and the noise level in each bin follows from the local fitted background,
\begin{equation}
\widehat\sigma_i=\widehat\sigma_0+\widehat b_i\,\widehat\sigma_1 .
\label{eq:s8}
\end{equation}
 In practice we obtain $\widehat\sigma_0$ and $\widehat\sigma_1$ with the windowed procedure. The spectrum is split into windows of $W$ bins, and a quadratic is fitted to $x_i$ in each window $w$. The local scatter is
\begin{equation}
\widehat\sigma_w=\Big[\frac{1}{W-3}\sum_{i\in w}(x_i-\widehat x_i)^2\Big]^{1/2},
\label{eq:s7}
\end{equation}
where $W-3$ is the number of degrees of freedom left after fitting the three coefficients of the quadratic, so that $\widehat\sigma_w^2$ is an unbiased estimate of the variance in the window. The local level is the mean fitted value $\langle b\rangle_w$, and a straight line $\widehat\sigma_w=\widehat\sigma_0+\widehat\sigma_1\langle b\rangle_w$ through all windows gives the two global parameters; $\widehat\sigma_i$ then follows from Eq.~(\ref{eq:s8}). The choice of window length $W$ is also validated in later section. The background must be well described by a quadratic within one window, which favours a short window, while the statistical error of each local scatter, $\simeq\widehat\sigma_w/\sqrt{2(W-3)}$, favours a long one. Sec.~\ref{sec:res_sigma} compares $W=96$ and $W=256$ with the fit of Eq.~(\ref{eq:s6}) on all bins.

\begin{figure}[t]
\centering
\includegraphics[width=\columnwidth]{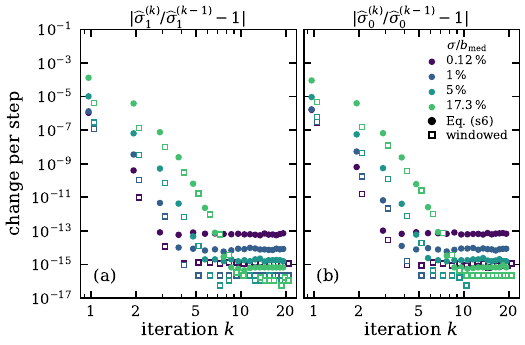}
\caption{Convergence of the iterative noise estimate for heteroscedastic noise at the four noise levels, for SG ($n=4$, $m=64$) and 100 spectra per level. The panels show the median change per step of (a) $\widehat\sigma_1^{(k)}$ and (b) $\widehat\sigma_0^{(k)}$ for Eq.~(\ref{eq:s6}) (filled circles) and for the windowed fit with $W=96$ (open squares).}
\label{fig:iter}
\end{figure}

\paragraph*{Iterative estimate:} The SG smoother $S$ is itself a least-squares fit in which all bins of the window carry the same weight, i.e.\ it assumes a constant noise level within the window. Since the fitted noise level varies from bin to bin, $S$ and the noise parameters are determined iteratively. (i) For $k=0$ the unweighted $S^{(0)}=S$ is applied to the raw spectrum, and $\widehat\sigma_0^{(0)}$ and $\widehat\sigma_1^{(0)}$ are fitted. (ii) $S^{(k+1)}$ is the SG filter with the weights $w_i=1/(\widehat\sigma_i^{(k)})^2$, $\widehat\sigma_i^{(k)}=\widehat\sigma_0^{(k)}+\widehat\sigma_1^{(k)}\widehat b_i^{(k)}$; for the windowed fit, the quadratic fit in each window is weighted in the same way. (iii) $\widehat\sigma_0^{(k+1)}$ and $\widehat\sigma_1^{(k+1)}$ are fitted again, and steps (ii) and (iii) are repeated until they no longer change. The converged $\widehat\sigma_i^{(\infty)}$ are used for the pre-normalisation of Sec.~\ref{sec:whiten}, while the whitening uses the transfer function $G(f)$ of the unweighted filter, since the weighted filter is not shift-invariant. Figure~\ref{fig:iter} shows the iteration for both estimators, Eq.~(\ref{eq:s6}) and the windowed fit: the change per step falls to the numerical floor within at most eight steps, the converged values differ from the first estimate by at most $4\times10^{-4}$ in relative terms, and both estimators agree with the true $\sigma_0$ and $\sigma_1$ to within about 2\,\% (Fig.~\ref{fig:sigmafit}).

The two noise models differ in how the expected squared residual depends on the background level $b$:
\begin{equation}
\begin{aligned}
&\text{Homoscedastic: } \sigma_1=0 \ \Longrightarrow\ \E[r^2\mid b]=q\sigma_0^2,\\
&\text{Heteroscedastic: } \sigma_1>0 \ \Longrightarrow\\
&\qquad\frac{d}{db}\E[r^2\mid b]=2q\sigma_1(\sigma_0+b\sigma_1)>0 .
\end{aligned}
\label{eq:s9}
\end{equation}
For homoscedastic noise the expected squared residual is the same in every bin and does not depend on $b$. For heteroscedastic noise its derivative with respect to $b$ is positive, since $q$, $\sigma_1$ and $\sigma_0+b\sigma_1$ are all positive: the expected squared residual grows with the background level, so bins on a higher background scatter more. A fitted slope $\widehat\sigma_1$ consistent with zero therefore indicates homoscedastic noise, and a positive one heteroscedastic noise.

\subsubsection{\textbf{Pre-normalisation whitens the heteroscedastic residual}}
\label{sec:whiten}

\paragraph*{Pre-normalisation:} Each bin is divided by its estimated noise level,
\begin{equation}
\begin{gathered}
D\equiv\mathrm{diag}(\hat\sigma_i^{-1}),\qquad \bm u=D\bm x=\bm\mu+\bm\epsilon,\\
\mu_i=b_i/\hat\sigma_i,\qquad \epsilon_i=n_i/\hat\sigma_i,\\
S'\equiv DSD^{-1},\qquad G'\equiv I-S'=DGD^{-1},\\
\hat{\bm\mu}=S'\bm u,\qquad \bm\rho=G'\bm u .
\end{gathered}
\label{C7}
\end{equation}
$D$ is the diagonal matrix of the inverse noise levels. $\bm u$ is the normalised spectrum; its mean is the normalised background $\bm\mu$, and its noise $\bm\epsilon$ has approximately unit variance in every bin. $S'$ and $G'$ are the smoother and the residual operator that act on the normalised spectrum, $\hat{\bm\mu}$ is the estimate of the normalised background and $\bm\rho$ is the normalised residual.

\paragraph*{Fourier space:} The Fourier notation is that of Sec.~\ref{sec:fourier}. For heteroscedastic noise, the transfer function $G(f)$ is that of the original residual operator $G$, not of $G'$, which is not circulant (Sec.~\ref{sec:hetero}).

The operator $G'$ is never built in the actual computation (steps 2--4 of Fig.~\ref{fig:pipeline}), because we can observe $\bm\rho=G'\bm u=DGD^{-1}D\bm x=DG\bm x=D\bm r$ relation  holds exactly. Therefore, applying $G'$ to the normalised spectrum gives the same result as applying the circulant $G$ to the raw spectrum and dividing each bin by $\hat\sigma_i$. $G'$ is needed only to show that the normalised residual contains no background, i.e.\ that its expectation vanishes, $\E[\rho_i]=G'\mu_i\simeq0 \; \forall i$, so that, on average, $\bm\rho$ carries no offset that follows the shape of the background. \ref{app:whiten} shows this directly from the condition $S\bm b\simeq\bm b$ of the raw spectrum: $S'$ reproduces the normalised background, $S'\bm\mu=DS\bm b\simeq\bm\mu$. The direct alternative, the original $G$ applied to the normalised spectrum $\bm u$, leaves the mean $G\bm\mu=\bm b/\hat{\bm\sigma}-S(\bm b/\hat{\bm\sigma})$, which need not vanish even when $S\bm b\simeq\bm b$; this background term would be created by the normalisation itself. The whitening therefore follows the order of Sec.~\ref{sec:hetero}, with the inversion done by $G(f)$ on $D^{-1}\bm\rho=\bm r$,
\begin{equation}
\bm c\equiv DF^\dagger P_{\mathcal M}\!\left[\frac{F(D^{-1}\bm\rho)}{G}\right]\simeq DQ_{\mathcal M}\bm n .
\label{eq:cfinal}
\end{equation}
The two operations in Eq.~(\ref{eq:cfinal}) do not commute, $DQ_{\mathcal M}\neq Q_{\mathcal M}D$, because $D$ changes from bin to bin while $Q_{\mathcal M}$ mixes neighbouring bins. The covariance (\ref{app:whiten}), $\Cov(\bm c)\simeq DQ_{\mathcal M}D^{-2}Q_{\mathcal M}^\dagger D$, is therefore not exactly $Q_{\mathcal M}$, and it equals the identity only if no modes are discarded, $Q_{\mathcal M}=I$. Since $\hat\sigma_i$ follows the slowly varying background, it is nearly constant over the few bins that $Q_{\mathcal M}$ couples, and the deviation is small..

\subsection{\textbf{Signal line shapes}}
\label{sec:sim}

 We test the power of the SQUARES statistic with four different signal line shapes: a Gaussian, a Lorentzian, a top-hat and the axion line shape of the standard halo model. All four carry the same area $A$ and the same full width at half maximum, $\Gamma=2\sqrt{2\ln2}\,w$, where $w$ is the Gaussian width. Bin $i$, with edges $x_i^-$ and $x_i^+$ measured from the line centre, receives the difference of the cumulative profile $\mathcal C$ between its edges,
\begin{equation}
s_i=A\big[\mathcal C(x_i^+)-\mathcal C(x_i^-)\big],
\label{eq:sig}
\end{equation}
with
\begin{align}
\text{Gaussian:}\quad &\mathcal C(x)=\Phi\!\left(\frac{x}{w}\right),\label{eq:gaussC}\\
\text{Lorentzian:}\quad &\mathcal C(x)=\frac12+\frac1\pi\arctan\frac{2x}{\Gamma},\label{eq:lorC}\\
\text{Top-hat:}\quad &\mathcal C(x)=\min\!\Big[1,\max\!\Big(0,\ \frac{x}{\Gamma}+\frac12\Big)\Big],\label{eq:thC}\\
\text{Axion:}\quad &\mathcal C(x)=\begin{cases}F\big(v(x)\big), & x\geq0,\\ 0, & x<0,\end{cases}\label{eq:axCx}
\end{align}
where $\Phi(z)=\tfrac12\big[1+\mathrm{erf}(z/\sqrt2)\big]$ is the cumulative distribution function of the standard normal distribution, so that $\mathcal C(x)$ is the fraction of the line area below the offset $x$. The cumulative speed distribution $F(v)$ of the axion line in the standard halo model is given in \ref{app:axion}.

For every shape, the signal strength $A$, which at fixed width is proportional to the peak amplitude of the line, is its total power summed over all bins, $\sum_is_i=A$, in units of the noise standard deviation of one bin; for the Gaussian the peak amplitude is $A/(\sqrt{2\pi}\,w)$. The width $w\equiv\sigma_{\rm sig}$, in bins, is the standard deviation of the Gaussian and fixes the common full width at half maximum $\Gamma=2\sqrt{2\ln2}\,w$ of all four shapes; the axion line is rescaled to this width, with its peak at the line centre.

\subsection{\textbf{Background model and noise}}
\label{sec:bkg}

\begin{figure}[t]
\centering
\includegraphics[width=\columnwidth]{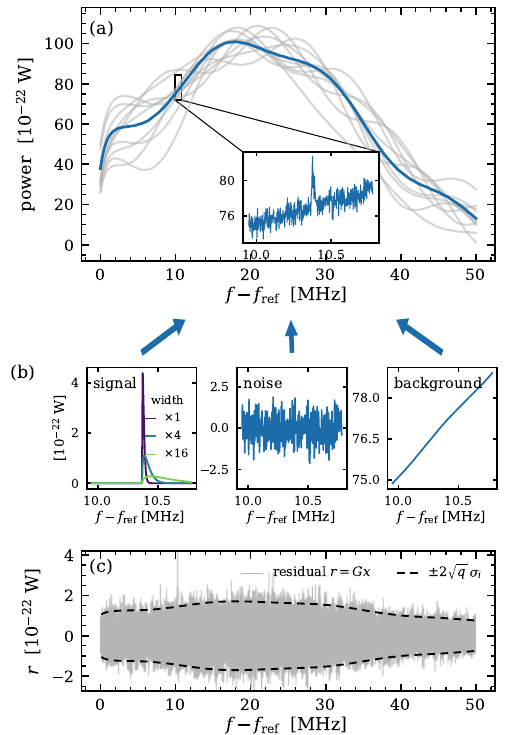}
\caption{Mock spectra with the background of Eq.~(\ref{eq:bkg}) and the noise of Eq.~(\ref{C1}) at $\sigma/b_{\rm med}=1\,\%$. (a) Ten background realisations (grey) and the nominal one with $r_k=0$ (blue); the inset shows an injected axion line. (b) Zoom showing the background, the noise and axion lines of one, four and sixteen times the standard-halo width with equal area. (c) Residual $\mathbf r=G\mathbf x$ after SG filtering ($n=4$, $m=64$) with its band envelope.}
\label{fig:bkg}
\end{figure}

For our test background spectra, we use the model of Diehl, Knollm\"uller and Schulz~\citep{Diehl2023} which is inspired by the MADMAX axion search experiment. The measurement is of power at fixed frequencies with a constant spacing. To simulate different experimental realizations, variations in the model parameters are introduced. The simulated background is
\begin{align}
b(f)&=10^{-20}\Big[\mathrm{erf}\Big(\frac{f-f_0}{5\,\mathrm{MHz}}\Big)\Big(\frac{f_0}{f}\Big)^3+e^{-\beta^2(f)}\Big]\nonumber\\
&\quad+4\times10^{-22}(1+r_3)\sin\frac{f+r_4f_0}{2.5\,\mathrm{MHz}}\nonumber\\
&\quad+5\times10^{-24}\Big[(1+r_5)\sin\frac{f+r_6f_0}{0.25\,\mathrm{MHz}}\nonumber\\
&\qquad\qquad+(1+r_7)\sin\frac{f+r_8f_0}{0.1\,\mathrm{MHz}}\Big],
\label{eq:bkg}
\end{align}
with
\begin{equation}
\beta(f)=\frac{f-25\,\mathrm{MHz}\,(1+r_1/15)}{20\,\mathrm{MHz}\,(1+r_2/10)},
\end{equation}
$f_0=4.218$~MHz and $r_k\sim\mathcal N(0,1)$, so that each realisation is slightly different. The relative frequency $f$ starts at $f_{\rm ref}=f_0$, so the spectrum covers $0\leq f-f_{\rm ref}\leq50$~MHz (Fig.~\ref{fig:bkg}). The background has an edge near $f_0$, a broad bump near 25~MHz and ripples with periods of 2.5, 0.25 and 0.1~MHz. The spectrum consists of 25\,000 bins of 2~kHz, and the axion line lies about two orders of magnitude below the background. Noise is added on top of the background with the linear noise model (\ref{C1}): $\sigma_i=\sigma_0+b_i\sigma_1$, where $\sigma_1=0$ is the homoscedastic case and $\sigma_1>0$ the heteroscedastic, radiometer-like case. We study noise levels $\sigma/b_{\rm med}=0.12,\,1,\,5$ and $17.3\%$ at the median background $b_{\rm med}$, each with homoscedastic and heteroscedastic noise.

\subsection{\textbf{Null hypotheses and test procedure}}
\label{sec:null}

The whitened residual spectrum is tested against two null hypotheses:
\begin{itemize}
\item $\mathcal H_0^{\rm iid}$: i.i.d.\ unit Gaussians with the same modes removed;
\item $\mathcal H_0^{\rm filt}$: white noise with the fitted $\widehat\sigma_i$ passed through the same filter and whitening step as the power spectrum.

\end{itemize}

Sets of 5000 realizations of the background, noise and signal are generated for the different conditions tested. All $p$ values against $\mathcal H_0^{\rm iid}$ are computed from the analytic distribution of $T$, $P_{\rm BC}$, Eq.~(\ref{eq:g1}) without filter and $P_{\mathcal K}$, Eq.~(\ref{eq:g5}) after the removal of Fourier modes; an independent Monte-Carlo sample of 5000 null spectra serves only as a cross-check of these distributions.

\section{Performance Studies}

\subsection{\textbf{The SQUARES statistic without background shape}}
\label{sec:res_nobkg}

\begin{figure*}[t]
\centering
\includegraphics[width=0.49\textwidth]{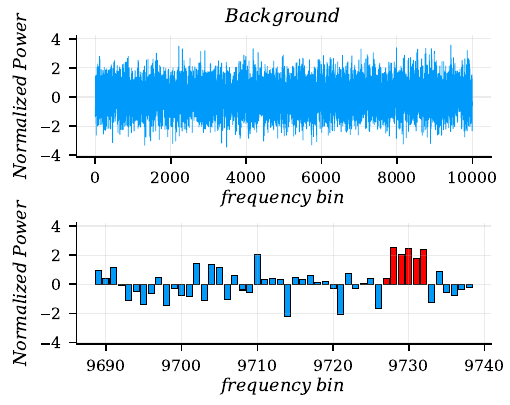}\hfill
\includegraphics[width=0.49\textwidth]{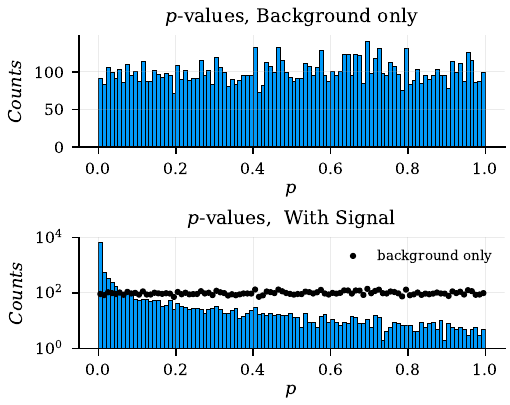}
\caption{Top left: a background-only data set; bottom left: a zoom on it, with the run that gives $T_{\rm obs}$ in red. Top right: the $p$-value distribution for background-only data sets. Bottom right: the $p$-value distribution for data sets with a Gaussian signal of $A=20$ and $w=4$ bins (logarithmic scale, with the background-only distribution in black).}
\label{fig:nobkg}
\end{figure*}

We first analyze a very simple study of the SQUARES statistic without background shape, in which the baseline is subtracted exactly, $b_i=0$ and $\sigma_i=1$ for all $i$. As an example, we display one data set in the top-left panel of Fig.~\ref{fig:nobkg}. The data shown are just 10000 samples from the unit normal distribution. For this particular random sample, $T_{\rm obs}=25.4$, and it occurs for the run from bin 9727 to 9732. The blowup of this region is shown in the bottom-left panel of Fig.~\ref{fig:nobkg}. The $p$ value calculated for this $T_{\rm obs}$ is $p=0.115$, so we would probably not get excited by this particular run. There is an 11.5\,\% chance to get such a $p$ value or lower in any random data set of this length.\footnote{The $p$ value is computed with the exact-approximate expression of Ref.~\citep{Beaujean2018}, $F(T\,|\,L)=F(T\,|\,N)^{n}/[1+\Delta(T)]^{n-1}$ with $L=nN$, $N=100$ and $1+\Delta(T)=F(T\,|\,N)^2/F(T\,|\,2N)$, where $F(T\,|\,N)$ and $F(T\,|\,2N)$ are exact~\citep{Beaujean2011}.}

As a sanity check that our $p$-value calculation is as expected, we can see what the $p$-value distribution looks like for a large sample (5000 random experiments)
 where no signal is present. If our $p$-value calculation is correct, we expect a flat distribution between $p=0$ and $p=1$. The result is shown in the top-right panel of Fig.~\ref{fig:nobkg} and gives the expected result.

An example of what happens to the $p$-value distribution with $A=20$ and $\sigma_{\rm sig}=4$ is given in the bottom-right panel of Fig.~\ref{fig:nobkg}. The $p$ value peaks sharply at 0 in this case (note the log scale), indicating that we have an excellent chance to recognize the presence of the signal. If we make, e.g., a cut requiring $p\leq0.05$, then 5\,\% of the time we will have a positive outcome in the background-only case, while retaining about 80\,\% of the signal cases.

The $p$-value distributions were extracted for a set of 8 different signal strengths $A$ and 6 different signal widths $\sigma_{\rm sig}$. The fraction of trials with $p\leq0.05$ is given in Table~\ref{tab:shapes4} (Gaussian block). All $p$ values in the next sections are computed with the exact-approximate expression. The Monte-Carlo distribution of $T$ for $5\cdot 10^3$ independent noise-only spectra is used only as a cross-check, and it gives the same fraction to within $\mathcal{O}(10^{-3})$

\subsection{\textbf{Different signal models}}
\label{sec:res_shapes}

\begin{figure}[t]
\centering
\includegraphics[width=\columnwidth]{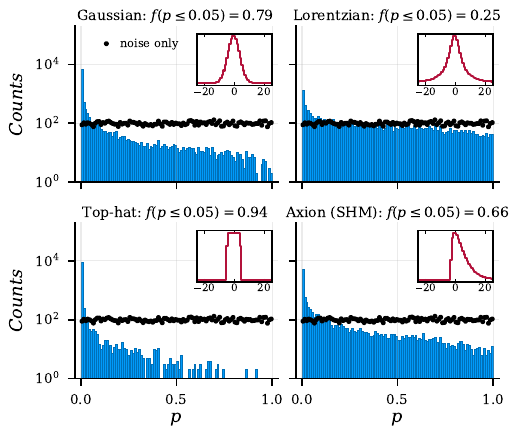}
\caption{The $p$-value distributions for the four line shapes without background, with $A=20$ and $w=4$ bins (blue), and for noise only (black), from 5000 spectra each on a logarithmic scale.Each inset shows the line shape.}
\label{fig:shapes_p}
\end{figure}

We repeat the background-free study for the four line shapes of Sec.~\ref{sec:sim}, Eqs.~(\ref{eq:gaussC})--(\ref{eq:axCx}), which carry the same area $A$ and the same full width at half maximum, on spectra of $10^4$ bins with unit Gaussian noise. The $p$ values are computed with the exact-approximate expression of Ref.~\citep{Beaujean2018}. Figure~\ref{fig:shapes_p} shows the $p$-value distributions for $A=20$ and $w=4$, from 5000 spectra per shape, in the same way as Fig.~\ref{fig:nobkg} does for the Gaussian. Without signal the distribution is flat, with $f(p\leq0.05)=0.040$--$0.054$ for the four shapes. With signal it peaks at $p\to0$ for every shape, and the fraction with $p\leq0.05$ is 0.95 for the top-hat, 0.80 for the Gaussian (0.78 in Table~\ref{tab:shapes4}), 0.67 for the axion line and 0.26 for the Lorentzian. For equal area and equal FWHM, a line whose power is concentrated in fewer bins is detected more often, whereas the long tails of the Lorentzian spread its power over many bins in which it lies below the noise.

\subsection{\textbf{Correction of the $T$ distribution}}
\label{sec:res_tcorr}
The distribution of the SQUARES statistic, $T$, is known analytically for i.i.d. data following a unit normal distribution as discussed above. After filtering and the removal of modes below the cutoff $\tau$, a correction must be applied. The modification of the $T$ distribution is derived in ~\ref{app:tcut}; we denote it by $P_{\mathcal K}$, Eq.~(\ref{eq:g5}). In the following, we calculate $p$-values using this corrected $T$ distribution.

\subsection{\textbf{Spectra for the two noise models}}
\label{sec:res_spectra}

\begin{figure*}[t]
\centering
\includegraphics[width=\textwidth]{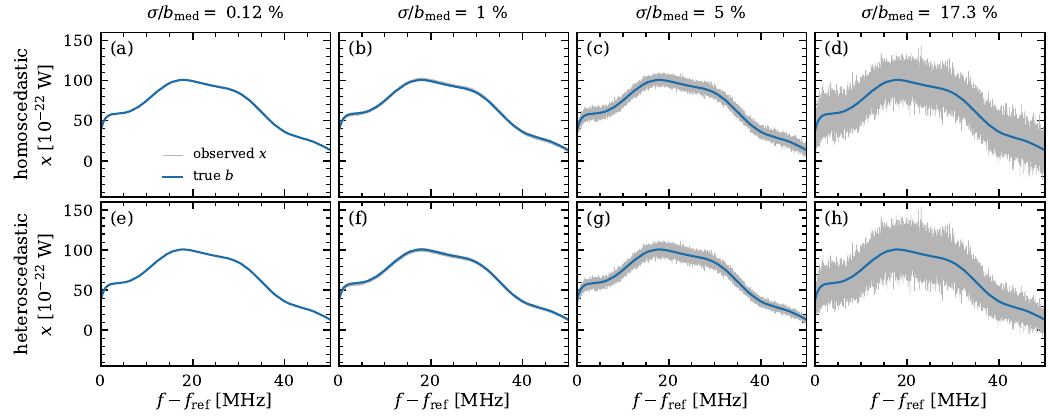}
\caption{One simulated spectrum $\mathbf x=\mathbf b+\mathbf n$ (grey) and its background $\mathbf b$ (blue) for homoscedastic (top) and heteroscedastic noise (bottom) at the four noise levels.}
\label{fig:spectra}
\end{figure*}

From here on, every mock trial uses a new realisation of the background of Eq.~(\ref{eq:bkg}), with the random parameters $r_k\sim\mathcal N(0,1)$ drawn anew (Fig.~\ref{fig:bkg}), and a new realisation of homoscedastic or heteroscedastic noise of the linear model
Eq.~(\ref{C1}) at the four levels $\sigma/b_{\rm med}=0.12$, 1, 5 and 17.3\,\% of Sec.~\ref{sec:bkg} (Fig.~\ref{fig:spectra}). The noise parameters $\sigma_0$ and $\sigma_1$ are fixed by the median of the nominal background ($r_k=0$), so that $\sigma_i=\sigma_0+\sigma_1b_i$ follows each background realisation, and for heteroscedastic noise $\sigma_0=\sigma_{\rm med}/\sqrt5$. The background is removed with an SG filter of degree $n=4$ and half-width $m=64$ (129 bins, 258~kHz), and the noise level is estimated from the data with the windowed fit of Sec.~\ref{sec:res_sigma} ($W=96$).

\subsection{\textbf{Estimating the noise level}}
\label{sec:res_sigma}

\begin{figure*}[t]
\centering
\includegraphics[width=\textwidth]{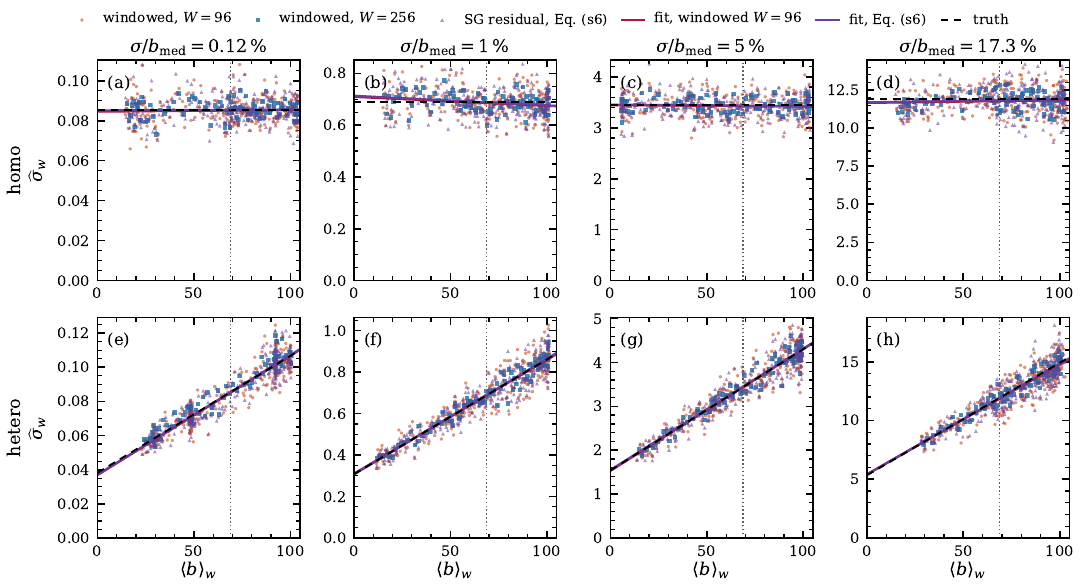}
\caption{Noise estimate for one spectrum per case. The markers show the local scatter $\widehat\sigma_w$ against the local level $\langle b\rangle_w$ for the windowed fit with $W=96$ (orange) and $W=256$ (blue), and the local rms of the SG residual in blocks of 96 bins (purple triangles). The solid lines are the converged fits of the windowed procedure with $W=96$ (red) and of Eq.~(\ref{eq:s6}) (purple), the dashed line is the truth, and the dotted line marks $b_{\rm med}$.}
\label{fig:sigmafit}
\end{figure*}

The noise level is estimated with the windowed fit of Sec.~\ref{sec:sigma}. Figure~\ref{fig:sigmafit} shows the windows for $W=96$ and $W=256$, the local rms of the SG residual, and the converged straight-line fits of the windowed procedure ($W=96$) and of the least-squares fit of Eq.~(\ref{eq:s6}) on all bins. For homoscedastic noise the fitted slope is consistent with zero, and for heteroscedastic noise it agrees with the true $\sigma_1$ to within 2.5\,\% for both estimators. The median deviation $|\widehat\sigma_i/\sigma_i-1|$ is 0.1--1.2\,\% for $W=96$, 0.1--1.8\,\% for $W=256$ and 0.15--1.2\,\% for Eq.~(\ref{eq:s6}). This accuracy is sufficient, since $\widehat\sigma_i\simeq\sigma_i$ is needed only to identify the final covariance with the identity (Sec.~\ref{sec:whiten}), and the remaining deviation is contained in the null distribution under $\mathcal H_0^{\rm filt}$, which uses the same fitted $\widehat\sigma_i$.

\subsection{\textbf{Correlation matrices and the threshold ($\tau$)}}
\label{sec:res_corr}

\begin{figure*}[t]
\centering
\includegraphics[width=0.93\textwidth]{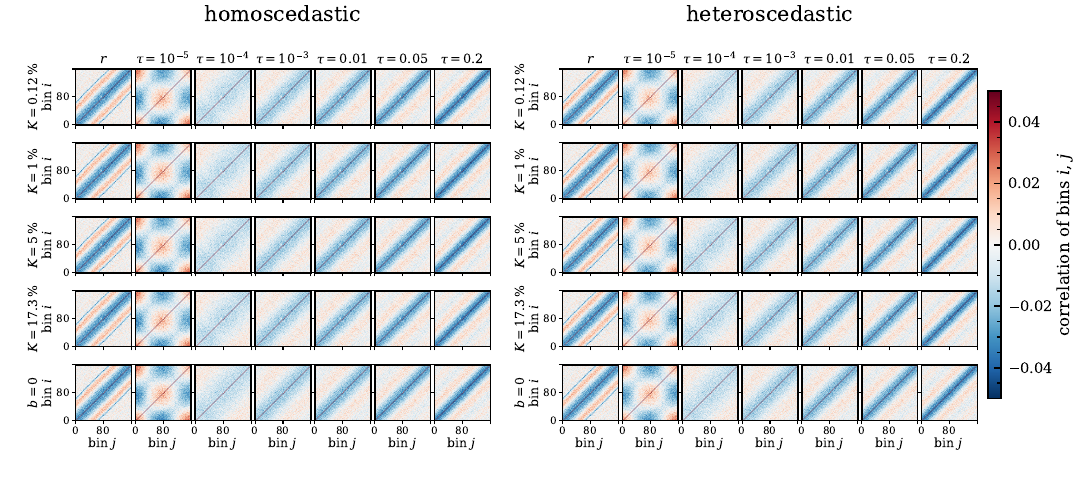}
\caption{Correlation matrices of 160 consecutive bins of the raw residual $r$ and of the whitened spectrum $c$ for six values of $\tau$, for homoscedastic (left) and heteroscedastic noise (right) at the four noise levels and for noise only ($b=0$, bottom row). The matrices are estimated from 5000 spectra, and the colour scale is limited to $\pm0.05$. The difference from white noise with the same modes removed is shown in Fig.~\ref{fig:corrdiff}.}
\label{fig:corr}

\vspace{3mm}
\includegraphics[width=0.93\linewidth]{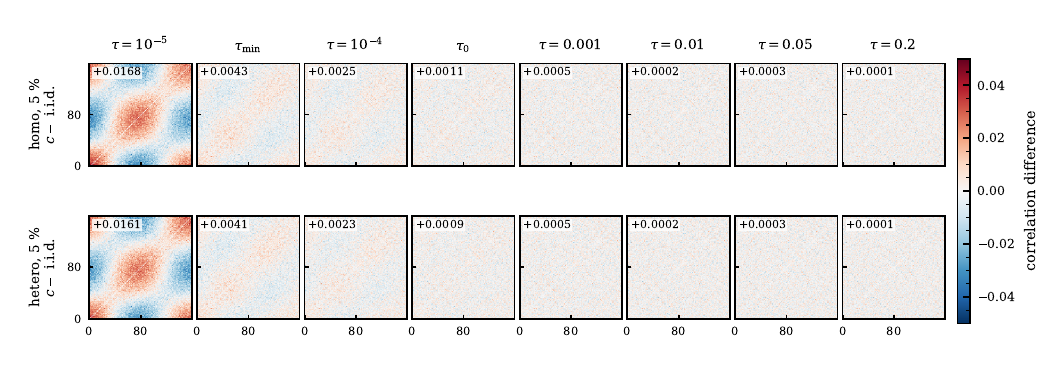}
\caption{Correlation matrices of the whitened spectrum (Fig.~\ref{fig:corr}) minus those of i.i.d.\ unit Gaussian noise with the same Fourier modes removed, from 5000 spectra each, for homoscedastic (top) and heteroscedastic noise (bottom) at $\sigma/b_{\rm med}=5\,\%$. .The columns show the thresholds of Fig.~\ref{fig:corr} together with $\tau_{\min}$ and $\tau_0$. The number in each panel is the mean difference over lags 1--10 (see text for the rms). The diagonal is set to zero, and the colour scale is that of Fig.~\ref{fig:corr}.}
\label{fig:corrdiff}
\end{figure*}

\begin{figure*}[t]
\centering
\includegraphics[width=0.85\linewidth]{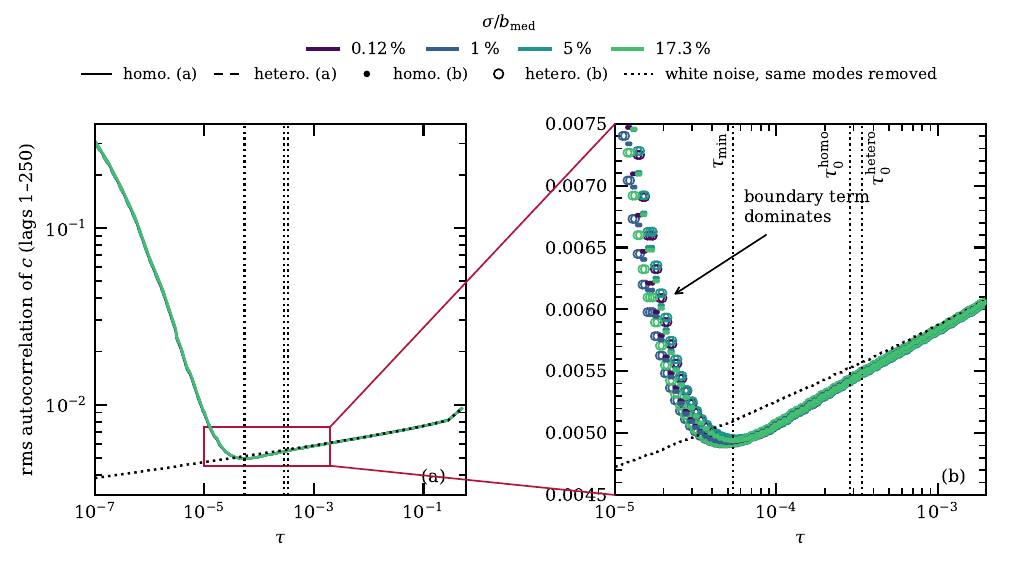}
\caption{(a) The rms of the autocorrelation of the whitened spectrum over lags 1--250 against $\tau$ for the four noise levels (colours), for homoscedastic (solid) and heteroscedastic noise (dashed); the dotted line shows white noise with the same Fourier modes removed. (b) Zoom on the minimum at $\tau_{\min}$ (dashed line), with filled markers for homoscedastic and hollow markers for heteroscedastic noise. The narrow bands mark the lower bound $\tau_0$ of \ref{app:tausafe} (see text).}
\label{fig:tauscan}
\end{figure*}

 We denote two thresholds that are used below. One is $\tau_{\min}=5.4\times10^{-5}$, where the rms of the autocorrelation of the whitened spectrum is smallest (Fig.~\ref{fig:tauscan}), and another is the lower bound $\tau_0$, the smallest threshold at which the boundary term of the finite spectrum is no longer significant, which is $2.9\times10^{-4}$ for homoscedastic noise and $3.9\times10^{-4}$ for heteroscedastic noise (Sec.~\ref{sec:res_fptp} and \ref{app:tausafe}).

Figure~\ref{fig:corr} shows the correlation matrices of blocks of 160 consecutive bins, estimated from 5000 spectra, for the raw residual $r$ and for the whitened residual $c$ at six values of $\tau$. They are shown for homoscedastic noise at the four noise levels and for noise only ($b=0$), and the matrices for heteroscedastic noise agree with these to four decimal places in the mean correlation. The raw residual carries the negative correlation of the filter, which is $-0.028$ on average over lags 1--10. Without any threshold the whitened spectrum is fully correlated. Because the spectrum is finite, the filter adds a small term $\tilde d(f)$ from its two ends to every Fourier mode, $\tilde r(f)=G(f)\,\tilde x(f)+\tilde d(f)$, and the division by $G(f)$ turns this term into $\tilde d(f)/G(f)$. On the lowest modes, where $G(f)\approx0$, it becomes a large, slowly varying wave across the whole spectrum that moves all neighbouring bins together. This wave is caused by the ends of the spectrum and not by the background, since the matrices for noise only ($b=0$) are the same. At $\tau=10^{-5}$ the correction leaves a large-scale pattern, and for $\tau\geq10^{-4}$ the remaining correlation is small. We note that the two correlations have different origins. The raw residual is correlated by the SG kernel $g$,\begin{equation*}\rho_r(\ell)=\frac{\sum_dg_d\,g_{d+\ell}}{\sum_dg_d^2},\qquad \ell\leq2m,\end{equation*}which is the narrow band along the diagonal in Fig.~\ref{fig:corr}. The whitened spectrum carries instead the correlation of the removed Fourier modes, Eq.~(\ref{eq:g2}),\begin{equation*}\gamma(\ell)=-\frac{1}{N\kappa}\sum_{f\in\mathcal K}\nu_f\cos\frac{2\pi f\ell}{N}\simeq-\frac{2n_\tau-1}{N\kappa},\end{equation*}which is nearly uniform over lags $\ell\ll N/n_\tau$. The relevant measure is therefore the difference between the autocorrelation $\rho_c$ of $\mathbf c$ and the autocorrelation $\rho_{\rm ref}$ of white noise with the same modes removed,\begin{equation*}\Delta_{\rm rms}=\Big[\frac{1}{250}\sum_{\ell=1}^{250}\big(\rho_c(\ell)-\rho_{\rm ref}(\ell)\big)^2\Big]^{1/2}.\end{equation*}It is 0.0095 at $\tau=10^{-5}$ and 0.0020 at $\tau_{\min}$, at most $4\times10^{-4}$ for $\tau\geq\tau_0$(Fig.~\ref{fig:corrdiff}). For $\tau\geq\tau_0$ the whitening therefore leaves no correlation except that of the removed modes. Below $\tau_{\min}$ the boundary term adds correlation that $\mathcal H_0^{\rm iid}$ does not contain, which is why the threshold must satisfy $\tau\geq\tau_0$ (\ref{app:tausafe}) when the boundary term is not removed (\ref{app:bdremove}).

The rms of the autocorrelation itself is smallest at an intermediate value of $\tau$. Figure~\ref{fig:tauscan} shows the rms of the autocorrelation of $c$ over lags 1--250 against $\tau$, from 5000 spectra per case. The dotted reference curve represents pure white noise, i.e.\ i.i.d.\ $\mathcal N(0,1)$ without background and without filter, from which exactly the modes outside $\mathcal M$ are removed (set to zero).

A more detailed discussion of the remaining autocorrelation is given in \ref{app:autocorr}.

\subsection{\textbf{Choice of the threshold and correction of the boundary term}}
\label{sec:res_fptp}

We first investigate how the threshold $\tau$ affects the false and true positive detection rates. 

\begin{figure*}[t]
\centering
\includegraphics[width=\textwidth]{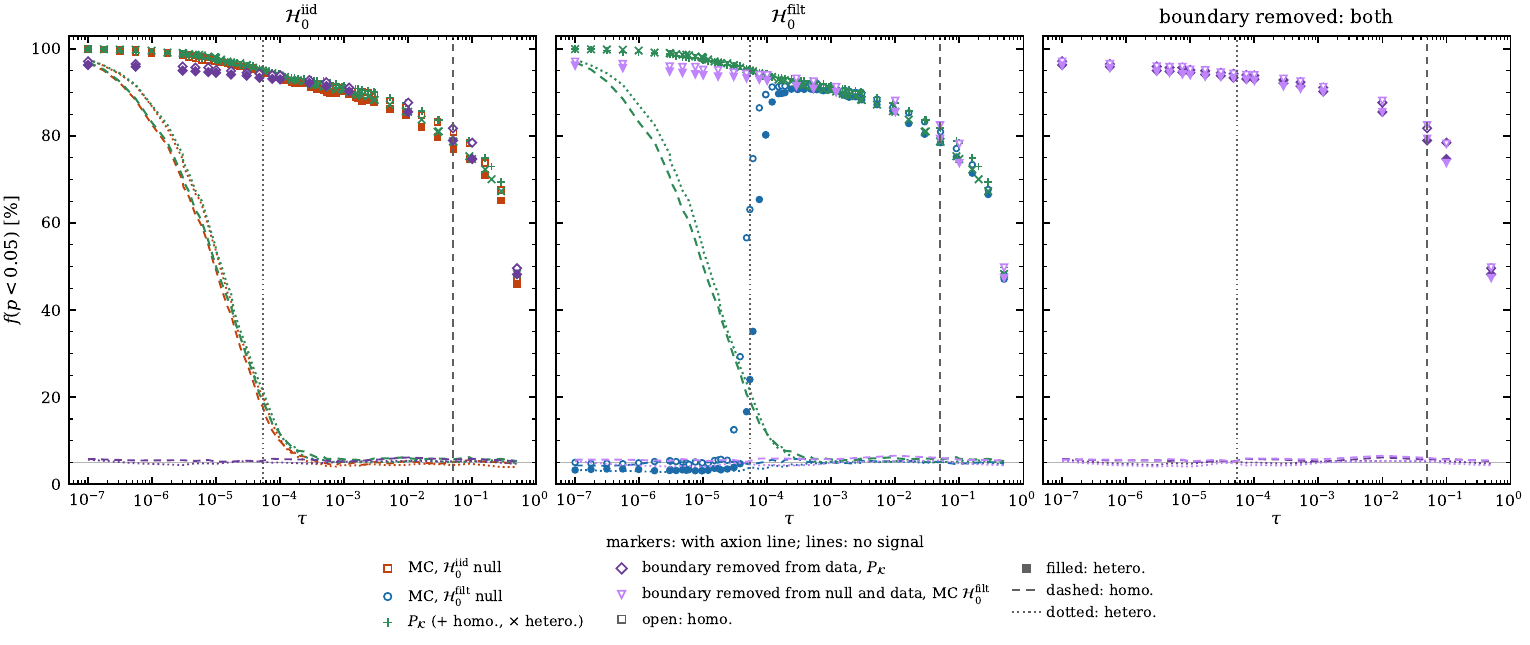}
\caption{True-positive rate $f(p<0.05)$ for an axion line of peak amplitude $A=26$ and width $w=3.4$ (markers) and false-positive rate without signal (lines) against $\tau$ at $\sigma/b_{\rm med}=5\,\%$; the dotted line marks $\tau_{\min}$ and the dashed line $\tau=0.05$. (a) $\mathcal H_0^{\rm iid}$: Monte-Carlo null (orange), $P_{\mathcal K}$ (green), and the boundary term removed from the whitened residuals and tested with $P_{\mathcal K}$ (dark violet). (b) $\mathcal H_0^{\rm filt}$: Monte-Carlo null (blue), $P_{\mathcal K}$ (green), and the boundary term removed from the null spectra and the whitened residuals, with a Monte-Carlo null (light violet). (c) The two boundary-removed results together. Open markers and dashed lines for homoscedastic, filled markers and dotted lines for heteroscedastic noise.}
\label{fig:three}
\end{figure*}

We inject the axion line of Eq.~(\ref{eq:axC}) at $f-f_{\rm ref}=10.5$~MHz with a peak of $3\sigma_i$ and count false positives (no signal) and true positives (with signal). We do this for 32 values of $\tau$ between $10^{-7}$ and 0.5 and for 31 further values in $3\times10^{-6}$--$3\times10^{-3}$ around $\tau_{\min}$,  at $\sigma/b_{\rm med}=5\,\%$ for both noise models. The true positives are shown in Fig.~\ref{fig:three}, and the $p$-value distributions without and with signal are shown in Fig.~\ref{fig:pvals}.

After filtering and whitening, the signal keeps its core but is slightly broadened and acquires a negative pedestal (insets of Fig.~\ref{fig:pvals}) .

The distribution $P_{\mathcal K}$ accounts for the removed modes but not for the boundary term of the finite spectrum, which the whitening amplifies for $\tau<\tau_0$. Tested with $P_{\mathcal K}$, whitened residuals without signal therefore give too many false positives under both null hypotheses, because the excess from boundary contribution comes from the whitened residuals and not from the null. The same holds for the Monte-Carlo distribution under $\mathcal H_0^{\rm iid}$, whose white-noise spectra contain no boundary term. For the filtered null hypothesis, the false-positive rate obtained with $P_{\mathcal K}$ reaches 100\,\% at small $\tau$. When the $T$ distribution is instead taken from the Monte-Carlo null spectra of $\mathcal H_0^{\rm filt}$, which pass through the same processing as the whitened residuals and contain the same boundary term, the false-positive rate without signal is calibrated back to 5\,\%, but the detection rate of an injected axion line also falls to 5\,\%. After the boundary term is removed from the whitened residuals, and for $\mathcal H_0^{\rm filt}$ also from the null spectra (\ref{app:bdremove}), both tests are calibrated at 5\,\% without signal and detect the axion line in 96--97\,\% of the spectra down to $\tau=10^{-7}$ (Fig.~\ref{fig:three}).

Without the boundary removal the value of $\tau$ at which the false-positive rate starts to rise
depends on the filter settings and the fitted noise model. The value at
which the detection rate under $\mathcal H_0^{\rm filt}$ starts to fall also depends on the shape,
width, and amplitude of the injected line. For each filter and noise
configuration, the lower bound $\tau_0$ is calculated in
\ref{app:tausafe} using Eqs.~\eqref{eq:f5}--\eqref{eq:f7}:
\[
  \tau_0=\min\left\{
    \tau \,\middle|\,
    \beta_{\max}(\tau)\sqrt{\ell_\tau}
    \leq
    \Phi^{-1}\!\left(1-\frac{\alpha\ell_\tau}{N}\right)
  \right\}.
\]
Here $\beta_{\max}(\tau)$ is the maximum ratio of the boundary-term
standard deviation to the whitened-noise standard deviation,
$\ell_\tau=1/f_\tau$ is the characteristic length in bins associated
with the lowest retained Fourier frequency $f_\tau$, $N$ is the
number of analysed bins, and $\Phi$ is the standard normal cumulative
distribution function. 

Removing the boundary term (\ref{app:bdremove}) restores the nominal false-positive rate at every $\tau$ without losing the line and the test is also well calibrated without the signal. The thresholds $\tau_{\min}$ and $\tau_0$ discussed above are therefore needed only when the boundary term is not completely removed; with the removal, any small fixed $\tau$ that excludes the modes with $|G(f)|\approx0$ can be used.  We conclude that the optimal procedure is to first remove the boundary effects and to set a very low $\tau$ value to maximize the discovery potential while keeping the false positive rate fixed.

\subsection{\textbf{Background leakage}}
\label{sec:res_leak}

\begin{figure}[t]
\centering
\includegraphics[width=\columnwidth]{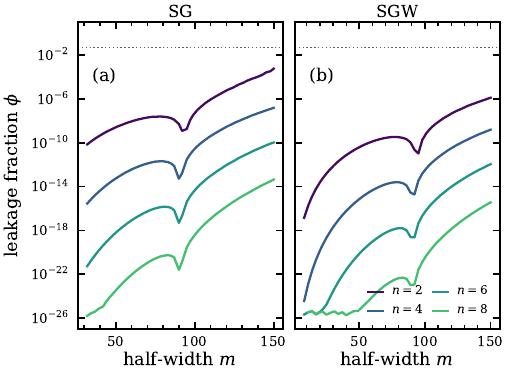}
\caption{Leakage fraction $\phi$ against $m$ for $n=2$--8, for (a) SG and (b) SGW, at the lowest noise level ($\sigma/b_{\rm med}=0.12\,\%$, homoscedastic) and $\tau=10^{-7}$, with the boundary term removed. The dotted line marks 5\,\%.}
\label{fig:leakmap}
\end{figure}

Background leakage is the part of the background that the filter does not remove. After whitening it appears as an additional term $Q_{\mathcal M}\mathbf b/\sigma$ in the whitened spectrum, Eq.~(\ref{eq:cleak}), next to the whitened noise. If this term were large, it would produce runs of positive bins that look like a signal, and the test would give too many small $p$ values even without a signal. The leaked background does not change the correlation matrices of Fig.~\ref{fig:corr}, which are the same with and without background, so it has to be measured separately.

We measure it by the share of the variance of the whitened spectrum that comes from the background,
\begin{equation*}
\phi=\frac{\Var(Q_{\mathcal M}\mathbf b/\sigma)}{\Var(Q_{\mathcal M}\mathbf b/\sigma)+\kappa},
\end{equation*}
where $\kappa=|\mathcal M|/N$, the fraction of retained Fourier modes, is the variance per bin of the whitened noise. Because $\phi\propto\sigma^{-2}$ for small $\phi$, the leakage is largest at the lowest noise level, and we evaluate it there ($\sigma/b_{\rm med}=0.12\,\%$, homoscedastic noise$\tau=10^{-7}$). Figure~\ref{fig:leakmap} shows $\phi$ for the SG and SGW filters of Fig.~\ref{fig:filter}. It grows with the window and decreases with the degree, because a wider window and a lower degree follow the background less closely, Eq.~(\ref{eq:tolmain}). For the filter used here (SG, $n=4$, $m=64$) $\phi\simeq2\times10^{-7}$, far below the precision of 0.009, so that the leakage is negligible. At this small $\tau$, however, the whitening restores every retained mode of the background, and $\phi$ jumps to about 0.15 once the window is so wide that the cut falls below the frequency of the fine ripple of the background

\paragraph*{Background tolerance of the SG filter.} The filter works if the background satisfies two conditions. \textbf{First}, the noise level must change little within the filter window, so that the local-smoothness approximation $b_j\simeq b_i$ used for the noise estimate holds. \textbf{Second}, the residual background $G\mathbf b$ that the filter leaves must be small compared with the noise. To leading order in a Taylor expansion of the background across the window (derived in \ref{app:tol}),
\begin{equation}
\varepsilon_i\simeq\frac{\sigma_1}{\sigma_i}\Big(b_i''+\frac{\sigma_1b_i'^2}{\sigma_i}\Big)\langle d^2\rangle,\qquad
(G\mathbf b)_i\simeq\frac{b_i^{(p_*)}}{p_*!}M_{p_*},
\label{eq:tolmain}
\end{equation}
where $\varepsilon_i$ is the relative error of $\E[r_i^2]$ caused by the change of the noise level inside the window, $\langle d^2\rangle$ is the spread of the smoothing weights. I.e, this is the effective squared distance over which the filter mixes neighbouring bins into the residual , $b_i^{(p)}$ is the $p$-th derivative of the background per bin and $M_{p_*}$ is the first non-vanishing moment of the residual kernel. We evaluate both quantities against the SG parameters at the lowest noise level, where they matter most. The error $\varepsilon_i$ vanishes for homoscedastic noise, and for heteroscedastic noise it stays below $2.1\times10^{-5}$ for all windows up to $m=148$, almost independently of the degree. For heteroscedastic noise $\sigma_j$ follows the background, so that, where the background is curved or sloped inside the filter window, the noise estimate $\widehat\sigma_i$ is biased by $\varepsilon_i$. The whitened spectrum then no longer has unit variance and no longer matches $\mathcal H_0^{\rm iid}$, which is the second way in which the background could spoil the calibration of the test.The residual background decreases steeply with the degree and increases with the window. It is below $10^{-4}$ of the noise for $n\geq4$ at $m=64$, but it reaches about one tenth of the noise for $n=2$ at $m=148$. For heteroscedastic noise it is about 1.8 times larger, because $\sigma_i$ is smaller where the background is low and strongly curved. For the filter used here ($n=4$, $m=64$) both quantities are below $1.4\times10^{-4}$, so the filter follows the background closely and leakage does not affect our results. Only filters of low degree with wide windows, such as $n=2$ with $m\gtrsim150$, approach the noise level and should be avoided.

\section{\textbf{The complete pipeline}}
\label{sec:res_pipeline}

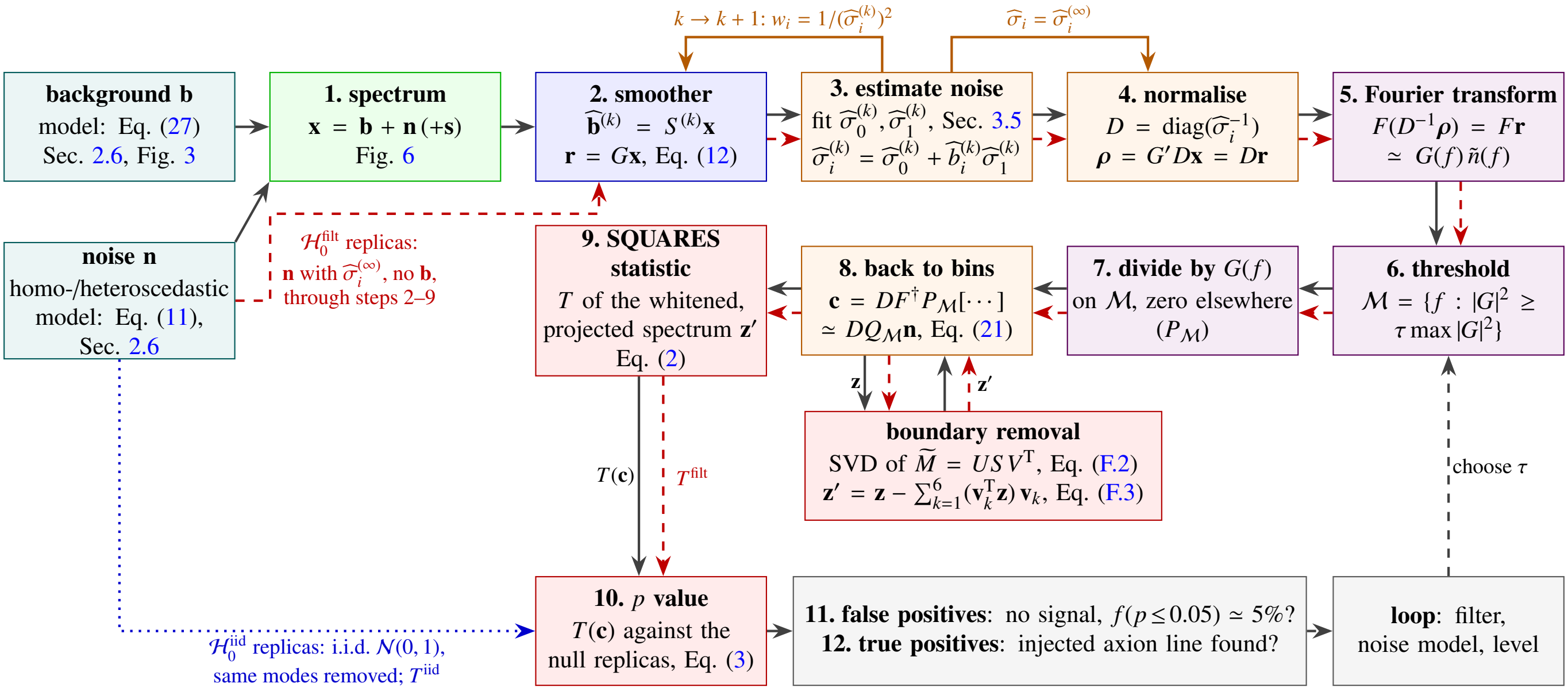
\begin{figure*}[t]
\centering
\begin{tikzpicture}[
  font=\footnotesize, >=Stealth,
  box/.style={draw=#1!70!black, fill=#1!8, sharp corners, align=center, minimum height=12.5mm, text width=25.5mm, inner sep=1.5pt},
  dat/.style={->, thick, draw=black!75},
  nf/.style={->, thick, dashed, draw=red!75!black},
  ni/.style={->, thick, dotted, draw=blue!80!black},
  lab/.style={font=\scriptsize, inner sep=1pt, align=center}]
\def\dx{30.6mm}\def\dy{20mm}\def\o{1.4mm}
\node[box=teal] (b) at (0*\dx, 0*\dy) {\textbf{background $\mathbf b$}\\[1pt] model: Eq.~(\ref{eq:bkg})\\ Sec.~\ref{sec:bkg}, Fig.~\ref{fig:bkg}};
\node[box=teal] (n) at (0*\dx,-1*\dy) {\textbf{noise $\mathbf n$}\\[1pt] homo-/heteroscedastic\\ model: Eq.~(\ref{C1}), Sec.~\ref{sec:bkg}};
\node[box=green] (s1) at (1*\dx, 0*\dy) {\textbf{1.\;spectrum}\\[1pt] $\mathbf x=\mathbf b+\mathbf n\,(+\mathbf s)$\\ Fig.~\ref{fig:spectra}};
\node[box=blue] (s2) at (2*\dx, 0*\dy) {\textbf{2.\;smoother}\\[1pt] $\widehat{\mathbf b}^{(k)}=S^{(k)}\mathbf x$\\ $\mathbf r=G\mathbf x$, Eq.~(\ref{C2})};
\node[box=orange] (s3) at (3*\dx, 0*\dy) {\textbf{3.\;estimate noise}\\[1pt] fit $\widehat\sigma_0^{(k)},\widehat\sigma_1^{(k)}$, Sec.~\ref{sec:res_sigma}\\ $\widehat\sigma_i^{(k)}=\widehat\sigma_0^{(k)}+\widehat b_i^{(k)}\widehat\sigma_1^{(k)}$};
\node[box=orange] (s4) at (4*\dx, 0*\dy) {\textbf{4.\;normalise}\\[1pt] $D=\mathrm{diag}(\widehat\sigma_i^{-1})$\\ $\bm\rho=G'D\mathbf x=D\mathbf r$};
\node[box=violet] (s5) at (5*\dx, 0*\dy) {\textbf{5.\;Fourier transform}\\[1pt] $F(D^{-1}\bm\rho)=F\mathbf r$\\ $\simeq G(f)\,\tilde n(f)$};
\node[box=violet] (s6) at (5*\dx,-1*\dy) {\textbf{6.\;threshold}\\[1pt] $\mathcal M=\{f:|G|^2\geq$\\ $\tau\max|G|^2\}$};
\node[box=violet] (s7) at (4*\dx,-1*\dy) {\textbf{7.\;divide by $G(f)$}\\[1pt] on $\mathcal M$, zero elsewhere\\ ($P_{\mathcal M}$)};
\node[box=orange] (s8) at (3*\dx,-1*\dy) {\textbf{8.\;back to bins}\\[1pt] $\mathbf c=DF^\dagger P_{\mathcal M}[\cdots]$\\ $\simeq DQ_{\mathcal M}\mathbf n$, Eq.~(\ref{eq:cfinal})};
\node[box=red] (s9) at (2*\dx,-1*\dy) {\textbf{9.\;SQUARES statistic}\\[1pt] $T$ of the whitened,\\ projected spectrum $\mathbf z'$\\ Eq.~(\ref{eq:T})};
\node[box=red] (s10) at (2*\dx,-2.9*\dy) {\textbf{10.\;$p$ value}\\[1pt] $T(\mathbf c)$ against the\\ null replicas, Eq.~(\ref{eq:p})};
\node[box=gray, text width=58mm, minimum height=12.5mm] (s11) at (3.5*\dx,-2.9*\dy) {\textbf{11.\;false positives}: no signal,\ $f(p\!\leq\!0.05)\simeq5\%$?\\ \textbf{12.\;true positives}: injected axion line found?};
\node[box=gray] (s13) at (5*\dx,-2.9*\dy) {\textbf{loop}: filter,\\ noise model, level};
\node[box=red, draw=red!70!black, text width=40mm] (s8b) at (3.25*\dx,-1.95*\dy) {\textbf{boundary removal}\\[1pt] SVD of $\widetilde M=USV^{\rm T}$, Eq.~(\ref{eq:bd2})\\ $\mathbf z'=\mathbf z-\sum_{k=1}^{6}(\mathbf v_k^{\rm T}\mathbf z)\,\mathbf v_k$, Eq.~(\ref{eq:bd3})};
\draw[dat] (b)--(s1); \draw[dat] (n.north east)--(s1.south west);
\draw[dat] (s1)--(s2);
\draw[dat, orange!70!black] ([xshift=-4mm]s3.north) -- ++(0,4mm) -| node[lab, above, pos=0.25, text=orange!70!black]{$k\to k+1$:\ $w_i=1/(\widehat\sigma_i^{(k)})^2$} ([xshift=4mm]s2.north);
\draw[dat, orange!70!black] ([xshift=4mm]s3.north) -- ++(0,4mm) -| node[lab, above, pos=0.25, text=orange!70!black]{$\widehat\sigma_i=\widehat\sigma_i^{(\infty)}$} ([xshift=-4mm]s4.north);
\foreach \a/\c in {s2/s3, s3/s4, s4/s5} {\draw[dat] ([yshift=\o]\a.east)--([yshift=\o]\c.west); \draw[nf] ([yshift=-\o]\a.east)--([yshift=-\o]\c.west);}
\draw[dat] ([xshift=-\o]s5.south)--([xshift=-\o]s6.north); \draw[nf] ([xshift=\o]s5.south)--([xshift=\o]s6.north);
\foreach \a/\c in {s6/s7, s7/s8, s8/s9} {\draw[dat] ([yshift=\o]\a.west)--([yshift=\o]\c.east); \draw[nf] ([yshift=-\o]\a.west)--([yshift=-\o]\c.east);}
\draw[dat] ([xshift=-6mm]s8.south)--node[lab, left]{$\mathbf z$}([xshift=-6mm]s8.south|-s8b.north);
\draw[nf] ([xshift=-3.2mm]s8.south)--([xshift=-3.2mm]s8.south|-s8b.north);
\draw[dat] ([xshift=3.2mm]s8.south|-s8b.north)--([xshift=3.2mm]s8.south);
\draw[nf] ([xshift=6mm]s8.south|-s8b.north)--node[lab, right=0.5mm]{$\mathbf z'$}([xshift=6mm]s8.south);
\draw[dat] ([xshift=-\o]s9.south)--node[lab, left]{$T(\mathbf c)$}([xshift=-\o]s10.north);
\draw[nf] ([xshift=\o]s9.south)--node[lab, right=1mm, text=red!75!black]{$T^{\rm filt}$}([xshift=\o]s10.north);
\draw[nf] (n.east) -- ++(4mm,0) coordinate (q1) -- (q1|-0,-0.5*\dy) -- ([xshift=-6mm]s2.south|-0,-0.5*\dy) -- ([xshift=-6mm]s2.south);
\node[lab, text=red!75!black, anchor=north west] at ([xshift=1mm,yshift=-1.5mm]q1|-0,-0.5*\dy) {$\mathcal H_0^{\rm filt}$ replicas:\\ $\mathbf n$ with $\widehat\sigma_i^{(\infty)}$, no $\mathbf b$,\\ through steps 2--9};
\draw[ni] (n.south) |- node[lab, pos=0.75, below, text=blue!80!black]{$\mathcal H_0^{\rm iid}$ replicas: i.i.d.\ $\mathcal N(0,1)$,\\ same modes removed; $T^{\rm iid}$} (s10.west);
\draw[dat] (s10)--(s11);
\draw[dat, dashed] (s11)--(s13);
\draw[dat, dashed] (s13)--node[lab, right]{choose $\tau$}(s6);
\end{tikzpicture}
\caption{Analysis pipeline, from the background model, Eq.~(\ref{eq:bkg}), and the noise model, Eq.~(\ref{C1}). Black arrows follow the spectrum through each step. Red dashed arrows show the null hypothesis $\mathcal H_0^{\rm filt}$, i.e.\ white noise with the fitted $\widehat\sigma_i$ and without background, passed through steps 2--9. Orange arrows show the iteration of steps 2 and 3 with the weighted SG filter until $\widehat\sigma_0$ and $\widehat\sigma_1$ converge (Sec.~\ref{sec:sigma}); the converged $\widehat\sigma_i$ are used in step 4 and for the $\mathcal H_0^{\rm filt}$ replicas. The blue dotted arrow shows the null hypothesis $\mathcal H_0^{\rm iid}$, i.e.\ i.i.d.\ unit Gaussians with the same Fourier modes removed. Step 10 compares $T(\mathbf c)$ with both null distributions, and steps 11--12 fix the threshold $\tau$. The loop at step 8 removes the boundary term from the whitened spectrum and from the $\mathcal H_0^{\rm filt}$ replicas alike, by the SVD of its map and the subtraction of the six leading patterns (\ref{app:bdremove}).}
\label{fig:pipeline}
\end{figure*}

\begin{figure*}[t]
\centering
\includegraphics[width=0.9\textwidth]{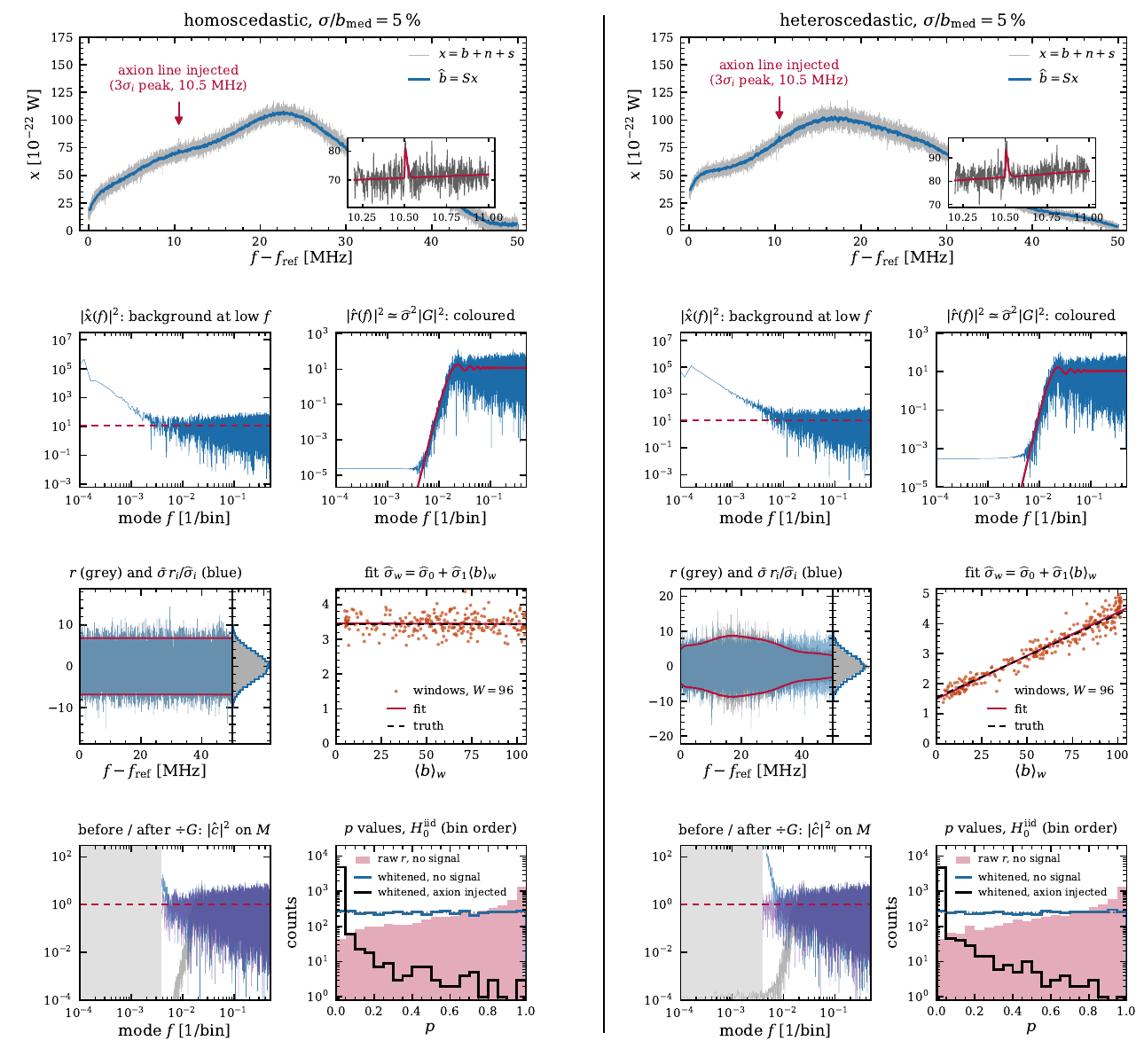}
\caption{The pipeline for one spectrum with homoscedastic (left) and one with heteroscedastic noise (right), at $\sigma/b_{\rm med}=5\,\%$ with SG ($n=4$, $m=64$) and $\tau=10^{-7}$ (see text). From top to bottom the panels show: the spectrum with an axion line of peak $3\sigma_i$ (arrow) and the fitted background, with the true background plus the line in red in the inset; the Fourier power of $x$ and of $r$, with $\widehat\sigma^2$ and $\widehat\sigma^2|G(f)|^2$; the residual $r$ (grey) and the pre-normalised residual (blue), with their distributions on the right; the windowed noise fit; the Fourier modes before (grey) and after (blue) the division by $G(f)$, with the removed band shaded; and the $p$ values against $\mathcal H_0^{\rm iid}$ for the raw residual (red) and for the whitened spectrum without (blue) and with the axion line (black).}
\label{fig:examples}
\end{figure*}

Figure~\ref{fig:pipeline} summarises the complete workflow of Sec.~\ref{sec:method} in the order in which it is applied, starting from the background and noise models.
The tests against the two null hypotheses in Fig.~\ref{fig:pipeline} serve only to validate the procedure. The $p$ values are computed with $P_{\mathcal K}$ of \ref{app:tcut}.

Figure~\ref{fig:examples} follows these steps for one spectrum with homoscedastic and one with heteroscedastic noise at $\sigma/b_{\rm med}=5\,\%$ and $\tau=10^{-7}$, with an axion line of peak $3\sigma_i$ injected at 10.5~MHz (arrow), and shows the same six steps for both noise models. In both cases the background dominates $|\tilde x(f)|^2$ at low $f$, far above the noise level. The residual power $|\tilde r(f)|^2$ scatters around the predicted curve $\widehat\sigma^2|G(f)|^2$, i.e.\ the noise is coloured and the low band is destroyed, and after the division by $G(f)$ the whitened spectrum is flat at unity on the retained modes, which make up $99.2\,\%$ of all modes. The converged windowed fit gives estimated noise $\widehat\sigma_0=3.46$ and $\widehat\sigma_1=-0.0002$ for homoscedastic noise (truth 3.44 and 0) and $\widehat\sigma_0=1.49$ and $\widehat\sigma_1=0.0288$ for heteroscedastic noise (truth 1.54 and 0.0276). For homoscedastic noise the residual has a constant width, and the pre-normalisation by $\widehat\sigma_i$ leaves it unchanged. For heteroscedastic noise the residual is wider where the background is high. After the pre-normalisation, $\bar\sigma\,r_i/\widehat\sigma_i$ with $\bar\sigma$ the median of $\widehat\sigma_i$, its envelope is flat, and its distribution, shown on the same scale beside the residual, is Gaussian, with an excess kurtosis of $-0.04$ instead of 0.75 for the residual itself. For 5000 spectra per case, the raw residual tested against i.i.d.\ noise gives $p>0.95$ for 27\,\% of the spectra without signal for both noise models, because the filter correlation shortens the runs. These $p$ values are computed with $P_{\rm BC}$, Eq.~(\ref{eq:g1}) for the raw residual and with $P_{\mathcal K}$, Eq.~(\ref{eq:g5}) for the whitened spectrum after the removal of the boundary term (\ref{app:bdremove}). The whitened spectrum gives a nearly flat distribution without signal, with $f(p<0.05)=0.055$ and 0.054, and it finds the injected line in 97 and 96\,\% of the spectra.

\begin{table*}[!t]
\centering
\caption{Detection fraction, i.e.\ the fraction of spectra with $p\leq0.05$, for the four line shapes. Every cell and every Monte-Carlo null distribution uses 5000 spectra. The columns give the width $w$ and the rows the strength $A$ of the line; the row $A=0$ has no line and should give 0.05. (a) Without background and without filter, on $10^4$ bins: $p$ from $P_{\rm BC}$, Eq.~(\ref{eq:g1}), and in round brackets from a Monte-Carlo null of i.i.d.\ noise. (b) With the background of Eq.~(\ref{eq:bkg}) and homoscedastic noise at $\sigma/b_{\rm med}=5\,\%$: the spectrum is filtered with SG ($n=4$, $m=64$), whitened at $\tau=10^{-7}$ (97 modes removed), and the boundary term is removed (\ref{app:bdremove}); in each cell  $p$ value coming  from $P_{\mathcal K}$, Eq.~(\ref{eq:g5}), with the second-order correction, and in round brackets from a Monte-Carlo null of i.i.d.\ noise with the same modes removed ($\mathcal H_0^{\rm iid}$).}
\label{tab:shapes4}\label{tab:E2}
{\small (a) Without background}\\[2pt]
\begin{minipage}[t]{0.245\textwidth}\centering
{\scriptsize\textbf{Gaussian}}\\[1pt]
\resizebox{\textwidth}{!}{\setlength{\tabcolsep}{2pt}\renewcommand{\arraystretch}{0.9}
\begin{tabular}{c|cccccc}\hline
$A$ & 2 & 4 & 6 & 8 & 10 & 12\\\hline
0 & \cellcolor{blue!10}\shortstack{0.052\\[-1pt]{\tiny (0.056)}} & \cellcolor{blue!10}\shortstack{0.052\\[-1pt]{\tiny (0.056)}} & \cellcolor{blue!10}\shortstack{0.052\\[-1pt]{\tiny (0.056)}} & \cellcolor{blue!10}\shortstack{0.052\\[-1pt]{\tiny (0.056)}} & \cellcolor{blue!10}\shortstack{0.052\\[-1pt]{\tiny (0.056)}} & \cellcolor{blue!10}\shortstack{0.052\\[-1pt]{\tiny (0.056)}}\\[1pt]
4 & \shortstack{0.056\\[-1pt]{\tiny (0.059)}} & \shortstack{0.054\\[-1pt]{\tiny (0.057)}} & \shortstack{0.053\\[-1pt]{\tiny (0.056)}} & \shortstack{0.053\\[-1pt]{\tiny (0.057)}} & \shortstack{0.053\\[-1pt]{\tiny (0.056)}} & \shortstack{0.053\\[-1pt]{\tiny (0.056)}}\\[1pt]
8 & \shortstack{0.13\\[-1pt]{\tiny (0.13)}} & \shortstack{0.072\\[-1pt]{\tiny (0.076)}} & \shortstack{0.060\\[-1pt]{\tiny (0.064)}} & \shortstack{0.056\\[-1pt]{\tiny (0.060)}} & \shortstack{0.055\\[-1pt]{\tiny (0.058)}} & \shortstack{0.054\\[-1pt]{\tiny (0.057)}}\\[1pt]
12 & \cellcolor{yellow!25}\shortstack{0.52\\[-1pt]{\tiny (0.52)}} & \shortstack{0.18\\[-1pt]{\tiny (0.18)}} & \shortstack{0.096\\[-1pt]{\tiny (0.10)}} & \shortstack{0.073\\[-1pt]{\tiny (0.077)}} & \shortstack{0.063\\[-1pt]{\tiny (0.067)}} & \shortstack{0.059\\[-1pt]{\tiny (0.062)}}\\[1pt]
16 & \cellcolor{green!18}\shortstack{\textbf{0.92}\\[-1pt]{\tiny (0.92)}} & \shortstack{0.45\\[-1pt]{\tiny (0.46)}} & \shortstack{0.21\\[-1pt]{\tiny (0.21)}} & \shortstack{0.12\\[-1pt]{\tiny (0.12)}} & \shortstack{0.089\\[-1pt]{\tiny (0.094)}} & \shortstack{0.074\\[-1pt]{\tiny (0.078)}}\\[1pt]
20 & \cellcolor{green!18}\shortstack{\textbf{1.00}\\[-1pt]{\tiny (1.00)}} & \cellcolor{yellow!25}\shortstack{0.78\\[-1pt]{\tiny (0.78)}} & \shortstack{0.42\\[-1pt]{\tiny (0.43)}} & \shortstack{0.22\\[-1pt]{\tiny (0.23)}} & \shortstack{0.14\\[-1pt]{\tiny (0.14)}} & \shortstack{0.10\\[-1pt]{\tiny (0.11)}}\\[1pt]
24 & \cellcolor{green!18}\shortstack{\textbf{1.00}\\[-1pt]{\tiny (1.00)}} & \cellcolor{green!18}\shortstack{\textbf{0.96}\\[-1pt]{\tiny (0.96)}} & \cellcolor{yellow!25}\shortstack{0.68\\[-1pt]{\tiny (0.69)}} & \shortstack{0.40\\[-1pt]{\tiny (0.41)}} & \shortstack{0.24\\[-1pt]{\tiny (0.25)}} & \shortstack{0.16\\[-1pt]{\tiny (0.17)}}\\[1pt]
28 & \cellcolor{green!18}\shortstack{\textbf{1.00}\\[-1pt]{\tiny (1.00)}} & \cellcolor{green!18}\shortstack{\textbf{1.00}\\[-1pt]{\tiny (1.00)}} & \cellcolor{yellow!25}\shortstack{0.87\\[-1pt]{\tiny (0.88)}} & \cellcolor{yellow!25}\shortstack{0.62\\[-1pt]{\tiny (0.63)}} & \shortstack{0.40\\[-1pt]{\tiny (0.40)}} & \shortstack{0.26\\[-1pt]{\tiny (0.26)}}\\[1pt]
\hline\end{tabular}}
\end{minipage}\hfill
\begin{minipage}[t]{0.245\textwidth}\centering
{\scriptsize\textbf{Lorentzian}}\\[1pt]
\resizebox{\textwidth}{!}{\setlength{\tabcolsep}{2pt}\renewcommand{\arraystretch}{0.9}
\begin{tabular}{c|cccccc}\hline
$A$ & 2 & 4 & 6 & 8 & 10 & 12\\\hline
0 & \cellcolor{blue!10}\shortstack{0.052\\[-1pt]{\tiny (0.056)}} & \cellcolor{blue!10}\shortstack{0.052\\[-1pt]{\tiny (0.056)}} & \cellcolor{blue!10}\shortstack{0.052\\[-1pt]{\tiny (0.056)}} & \cellcolor{blue!10}\shortstack{0.052\\[-1pt]{\tiny (0.056)}} & \cellcolor{blue!10}\shortstack{0.052\\[-1pt]{\tiny (0.056)}} & \cellcolor{blue!10}\shortstack{0.052\\[-1pt]{\tiny (0.056)}}\\[1pt]
4 & \shortstack{0.054\\[-1pt]{\tiny (0.057)}} & \shortstack{0.053\\[-1pt]{\tiny (0.056)}} & \shortstack{0.053\\[-1pt]{\tiny (0.056)}} & \shortstack{0.053\\[-1pt]{\tiny (0.056)}} & \shortstack{0.053\\[-1pt]{\tiny (0.056)}} & \shortstack{0.053\\[-1pt]{\tiny (0.056)}}\\[1pt]
8 & \shortstack{0.067\\[-1pt]{\tiny (0.071)}} & \shortstack{0.057\\[-1pt]{\tiny (0.061)}} & \shortstack{0.054\\[-1pt]{\tiny (0.058)}} & \shortstack{0.054\\[-1pt]{\tiny (0.057)}} & \shortstack{0.054\\[-1pt]{\tiny (0.057)}} & \shortstack{0.053\\[-1pt]{\tiny (0.057)}}\\[1pt]
12 & \shortstack{0.16\\[-1pt]{\tiny (0.16)}} & \shortstack{0.074\\[-1pt]{\tiny (0.079)}} & \shortstack{0.060\\[-1pt]{\tiny (0.064)}} & \shortstack{0.057\\[-1pt]{\tiny (0.060)}} & \shortstack{0.055\\[-1pt]{\tiny (0.059)}} & \shortstack{0.054\\[-1pt]{\tiny (0.058)}}\\[1pt]
16 & \shortstack{0.41\\[-1pt]{\tiny (0.42)}} & \shortstack{0.13\\[-1pt]{\tiny (0.13)}} & \shortstack{0.081\\[-1pt]{\tiny (0.085)}} & \shortstack{0.066\\[-1pt]{\tiny (0.070)}} & \shortstack{0.059\\[-1pt]{\tiny (0.064)}} & \shortstack{0.056\\[-1pt]{\tiny (0.060)}}\\[1pt]
20 & \cellcolor{yellow!25}\shortstack{0.74\\[-1pt]{\tiny (0.75)}} & \shortstack{0.26\\[-1pt]{\tiny (0.27)}} & \shortstack{0.12\\[-1pt]{\tiny (0.12)}} & \shortstack{0.084\\[-1pt]{\tiny (0.090)}} & \shortstack{0.070\\[-1pt]{\tiny (0.075)}} & \shortstack{0.063\\[-1pt]{\tiny (0.067)}}\\[1pt]
24 & \cellcolor{green!18}\shortstack{\textbf{0.94}\\[-1pt]{\tiny (0.94)}} & \shortstack{0.47\\[-1pt]{\tiny (0.47)}} & \shortstack{0.20\\[-1pt]{\tiny (0.21)}} & \shortstack{0.12\\[-1pt]{\tiny (0.12)}} & \shortstack{0.088\\[-1pt]{\tiny (0.092)}} & \shortstack{0.074\\[-1pt]{\tiny (0.078)}}\\[1pt]
28 & \cellcolor{green!18}\shortstack{\textbf{1.00}\\[-1pt]{\tiny (1.00)}} & \cellcolor{yellow!25}\shortstack{0.70\\[-1pt]{\tiny (0.70)}} & \shortstack{0.34\\[-1pt]{\tiny (0.35)}} & \shortstack{0.18\\[-1pt]{\tiny (0.18)}} & \shortstack{0.11\\[-1pt]{\tiny (0.12)}} & \shortstack{0.092\\[-1pt]{\tiny (0.096)}}\\[1pt]
\hline\end{tabular}}
\end{minipage}\hfill
\begin{minipage}[t]{0.245\textwidth}\centering
{\scriptsize\textbf{Top-hat}}\\[1pt]
\resizebox{\textwidth}{!}{\setlength{\tabcolsep}{2pt}\renewcommand{\arraystretch}{0.9}
\begin{tabular}{c|cccccc}\hline
$A$ & 2 & 4 & 6 & 8 & 10 & 12\\\hline
0 & \cellcolor{blue!10}\shortstack{0.052\\[-1pt]{\tiny (0.056)}} & \cellcolor{blue!10}\shortstack{0.052\\[-1pt]{\tiny (0.056)}} & \cellcolor{blue!10}\shortstack{0.052\\[-1pt]{\tiny (0.056)}} & \cellcolor{blue!10}\shortstack{0.052\\[-1pt]{\tiny (0.056)}} & \cellcolor{blue!10}\shortstack{0.052\\[-1pt]{\tiny (0.056)}} & \cellcolor{blue!10}\shortstack{0.052\\[-1pt]{\tiny (0.056)}}\\[1pt]
4 & \shortstack{0.057\\[-1pt]{\tiny (0.060)}} & \shortstack{0.055\\[-1pt]{\tiny (0.058)}} & \shortstack{0.053\\[-1pt]{\tiny (0.056)}} & \shortstack{0.053\\[-1pt]{\tiny (0.056)}} & \shortstack{0.053\\[-1pt]{\tiny (0.057)}} & \shortstack{0.053\\[-1pt]{\tiny (0.056)}}\\[1pt]
8 & \shortstack{0.20\\[-1pt]{\tiny (0.20)}} & \shortstack{0.090\\[-1pt]{\tiny (0.094)}} & \shortstack{0.069\\[-1pt]{\tiny (0.073)}} & \shortstack{0.060\\[-1pt]{\tiny (0.064)}} & \shortstack{0.056\\[-1pt]{\tiny (0.060)}} & \shortstack{0.055\\[-1pt]{\tiny (0.058)}}\\[1pt]
12 & \cellcolor{yellow!25}\shortstack{0.74\\[-1pt]{\tiny (0.75)}} & \shortstack{0.30\\[-1pt]{\tiny (0.31)}} & \shortstack{0.14\\[-1pt]{\tiny (0.15)}} & \shortstack{0.093\\[-1pt]{\tiny (0.098)}} & \shortstack{0.075\\[-1pt]{\tiny (0.079)}} & \shortstack{0.065\\[-1pt]{\tiny (0.070)}}\\[1pt]
16 & \cellcolor{green!18}\shortstack{\textbf{0.99}\\[-1pt]{\tiny (0.99)}} & \cellcolor{yellow!25}\shortstack{0.70\\[-1pt]{\tiny (0.70)}} & \shortstack{0.36\\[-1pt]{\tiny (0.37)}} & \shortstack{0.19\\[-1pt]{\tiny (0.20)}} & \shortstack{0.12\\[-1pt]{\tiny (0.13)}} & \shortstack{0.095\\[-1pt]{\tiny (0.10)}}\\[1pt]
20 & \cellcolor{green!18}\shortstack{\textbf{1.00}\\[-1pt]{\tiny (1.00)}} & \cellcolor{green!18}\shortstack{\textbf{0.95}\\[-1pt]{\tiny (0.95)}} & \cellcolor{yellow!25}\shortstack{0.68\\[-1pt]{\tiny (0.68)}} & \shortstack{0.40\\[-1pt]{\tiny (0.41)}} & \shortstack{0.23\\[-1pt]{\tiny (0.24)}} & \shortstack{0.16\\[-1pt]{\tiny (0.17)}}\\[1pt]
24 & \cellcolor{green!18}\shortstack{\textbf{1.00}\\[-1pt]{\tiny (1.00)}} & \cellcolor{green!18}\shortstack{\textbf{1.00}\\[-1pt]{\tiny (1.00)}} & \cellcolor{yellow!25}\shortstack{0.89\\[-1pt]{\tiny (0.90)}} & \cellcolor{yellow!25}\shortstack{0.65\\[-1pt]{\tiny (0.66)}} & \shortstack{0.43\\[-1pt]{\tiny (0.44)}} & \shortstack{0.28\\[-1pt]{\tiny (0.29)}}\\[1pt]
28 & \cellcolor{green!18}\shortstack{\textbf{1.00}\\[-1pt]{\tiny (1.00)}} & \cellcolor{green!18}\shortstack{\textbf{1.00}\\[-1pt]{\tiny (1.00)}} & \cellcolor{green!18}\shortstack{\textbf{0.98}\\[-1pt]{\tiny (0.98)}} & \cellcolor{yellow!25}\shortstack{0.86\\[-1pt]{\tiny (0.86)}} & \cellcolor{yellow!25}\shortstack{0.66\\[-1pt]{\tiny (0.66)}} & \shortstack{0.47\\[-1pt]{\tiny (0.48)}}\\[1pt]
\hline\end{tabular}}
\end{minipage}\hfill
\begin{minipage}[t]{0.245\textwidth}\centering
{\scriptsize\textbf{Axion (SHM)}}\\[1pt]
\resizebox{\textwidth}{!}{\setlength{\tabcolsep}{2pt}\renewcommand{\arraystretch}{0.9}
\begin{tabular}{c|cccccc}\hline
$A$ & 2 & 4 & 6 & 8 & 10 & 12\\\hline
0 & \cellcolor{blue!10}\shortstack{0.052\\[-1pt]{\tiny (0.056)}} & \cellcolor{blue!10}\shortstack{0.052\\[-1pt]{\tiny (0.056)}} & \cellcolor{blue!10}\shortstack{0.052\\[-1pt]{\tiny (0.056)}} & \cellcolor{blue!10}\shortstack{0.052\\[-1pt]{\tiny (0.056)}} & \cellcolor{blue!10}\shortstack{0.052\\[-1pt]{\tiny (0.056)}} & \cellcolor{blue!10}\shortstack{0.052\\[-1pt]{\tiny (0.056)}}\\[1pt]
4 & \shortstack{0.055\\[-1pt]{\tiny (0.058)}} & \shortstack{0.053\\[-1pt]{\tiny (0.056)}} & \shortstack{0.053\\[-1pt]{\tiny (0.056)}} & \shortstack{0.053\\[-1pt]{\tiny (0.056)}} & \shortstack{0.053\\[-1pt]{\tiny (0.056)}} & \shortstack{0.053\\[-1pt]{\tiny (0.056)}}\\[1pt]
8 & \shortstack{0.10\\[-1pt]{\tiny (0.11)}} & \shortstack{0.066\\[-1pt]{\tiny (0.070)}} & \shortstack{0.058\\[-1pt]{\tiny (0.062)}} & \shortstack{0.054\\[-1pt]{\tiny (0.058)}} & \shortstack{0.054\\[-1pt]{\tiny (0.057)}} & \shortstack{0.053\\[-1pt]{\tiny (0.057)}}\\[1pt]
12 & \shortstack{0.41\\[-1pt]{\tiny (0.42)}} & \shortstack{0.14\\[-1pt]{\tiny (0.14)}} & \shortstack{0.080\\[-1pt]{\tiny (0.084)}} & \shortstack{0.066\\[-1pt]{\tiny (0.070)}} & \shortstack{0.061\\[-1pt]{\tiny (0.064)}} & \shortstack{0.057\\[-1pt]{\tiny (0.061)}}\\[1pt]
16 & \cellcolor{yellow!25}\shortstack{0.84\\[-1pt]{\tiny (0.85)}} & \shortstack{0.35\\[-1pt]{\tiny (0.35)}} & \shortstack{0.16\\[-1pt]{\tiny (0.16)}} & \shortstack{0.097\\[-1pt]{\tiny (0.10)}} & \shortstack{0.077\\[-1pt]{\tiny (0.082)}} & \shortstack{0.068\\[-1pt]{\tiny (0.072)}}\\[1pt]
20 & \cellcolor{green!18}\shortstack{\textbf{0.99}\\[-1pt]{\tiny (0.99)}} & \cellcolor{yellow!25}\shortstack{0.66\\[-1pt]{\tiny (0.66)}} & \shortstack{0.32\\[-1pt]{\tiny (0.33)}} & \shortstack{0.17\\[-1pt]{\tiny (0.18)}} & \shortstack{0.12\\[-1pt]{\tiny (0.12)}} & \shortstack{0.090\\[-1pt]{\tiny (0.094)}}\\[1pt]
24 & \cellcolor{green!18}\shortstack{\textbf{1.00}\\[-1pt]{\tiny (1.00)}} & \cellcolor{yellow!25}\shortstack{0.89\\[-1pt]{\tiny (0.90)}} & \cellcolor{yellow!25}\shortstack{0.56\\[-1pt]{\tiny (0.57)}} & \shortstack{0.32\\[-1pt]{\tiny (0.32)}} & \shortstack{0.19\\[-1pt]{\tiny (0.19)}} & \shortstack{0.13\\[-1pt]{\tiny (0.14)}}\\[1pt]
28 & \cellcolor{green!18}\shortstack{\textbf{1.00}\\[-1pt]{\tiny (1.00)}} & \cellcolor{green!18}\shortstack{\textbf{0.98}\\[-1pt]{\tiny (0.98)}} & \cellcolor{yellow!25}\shortstack{0.79\\[-1pt]{\tiny (0.79)}} & \cellcolor{yellow!25}\shortstack{0.51\\[-1pt]{\tiny (0.51)}} & \shortstack{0.32\\[-1pt]{\tiny (0.33)}} & \shortstack{0.20\\[-1pt]{\tiny (0.21)}}\\[1pt]
\hline\end{tabular}}
\end{minipage}

\vspace{6mm}

{\small (b) With background}\\[2pt]
\begin{minipage}[t]{0.245\textwidth}\centering
{\scriptsize\textbf{Gaussian}}\\[1pt]
\resizebox{\textwidth}{!}{\setlength{\tabcolsep}{2pt}\renewcommand{\arraystretch}{0.9}
\begin{tabular}{c|cccccc}\hline
$A$ & 2 & 4 & 6 & 8 & 10 & 12\\\hline
0 & \cellcolor{blue!10}\shortstack{0.051\\[-1pt]{\tiny (0.053)}} & \cellcolor{blue!10}\shortstack{0.051\\[-1pt]{\tiny (0.053)}} & \cellcolor{blue!10}\shortstack{0.051\\[-1pt]{\tiny (0.053)}} & \cellcolor{blue!10}\shortstack{0.051\\[-1pt]{\tiny (0.053)}} & \cellcolor{blue!10}\shortstack{0.051\\[-1pt]{\tiny (0.053)}} & \cellcolor{blue!10}\shortstack{0.051\\[-1pt]{\tiny (0.053)}}\\[1pt]
4 & \shortstack{0.052\\[-1pt]{\tiny (0.053)}} & \shortstack{0.050\\[-1pt]{\tiny (0.050)}} & \shortstack{0.049\\[-1pt]{\tiny (0.049)}} & \shortstack{0.048\\[-1pt]{\tiny (0.049)}} & \shortstack{0.048\\[-1pt]{\tiny (0.049)}} & \shortstack{0.048\\[-1pt]{\tiny (0.049)}}\\[1pt]
8 & \shortstack{0.12\\[-1pt]{\tiny (0.12)}} & \shortstack{0.060\\[-1pt]{\tiny (0.061)}} & \shortstack{0.053\\[-1pt]{\tiny (0.053)}} & \shortstack{0.051\\[-1pt]{\tiny (0.052)}} & \shortstack{0.049\\[-1pt]{\tiny (0.050)}} & \shortstack{0.049\\[-1pt]{\tiny (0.050)}}\\[1pt]
12 & \shortstack{0.47\\[-1pt]{\tiny (0.48)}} & \shortstack{0.13\\[-1pt]{\tiny (0.13)}} & \shortstack{0.069\\[-1pt]{\tiny (0.070)}} & \shortstack{0.058\\[-1pt]{\tiny (0.059)}} & \shortstack{0.053\\[-1pt]{\tiny (0.053)}} & \shortstack{0.051\\[-1pt]{\tiny (0.052)}}\\[1pt]
16 & \cellcolor{yellow!25}\shortstack{0.89\\[-1pt]{\tiny (0.89)}} & \shortstack{0.36\\[-1pt]{\tiny (0.36)}} & \shortstack{0.13\\[-1pt]{\tiny (0.13)}} & \shortstack{0.073\\[-1pt]{\tiny (0.076)}} & \shortstack{0.058\\[-1pt]{\tiny (0.060)}} & \shortstack{0.053\\[-1pt]{\tiny (0.055)}}\\[1pt]
20 & \cellcolor{green!18}\shortstack{\textbf{1.00}\\[-1pt]{\tiny (1.00)}} & \cellcolor{yellow!25}\shortstack{0.68\\[-1pt]{\tiny (0.68)}} & \shortstack{0.28\\[-1pt]{\tiny (0.29)}} & \shortstack{0.13\\[-1pt]{\tiny (0.13)}} & \shortstack{0.075\\[-1pt]{\tiny (0.079)}} & \shortstack{0.060\\[-1pt]{\tiny (0.063)}}\\[1pt]
24 & \cellcolor{green!18}\shortstack{\textbf{1.00}\\[-1pt]{\tiny (1.00)}} & \cellcolor{green!18}\shortstack{\textbf{0.92}\\[-1pt]{\tiny (0.92)}} & \cellcolor{yellow!25}\shortstack{0.51\\[-1pt]{\tiny (0.52)}} & \shortstack{0.23\\[-1pt]{\tiny (0.23)}} & \shortstack{0.12\\[-1pt]{\tiny (0.12)}} & \shortstack{0.079\\[-1pt]{\tiny (0.080)}}\\[1pt]
28 & \cellcolor{green!18}\shortstack{\textbf{1.00}\\[-1pt]{\tiny (1.00)}} & \cellcolor{green!18}\shortstack{\textbf{0.98}\\[-1pt]{\tiny (0.98)}} & \cellcolor{yellow!25}\shortstack{0.73\\[-1pt]{\tiny (0.74)}} & \shortstack{0.38\\[-1pt]{\tiny (0.39)}} & \shortstack{0.19\\[-1pt]{\tiny (0.19)}} & \shortstack{0.11\\[-1pt]{\tiny (0.11)}}\\[1pt]
\hline\end{tabular}}
\end{minipage}\hfill
\begin{minipage}[t]{0.245\textwidth}\centering
{\scriptsize\textbf{Lorentzian}}\\[1pt]
\resizebox{\textwidth}{!}{\setlength{\tabcolsep}{2pt}\renewcommand{\arraystretch}{0.9}
\begin{tabular}{c|cccccc}\hline
$A$ & 2 & 4 & 6 & 8 & 10 & 12\\\hline
0 & \cellcolor{blue!10}\shortstack{0.051\\[-1pt]{\tiny (0.053)}} & \cellcolor{blue!10}\shortstack{0.051\\[-1pt]{\tiny (0.053)}} & \cellcolor{blue!10}\shortstack{0.051\\[-1pt]{\tiny (0.053)}} & \cellcolor{blue!10}\shortstack{0.051\\[-1pt]{\tiny (0.053)}} & \cellcolor{blue!10}\shortstack{0.051\\[-1pt]{\tiny (0.053)}} & \cellcolor{blue!10}\shortstack{0.051\\[-1pt]{\tiny (0.053)}}\\[1pt]
4 & \shortstack{0.049\\[-1pt]{\tiny (0.049)}} & \shortstack{0.048\\[-1pt]{\tiny (0.049)}} & \shortstack{0.048\\[-1pt]{\tiny (0.049)}} & \shortstack{0.048\\[-1pt]{\tiny (0.049)}} & \shortstack{0.048\\[-1pt]{\tiny (0.049)}} & \shortstack{0.048\\[-1pt]{\tiny (0.049)}}\\[1pt]
8 & \shortstack{0.058\\[-1pt]{\tiny (0.058)}} & \shortstack{0.051\\[-1pt]{\tiny (0.051)}} & \shortstack{0.049\\[-1pt]{\tiny (0.050)}} & \shortstack{0.049\\[-1pt]{\tiny (0.049)}} & \shortstack{0.049\\[-1pt]{\tiny (0.049)}} & \shortstack{0.049\\[-1pt]{\tiny (0.049)}}\\[1pt]
12 & \shortstack{0.12\\[-1pt]{\tiny (0.13)}} & \shortstack{0.060\\[-1pt]{\tiny (0.061)}} & \shortstack{0.052\\[-1pt]{\tiny (0.052)}} & \shortstack{0.050\\[-1pt]{\tiny (0.051)}} & \shortstack{0.048\\[-1pt]{\tiny (0.050)}} & \shortstack{0.048\\[-1pt]{\tiny (0.049)}}\\[1pt]
16 & \shortstack{0.33\\[-1pt]{\tiny (0.34)}} & \shortstack{0.084\\[-1pt]{\tiny (0.086)}} & \shortstack{0.059\\[-1pt]{\tiny (0.061)}} & \shortstack{0.052\\[-1pt]{\tiny (0.054)}} & \shortstack{0.051\\[-1pt]{\tiny (0.052)}} & \shortstack{0.049\\[-1pt]{\tiny (0.050)}}\\[1pt]
20 & \cellcolor{yellow!25}\shortstack{0.66\\[-1pt]{\tiny (0.67)}} & \shortstack{0.16\\[-1pt]{\tiny (0.16)}} & \shortstack{0.071\\[-1pt]{\tiny (0.072)}} & \shortstack{0.058\\[-1pt]{\tiny (0.059)}} & \shortstack{0.053\\[-1pt]{\tiny (0.054)}} & \shortstack{0.051\\[-1pt]{\tiny (0.053)}}\\[1pt]
24 & \cellcolor{yellow!25}\shortstack{0.90\\[-1pt]{\tiny (0.90)}} & \shortstack{0.31\\[-1pt]{\tiny (0.32)}} & \shortstack{0.11\\[-1pt]{\tiny (0.11)}} & \shortstack{0.068\\[-1pt]{\tiny (0.070)}} & \shortstack{0.058\\[-1pt]{\tiny (0.059)}} & \shortstack{0.052\\[-1pt]{\tiny (0.054)}}\\[1pt]
28 & \cellcolor{green!18}\shortstack{\textbf{0.98}\\[-1pt]{\tiny (0.98)}} & \cellcolor{yellow!25}\shortstack{0.51\\[-1pt]{\tiny (0.51)}} & \shortstack{0.17\\[-1pt]{\tiny (0.17)}} & \shortstack{0.083\\[-1pt]{\tiny (0.085)}} & \shortstack{0.062\\[-1pt]{\tiny (0.066)}} & \shortstack{0.058\\[-1pt]{\tiny (0.059)}}\\[1pt]
\hline\end{tabular}}
\end{minipage}\hfill
\begin{minipage}[t]{0.245\textwidth}\centering
{\scriptsize\textbf{Top-hat}}\\[1pt]
\resizebox{\textwidth}{!}{\setlength{\tabcolsep}{2pt}\renewcommand{\arraystretch}{0.9}
\begin{tabular}{c|cccccc}\hline
$A$ & 2 & 4 & 6 & 8 & 10 & 12\\\hline
0 & \cellcolor{blue!10}\shortstack{0.051\\[-1pt]{\tiny (0.053)}} & \cellcolor{blue!10}\shortstack{0.051\\[-1pt]{\tiny (0.053)}} & \cellcolor{blue!10}\shortstack{0.051\\[-1pt]{\tiny (0.053)}} & \cellcolor{blue!10}\shortstack{0.051\\[-1pt]{\tiny (0.053)}} & \cellcolor{blue!10}\shortstack{0.051\\[-1pt]{\tiny (0.053)}} & \cellcolor{blue!10}\shortstack{0.051\\[-1pt]{\tiny (0.053)}}\\[1pt]
4 & \shortstack{0.053\\[-1pt]{\tiny (0.054)}} & \shortstack{0.051\\[-1pt]{\tiny (0.051)}} & \shortstack{0.049\\[-1pt]{\tiny (0.049)}} & \shortstack{0.048\\[-1pt]{\tiny (0.049)}} & \shortstack{0.049\\[-1pt]{\tiny (0.049)}} & \shortstack{0.049\\[-1pt]{\tiny (0.050)}}\\[1pt]
8 & \shortstack{0.18\\[-1pt]{\tiny (0.19)}} & \shortstack{0.076\\[-1pt]{\tiny (0.076)}} & \shortstack{0.057\\[-1pt]{\tiny (0.058)}} & \shortstack{0.052\\[-1pt]{\tiny (0.053)}} & \shortstack{0.051\\[-1pt]{\tiny (0.051)}} & \shortstack{0.049\\[-1pt]{\tiny (0.050)}}\\[1pt]
12 & \cellcolor{yellow!25}\shortstack{0.71\\[-1pt]{\tiny (0.71)}} & \shortstack{0.25\\[-1pt]{\tiny (0.26)}} & \shortstack{0.11\\[-1pt]{\tiny (0.11)}} & \shortstack{0.070\\[-1pt]{\tiny (0.070)}} & \shortstack{0.059\\[-1pt]{\tiny (0.059)}} & \shortstack{0.054\\[-1pt]{\tiny (0.054)}}\\[1pt]
16 & \cellcolor{green!18}\shortstack{\textbf{0.98}\\[-1pt]{\tiny (0.98)}} & \cellcolor{yellow!25}\shortstack{0.62\\[-1pt]{\tiny (0.62)}} & \shortstack{0.27\\[-1pt]{\tiny (0.27)}} & \shortstack{0.12\\[-1pt]{\tiny (0.13)}} & \shortstack{0.076\\[-1pt]{\tiny (0.078)}} & \shortstack{0.064\\[-1pt]{\tiny (0.065)}}\\[1pt]
20 & \cellcolor{green!18}\shortstack{\textbf{1.00}\\[-1pt]{\tiny (1.00)}} & \cellcolor{green!18}\shortstack{\textbf{0.92}\\[-1pt]{\tiny (0.92)}} & \cellcolor{yellow!25}\shortstack{0.55\\[-1pt]{\tiny (0.55)}} & \shortstack{0.26\\[-1pt]{\tiny (0.26)}} & \shortstack{0.13\\[-1pt]{\tiny (0.14)}} & \shortstack{0.086\\[-1pt]{\tiny (0.088)}}\\[1pt]
24 & \cellcolor{green!18}\shortstack{\textbf{1.00}\\[-1pt]{\tiny (1.00)}} & \cellcolor{green!18}\shortstack{\textbf{0.99}\\[-1pt]{\tiny (0.99)}} & \cellcolor{yellow!25}\shortstack{0.81\\[-1pt]{\tiny (0.81)}} & \shortstack{0.47\\[-1pt]{\tiny (0.47)}} & \shortstack{0.25\\[-1pt]{\tiny (0.25)}} & \shortstack{0.14\\[-1pt]{\tiny (0.14)}}\\[1pt]
28 & \cellcolor{green!18}\shortstack{\textbf{1.00}\\[-1pt]{\tiny (1.00)}} & \cellcolor{green!18}\shortstack{\textbf{1.00}\\[-1pt]{\tiny (1.00)}} & \cellcolor{green!18}\shortstack{\textbf{0.95}\\[-1pt]{\tiny (0.95)}} & \cellcolor{yellow!25}\shortstack{0.70\\[-1pt]{\tiny (0.70)}} & \shortstack{0.41\\[-1pt]{\tiny (0.41)}} & \shortstack{0.23\\[-1pt]{\tiny (0.23)}}\\[1pt]
\hline\end{tabular}}
\end{minipage}\hfill
\begin{minipage}[t]{0.245\textwidth}\centering
{\scriptsize\textbf{Axion (SHM)}}\\[1pt]
\resizebox{\textwidth}{!}{\setlength{\tabcolsep}{2pt}\renewcommand{\arraystretch}{0.9}
\begin{tabular}{c|cccccc}\hline
$A$ & 2 & 4 & 6 & 8 & 10 & 12\\\hline
0 & \cellcolor{blue!10}\shortstack{0.051\\[-1pt]{\tiny (0.053)}} & \cellcolor{blue!10}\shortstack{0.051\\[-1pt]{\tiny (0.053)}} & \cellcolor{blue!10}\shortstack{0.051\\[-1pt]{\tiny (0.053)}} & \cellcolor{blue!10}\shortstack{0.051\\[-1pt]{\tiny (0.053)}} & \cellcolor{blue!10}\shortstack{0.051\\[-1pt]{\tiny (0.053)}} & \cellcolor{blue!10}\shortstack{0.051\\[-1pt]{\tiny (0.053)}}\\[1pt]
4 & \shortstack{0.050\\[-1pt]{\tiny (0.051)}} & \shortstack{0.049\\[-1pt]{\tiny (0.049)}} & \shortstack{0.048\\[-1pt]{\tiny (0.049)}} & \shortstack{0.048\\[-1pt]{\tiny (0.049)}} & \shortstack{0.048\\[-1pt]{\tiny (0.049)}} & \shortstack{0.048\\[-1pt]{\tiny (0.049)}}\\[1pt]
8 & \shortstack{0.092\\[-1pt]{\tiny (0.093)}} & \shortstack{0.059\\[-1pt]{\tiny (0.059)}} & \shortstack{0.052\\[-1pt]{\tiny (0.052)}} & \shortstack{0.050\\[-1pt]{\tiny (0.051)}} & \shortstack{0.048\\[-1pt]{\tiny (0.049)}} & \shortstack{0.048\\[-1pt]{\tiny (0.049)}}\\[1pt]
12 & \shortstack{0.36\\[-1pt]{\tiny (0.36)}} & \shortstack{0.094\\[-1pt]{\tiny (0.095)}} & \shortstack{0.064\\[-1pt]{\tiny (0.065)}} & \shortstack{0.055\\[-1pt]{\tiny (0.056)}} & \shortstack{0.051\\[-1pt]{\tiny (0.052)}} & \shortstack{0.049\\[-1pt]{\tiny (0.051)}}\\[1pt]
16 & \cellcolor{yellow!25}\shortstack{0.81\\[-1pt]{\tiny (0.81)}} & \shortstack{0.24\\[-1pt]{\tiny (0.24)}} & \shortstack{0.099\\[-1pt]{\tiny (0.10)}} & \shortstack{0.068\\[-1pt]{\tiny (0.070)}} & \shortstack{0.056\\[-1pt]{\tiny (0.057)}} & \shortstack{0.052\\[-1pt]{\tiny (0.053)}}\\[1pt]
20 & \cellcolor{green!18}\shortstack{\textbf{0.99}\\[-1pt]{\tiny (0.99)}} & \cellcolor{yellow!25}\shortstack{0.52\\[-1pt]{\tiny (0.52)}} & \shortstack{0.20\\[-1pt]{\tiny (0.20)}} & \shortstack{0.096\\[-1pt]{\tiny (0.100)}} & \shortstack{0.070\\[-1pt]{\tiny (0.071)}} & \shortstack{0.058\\[-1pt]{\tiny (0.060)}}\\[1pt]
24 & \cellcolor{green!18}\shortstack{\textbf{1.00}\\[-1pt]{\tiny (1.00)}} & \cellcolor{yellow!25}\shortstack{0.80\\[-1pt]{\tiny (0.80)}} & \shortstack{0.37\\[-1pt]{\tiny (0.37)}} & \shortstack{0.17\\[-1pt]{\tiny (0.17)}} & \shortstack{0.093\\[-1pt]{\tiny (0.096)}} & \shortstack{0.069\\[-1pt]{\tiny (0.071)}}\\[1pt]
28 & \cellcolor{green!18}\shortstack{\textbf{1.00}\\[-1pt]{\tiny (1.00)}} & \cellcolor{green!18}\shortstack{\textbf{0.95}\\[-1pt]{\tiny (0.95)}} & \cellcolor{yellow!25}\shortstack{0.59\\[-1pt]{\tiny (0.59)}} & \shortstack{0.29\\[-1pt]{\tiny (0.29)}} & \shortstack{0.14\\[-1pt]{\tiny (0.14)}} & \shortstack{0.089\\[-1pt]{\tiny (0.090)}}\\[1pt]
\hline\end{tabular}}
\end{minipage}
\end{table*}

\section{Summary}
In this paper, we outline a general test for narrow positive signals of unknown line shape
on a large, slowly varying background which also has unknown shape. The assumptions are that
the noise is initially Gaussian and bin fluctuations are independent and have a standard deviation that is either constant or linear in the background amplitude,
$\sigma_i = \sigma_0 + \sigma_1 b_i$, where $i$ is a bin index and $b_i$ is the background amplitude in bin $i$. We use the test statistic SQUARES to search for
a deviation from a smooth background with noise. SQUARES is calculated
after the background has been removed with a filter for which we choose here the Savitzky--Golay (SG) filter. We apply corrections to the original SQUARES distribution required due to the application of a filter. We demonstrate our approach on MADMAX-like mock spectra.

The filtering of the background has several effects:
\begin{itemize}
  \item The filter weakens the signal.
  \item The filter introduces correlations between the residuals. With heteroscedastic noise, correcting for the filter alone is no
        longer enough to correct these.
\end{itemize}

To allow for a general test, we remove the correlations \emph{before} testing.
To achieve this, we proceed as follows:
\begin{enumerate}
  \item \textbf{Fourier whitening.} The residuals are calculated a $r=Gx$, with $x$ the original bin data and $G=I-S$, where $S$ is the matrix representation of the filter. Away from the edges, $G$ is circulant, so
        a DFT diagonalises it. Each retained Fourier mode is divided by
        $G(f)$. Modes with $|G(f)|^2 < \tau \max_{f'} |G(f')|^2$ are
        discarded; this cut depends only on the filter.  
        
        We have developed a correction to the probability distribution of the SQUARES statistic to account for this procedure and have tested the resultant workflow in detail.
Small values of the cut on $\tau$ brings in a different problem: the finite spectrum leaves a boundary term near the edges, and dividing by
 small $G(f)$ amplifies it. We have developed an algorithmic procedure for setting $\tau$ and also for correcting for the edge effects.

  \item \textbf{Heteroscedastic noise.}. With $\sigma_i = \sigma_0 + \sigma_1 b_i$, we extract $\sigma_0$ and $\sigma_1$
        from the data, with a windowed quadratic fits. The data are then divided
        by $\hat\sigma_i$, the fitted value, and the inversion uses the original circulant $G$ on
        $D^{-1}\rho = r$, and the result is rescaled:
        \[
          c = D\, F^\dagger P_{\mathcal M}\!\left[\frac{F(r)}{G}\right],
          \qquad D = \mathrm{diag}(\hat\sigma_i^{-1}).
        \]
\end{enumerate}

Here, $F(r)$ is the DFT of the residuals, and $P_{\mathcal M}$ is the mode selection operator.

We have tested out procedure on mock data both with, and without, signal injected and
the results are summarized in Table~\ref{tab:E2}.  The calculations were performed for different amplitudes $A$ and widths $w$ of the signal, with $A$ ranging from $0$ (no signal) to $28$, in units of $\sigma$ of the noise.  We have also considered four different signal shapes as discussed in the main body of this paper.  The top set of results is for the case where the signal is added to unit normal i.i.d. data, while the lower set of results is for a signal residing on a large background with homoscedactic noise. As is seen from a comparison, the performance of the signal detection is very similar, indicating that our background filtering and whitening scheme, together with the updated SQUARES statistic distribution, works well.

 In conclusion, we have a well-calibrated, general test for a narrow signal of unkown shape on a large and noisy background.

\section*{Acknowledgements}

We have used Claude from Anthropic to prepare this document:

1. For plotting aesthetics and aesthetics of flowcharts and aesthetics of tables .

2. Debugging codes (both the scientific code and the  latex error ) .

3. Calculation of $E_q$ in Appendix G and in deriving the 2nd order correction.

4. Refactoring code written in separate parts and connecting it into one pipeline. 

All ideas (starting from the choice of test statistic, the Fourier mode removal, regularization of the background leakage, pre-normalization of heterscedactic noise, the whitening procedure, handling of boundary artifacts, the usage of two different nulls distirbutions as testing to diagnose etc.) were the ideas of the authors listed under the title.

 We are grateful to Dr. Oliver Schulz and Dr. Benjamin Cox (Max Planck Institute for Physics) for several fruitful discussions. 

\section*{Code and data availability}
The code that generates all figures and table of this paper is publicly available in the \href{https://github.com/SutirthaMukherjee2004/MadmaxRuns/}{GitHub repository}. For the SG filter and three alternative smoothers~\citep{Schmid2022,Eilers2003}, over all their degrees and strengths, we have run mock simulations with the method described in this paper, for both noise models and all noise levels, at every threshold studied. The results of these runs and scans, including the $p$-value distributions under $\mathcal H_0^{\rm filt}$ and $\mathcal H_0^{\rm iid}$, will be made available \href{https://github.com/SutirthaMukherjee2004/MadmaxRuns/}{here}, so that the results for every filter setting can be checked independently.

\clearpage
\onecolumn
\appendix
\makeatletter
\renewcommand\section{\@startsection{section}{1}{\z@}{-3.5ex plus -1ex minus -.2ex}{2.3ex plus .2ex}{\centering\normalfont\large\bfseries}}
\makeatother

\FloatBarrier
\section{Derivation of the noise-variance estimate}
\label{app:sigma}

This appendix derives the expectation of the squared residual on which the fit of $\sigma_0$ and $\sigma_1$, Eqs.~(\ref{eq:s5})--(\ref{eq:s6}), is based. Row $i$ of $\mathbf r=G\mathbf x=G\mathbf b+G\mathbf n$ reads
\begin{equation}
\begin{gathered}
r_i=\sum_jG_{ij}x_j=(G\mathbf b)_i+\sum_j G_{ij}n_j\simeq\sum_j G_{ij}n_j,\\
\E[r_i]=(G\mathbf b)_i+\sum_jG_{ij}\underbrace{\E[n_j]}_{0}\simeq0 .
\end{gathered}
\label{eq:s1}
\end{equation}
The first term, $(G\mathbf b)_i$, is the part of the background that the smoother misses; by condition (\ref{C3}) it is negligible, and its size is derived in \ref{app:tol}, Eq.~(\ref{eq:t6}). The second term is the filtered noise: a weighted sum of the noise in the bins $j$ that the filter combines with bin $i$, with the weights $G_{ij}$.

\begin{itemize}
\item \textbf{Variance of the residual:} Since $\E[r_i]\simeq0$, the variance of $r_i$ is $\E[r_i^2]$. The square of the sum is written as a double sum, and the expectation is taken term by term:
\begin{align}
\E[r_i^2]&\simeq\E\!\left[\Big(\sum_j G_{ij}n_j\Big)\Big(\sum_k G_{ik}n_k\Big)\right]\nonumber\\
&=\sum_{j,k}G_{ij}G_{ik}\,\E[n_jn_k]\nonumber\\
&=\sum_j G_{ij}^2\sigma_j^2\nonumber\\
&=\sum_j G_{ij}^2\big(\sigma_0+b_j\sigma_1\big)^2 .
\label{eq:s2}
\end{align}
The second line uses that the weights $G_{ij}$ are fixed numbers, so that the expectation acts only on the noise. The third line uses that the noise in different bins is independent, $\E[n_jn_k]=\sigma_j^2\delta_{jk}$, Eq.~(\ref{C1}): of the double sum only the terms $j=k$ survive. The fourth line inserts the linear noise model. Equation~(\ref{eq:s2}) is exact apart from the neglected $(G\mathbf b)_i$; it states that the variance of the residual in bin $i$ is the sum of the noise variances $\sigma_j^2$ of the neighbouring bins, each weighted by $G_{ij}^2$.

\item \textbf{Local smoothness:} $G_{ij}\neq0$ only for the bins inside the filter window, $|i-j|\leq m$. If the background changes little across this window, $b_j\simeq b_i$, then $\sigma_j\simeq\sigma_i$ for every bin in the sum, and $\sigma_i^2$ can be taken out of it (the tolerance of this approximation is derived and quantified in \ref{app:tol}):
\begin{align}
\E[r_i^2\mid b_i]&\simeq\big(\sigma_0+b_i\sigma_1\big)^2\sum_j G_{ij}^2\nonumber\\
&=q\,(\sigma_0+b_i\sigma_1)^2 .
\label{eq:s3}
\end{align}
Here $\E[\,\cdot\mid b_i]$ denotes the expectation over the noise for a given background level $b_i$ at bin $i$, and $q=\sum_jG_{ij}^2=\sum_dg_d^2$, Eq.~(\ref{C4}), is the variance that passes the residual filter when its input is white noise of unit variance: the part $1-q$ is absorbed by the smoother into $\widehat{\mathbf b}$. For SG, $q=1-S_0$ with $S_0$ the central smoothing weight (\ref{app:tol}, Eq.~(\ref{eq:t3a})); for $n=4$, $m=64$, $q=0.973$.

\item \textbf{Fitted background:} The true $b_i$ is not known and is replaced by the fitted $\widehat b_i\simeq b_i$, Eq.~(\ref{C3}),
\begin{equation}
\E[r_i^2\mid\widehat b_i]\simeq q\,(\sigma_0+\sigma_1\widehat b_i)^2 .
\label{eq:s4}
\end{equation}
The error of this replacement, $\delta\widehat b_i/b_i\sim(\sigma_i/b_i)/\sqrt{N_{\rm eff}}$, is given in \ref{app:whiten}, Eq.~(\ref{eq:w18}). Equation~(\ref{eq:s4}) states that the squared residuals scatter around $q\,(\sigma_0+\sigma_1\widehat b_i)^2$; a fit of $r_i^2$ against $\widehat b_i$, Eqs.~(\ref{eq:s5})--(\ref{eq:s6}), therefore determines $\sigma_0$ and $\sigma_1$.

\end{itemize}
\FloatBarrier
\section{Tolerance of the local-smoothness approximation $b_j\simeq b_i$}
\label{app:tol}

The approximation $b_j\simeq b_i$ in Eq.~(\ref{eq:s3}) neglects two effects: the noise variance changes inside the filter window (for heteroscedastic noise only), and the smoother leaves a small part $(G\mathbf b)_i$ of the background in the residual. This appendix gives the exact expression for both, a bound and a Taylor estimate of each, and their values for our simulations.

\begin{itemize}
\item \textbf{Exact expression:} Keeping $(G\mathbf b)_i$ in Eq.~(\ref{eq:s1}),
\begin{equation*}
\E[r_i^2]=(G\mathbf b)_i^2+2(G\mathbf b)_i\sum_jG_{ij}\underbrace{\E[n_j]}_{0}+\sum_jG_{ij}^2\sigma_j^2 .
\end{equation*}
With $G_{ij}=g_{i-j}$, which vanishes for $|i-j|>m$, we write $j=i+d$ and use the symmetry $g_{-d}=g_d$ of the kernel. Separating the central term $d=0$ and writing $\sigma_{i+d}^2=\sigma_i^2+(\sigma_{i+d}^2-\sigma_i^2)$,
\begin{equation}
\begin{aligned}
\E[r_i^2]&=(G\mathbf b)_i^2+\sum_{|d|\leq m}g_d^2\,\sigma_{i+d}^2\\
&=(G\mathbf b)_i^2+\sigma_i^2\underbrace{\sum_{|d|\leq m}g_d^2}_{q}+\sum_{0<|d|\leq m}g_d^2\big(\sigma_{i+d}^2-\sigma_i^2\big)\\
&\equiv q\sigma_i^2(1+\varepsilon_i)+(G\mathbf b)_i^2,
\end{aligned}
\label{eq:t1}
\end{equation}
\begin{equation}
\varepsilon_i=\frac1q\sum_{0<|d|\leq m}g_d^2\left(\frac{\sigma_{i+d}^2}{\sigma_i^2}-1\right).
\label{eq:t2}
\end{equation}
If equation~(\ref{eq:t1}) compared with Eq.~(\ref{eq:s3}), it contains two corrections: the relative error $\varepsilon_i$, caused by the change of the noise variance across the window, which vanishes for homoscedastic noise ($\sigma_{i+d}=\sigma_i$), and the additive term $(G\mathbf b)_i^2$ from the background that the smoother misses. The sum in Eq.~(\ref{eq:t1}) contains only the bins inside the filter window, $|i-j|\leq m$, so $b_j\simeq b_i$ is required only within this window; the variation of $b$ across the whole spectrum is what the fit (\ref{eq:s6}) uses to separate $\sigma_0$ and $\sigma_1$.

\item \textbf{Bound:} Here $S_d$ is the weight with which the smoother $S$ takes bin $i+d$ into the fitted background at bin $i$, $S_0$ is its central weight, and $g_d=\delta_{d0}-S_d$ is the corresponding weight of $G=I-S$. For SG, therefore, $g_0=1-S_0$ and $g_{d\neq0}=-S_d$. The SG weights are the central row of the least-squares projection matrix $P=X(X^{\rm T}X)^{-1}X^{\rm T}$ of the window, where $X$ is the $(2m+1)\times(n+1)$ matrix of the powers $d^k$, $k=0,\dots,n$. Since $P^2=P$ and $P^{\rm T}=P$, its central diagonal element equals the sum of the squares of its central row, $S_0=P_{00}=\sum_dP_{0d}P_{d0}=\sum_dS_d^2$. Hence
\begin{equation}
\begin{aligned}
q&=\sum_dg_d^2=(1-S_0)^2+\sum_{d\neq0}S_d^2\\
&=(1-S_0)^2+S_0-S_0^2=1-S_0,\\
\sum_{d\neq0}g_d^2&=\sum_{d\neq0}S_d^2=S_0(1-S_0).
\end{aligned}
\label{eq:t3a}
\end{equation}
The off-centre weights therefore carry only the small fraction $S_0$ of $q$. To bound the bracket in Eq.~(\ref{eq:t2}), we write the relative change of the background across the window as $\delta_{i,d}=(b_{i+d}-b_i)/b_i$. With $\sigma_i=\sigma_0+b_i\sigma_1$,
\begin{equation*}
\frac{\sigma_{i+d}}{\sigma_i}-1=\frac{\sigma_1(b_{i+d}-b_i)}{\sigma_i}=a_i\,\delta_{i,d},\qquad a_i=\frac{\sigma_1b_i}{\sigma_i}\in[0,1],
\end{equation*}
where $a_i$ is the share of the noise that scales with the background ($a_i=0$ for homoscedastic noise, $a_i=1$ for $\sigma_0=0$). Then $\sigma_{i+d}^2/\sigma_i^2-1=(1+a_i\delta_{i,d})^2-1=2a_i\delta_{i,d}+a_i^2\delta_{i,d}^2$, whose modulus is at most $2\Delta_i+\Delta_i^2$, with $\Delta_i$ the largest relative change of the background across the window. Inserting this in Eq.~(\ref{eq:t2}) and using Eq.~(\ref{eq:t3a}), $|\varepsilon_i|\leq q^{-1}S_0(1-S_0)(2\Delta_i+\Delta_i^2)$, i.e.
\begin{equation}
\begin{gathered}
|\varepsilon_i|\leq S_0\big(2\Delta_i+\Delta_i^2\big),\qquad \Delta_i\equiv\max_{|d|\leq m}\frac{|b_{i+d}-b_i|}{b_i},\\
|\varepsilon_i|\leq\varepsilon_{\max}\ \Longleftarrow\ \Delta_i\leq\sqrt{1+\varepsilon_{\max}/S_0}-1 ,
\end{gathered}
\label{eq:t3}
\end{equation}
where the second line follows from solving $S_0[(1+\Delta_i)^2-1]\leq\varepsilon_{\max}$ for $\Delta_i$; $\varepsilon_i=0$ for $\sigma_1=0$. For $n=4$, $m=64$: $S_0=0.027$, so $\varepsilon_{\max}=1\%$ allows $\Delta_i\leq0.17$, i.e.\ the background may change by up to 17\,\% across the 129 bins of the window while the variance of Eq.~(\ref{eq:s3}) is still correct to 1\,\%.

\item \textbf{Taylor estimate:} For a smooth background, $b_{i+d}=b_i+b_i'd+\tfrac12b_i''d^2+O(d^3)$, with the derivatives taken per bin. The largest change across the window is reached at $|d|=m$, which gives the estimate
\begin{equation}
\Delta_i\simeq\frac{|b_i'|\,m+\tfrac12|b_i''|\,m^2}{b_i}.
\label{eq:t4}
\end{equation}
For $\varepsilon_i$, the same expansion gives $\sigma_{i+d}=\sigma_i+\sigma_1(b_i'd+\tfrac12b_i''d^2)+O(d^3)$ and
\begin{equation*}
\frac{\sigma_{i+d}^2}{\sigma_i^2}-1=\frac{2\sigma_1}{\sigma_i}\Big(b_i'd+\tfrac12b_i''d^2\Big)+\frac{\sigma_1^2b_i'^2}{\sigma_i^2}d^2+O(d^3).
\end{equation*}
Inserted in Eq.~(\ref{eq:t2}) with $g_d^2=S_d^2$ for $d\neq0$, the terms odd in $d$ cancel because $S_{-d}=S_d$, and only the terms in $d^2$ remain:
\begin{equation}
\varepsilon_i\simeq\frac{\sigma_1}{\sigma_i}\Big(b_i''+\frac{\sigma_1b_i'^2}{\sigma_i}\Big)\langle d^2\rangle,\qquad \langle d^2\rangle\equiv\frac1q\sum_{d\neq0}S_d^2d^2 ,
\label{eq:t5}
\end{equation}
with $\langle d^2\rangle=10.6$ for $n=4$, $m=64$. To this order $\varepsilon_i$ depends on the curvature $b_i''$ and on the square of the slope, not on the slope itself.

\item \textbf{Residual background:} The background left in the residual follows from the same Taylor expansion, now around bin $i$ and to all orders. Since $G_{ij}=g_{i-j}$, $(G\mathbf b)_i=\sum_jg_{i-j}b_j=\sum_dg_d\,b_{i-d}$, and with $b_{i-d}=\sum_{p\geq0}b_i^{(p)}(-d)^p/p!$,
\begin{equation}
\begin{gathered}
(G\mathbf b)_i=\sum_{p\geq0}\frac{b_i^{(p)}}{p!}M_p\simeq\frac{b_i^{(p_*)}}{p_*!}M_{p_*},\qquad M_p\equiv\sum_dg_d(-d)^p,\\
p_*=\begin{cases}n+1,& n\text{ odd},\\ n+2,& n\text{ even}.\end{cases}
\end{gathered}
\label{eq:t6}
\end{equation}
$M_p$ is the $p$-th moment of the residual kernel $g_d$, i.e.\ the response of the residual filter to the term $(-d)^p$ of the local Taylor polynomial of the background: the $p$-th derivative $b_i^{(p)}$ enters $(G\mathbf b)_i$ with the weight $M_p/p!$. $M_0=\sum_dg_d=1-\sum_dS_d=0$, because the smoother has unit gain. $M_p=0$ for $1\leq p\leq n$, because an SG filter of degree $n$ reproduces every polynomial of degree $\leq n$ exactly, so that $\sum_dS_d(-d)^p=0^p=0$ and $M_p=0^p-\sum_dS_d(-d)^p=0$. $M_p=0$ for every odd $p$, because $g_d$ is symmetric. The first non-vanishing moment is therefore the smallest even $p$ larger than $n$, which is $p_*$; the higher terms of the sum are smaller for a background that varies slowly across the window. For $n=4$, $m=64$: $p_*=6$, $M_6=-1.56\times10^9$ (in units of bin$^6$).

The same moments determine the transfer function. With $\omega$ in radians per bin, $G(\omega)=\sum_dg_de^{-\mathrm i\omega d}$, and expanding $e^{-\mathrm i\omega d}=\sum_p(\mathrm i\omega)^p(-d)^p/p!$,
\begin{equation*}
G(\omega)=\sum_{p\geq0}\frac{(\mathrm i\omega)^p}{p!}M_p\simeq\frac{(\mathrm i\omega)^{p_*}}{p_*!}M_{p_*} .
\end{equation*}
$G(\omega)$ is real because $g_d$ is symmetric, so a ripple $b_j=A\sin\omega j$ passes the filter as $(G\mathbf b)_j=A\,G(\omega)\sin\omega j$, with
\begin{equation}
|G(\omega)|\simeq\frac{\omega^{p_*}|M_{p_*}|}{p_*!}.
\label{eq:t7}
\end{equation}
This is the low-frequency behaviour $|G(f)|^2\propto f^{2p_*}$ used in Sec.~\ref{sec:fourier} and \ref{app:tausafe}. The fastest ripple of Eq.~(\ref{eq:bkg}), $\sin(f/0.1\,\mathrm{MHz})$, has $\omega=2\,\mathrm{kHz}/0.1\,\mathrm{MHz}=0.02$ radians per bin (a period of $2\pi\times0.1$~MHz, i.e.\ 314 bins), so that Eq.~(\ref{eq:t7}) gives $|G(\omega)|\simeq0.02^6\times1.56\times10^9/720=1.4\times10^{-4}$, against $1.3\times10^{-4}$ from the exact sum $\sum_dg_d\cos(\omega d)$.

\item \textbf{Our simulations:} For Eq.~(\ref{eq:bkg}) (Fig.~\ref{fig:tol}): $\Delta_i$ has median $6.7\times10^{-3}$ and maximum $0.075$ (at the low-frequency end); $|\varepsilon_i|\leq9.5\times10^{-6}$, in agreement with Eq.~(\ref{eq:t5}); $|(G\mathbf b)_i|/\sigma_i\leq1.4\times10^{-4}$ ($\sigma/b_{\rm med}=0.12\%$) and $\leq9.8\times10^{-7}$ ($17.3\%$). For measured data the same quantities are evaluated with $\widehat b$; the sliding mean of $r_i/\widehat\sigma_i$ over $2m+1$ bins provides a further check, and in our simulations its background part is at most $6\times10^{-3}$ of its noise spread. Features narrower than the window (kinks, steps, resonances) raise $\Delta_i$ and $|(G\mathbf b)_i|/\sigma_i$ locally.

\end{itemize}
\begin{figure*}[!htbp]
\centering
\includegraphics[width=\textwidth]{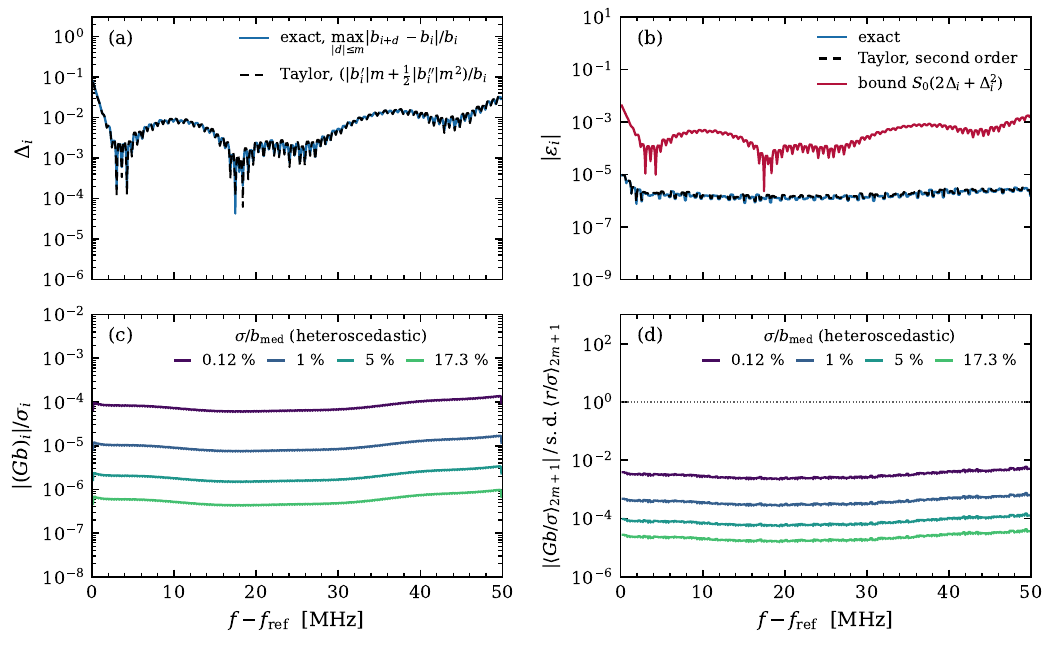}
\caption{Tolerance of $b_j\simeq b_i$ for the background of Eq.~(\ref{eq:bkg}) and SG with $n=4$, $m=64$. (a) $\Delta_i$, exact and from Eq.~(\ref{eq:t4}). (b) $|\varepsilon_i|$ for heteroscedastic noise from Eqs.~(\ref{eq:t2}) and (\ref{eq:t5}), with the bound of Eq.~(\ref{eq:t3}). (c) $|(G\mathbf b)_i|/\sigma_i$ for the four heteroscedastic noise levels. (d) Sliding mean of $(G\mathbf b)_i/\sigma_i$ over $2m+1$ bins, divided by the standard deviation of the sliding mean of $r_i/\sigma_i$ for noise only. Panels (b)--(d) show the local maximum over the window.}
\label{fig:tol}
\end{figure*}

\FloatBarrier
\section{Derivation of the pre-normalised whitening}
\label{app:whiten}

First, the normalisation makes the input noise approximately unit variance. Since $\bm u=\bm\mu+\bm\epsilon$,
\begin{equation}
\E\epsilon_i=0,\qquad \E u_i=\mu_i,
\label{eq:w1}
\end{equation}
\begin{equation}
\E[u_iu_j]=\mu_i\mu_j+\E[\epsilon_i\epsilon_j]=\frac{b_ib_j}{\hat\sigma_i\hat\sigma_j}+\E[\epsilon_i\epsilon_j],
\label{eq:w2}
\end{equation}
\begin{equation}
\E u_i\,\E u_j=\mu_i\mu_j=\frac{b_ib_j}{\hat\sigma_i\hat\sigma_j},
\label{eq:w3}
\end{equation}
\begin{equation}
\Cov(u_i,u_j)=\E[\epsilon_i\epsilon_j]=\frac{\sigma_i^2}{\hat\sigma_i\hat\sigma_j}\delta_{ij}=\frac{\sigma_i^2}{\hat\sigma_i^2}\delta_{ij}\simeq\delta_{ij}.
\label{eq:w4}
\end{equation}
Explicitly, with $\bm\mu$ deterministic, $\E\epsilon_i=0$ and $\hat\sigma_i$ held fixed,
\begin{align}
\E[u_iu_j]&=\E\big[(\mu_i+\epsilon_i)(\mu_j+\epsilon_j)\big]\nonumber\\
&=\mu_i\mu_j+\mu_i\underbrace{\E\epsilon_j}_{0}+\mu_j\underbrace{\E\epsilon_i}_{0}+\E[\epsilon_i\epsilon_j],\nonumber\\
\Cov(u_i,u_j)&=\E[u_iu_j]-\E u_i\,\E u_j=\E[\epsilon_i\epsilon_j]\nonumber\\
&=\frac{\E[n_in_j]}{\hat\sigma_i\hat\sigma_j}\overset{(\ref{C1})}{=}\frac{\sigma_i^2\delta_{ij}}{\hat\sigma_i\hat\sigma_j}=\frac{\sigma_i^2}{\hat\sigma_i^2}\delta_{ij}\ \xrightarrow{\ \hat\sigma_i\simeq\sigma_i\ }\ \delta_{ij}.
\label{eq:w4x}
\end{align}
Since $\hat\sigma_i$ is estimated from the same spectrum, the last step holds only up to Eq.~(\ref{eq:w18}); the complete chain is therefore calibrated by Monte Carlo under $\mathcal H_0^{\rm filt}$.

The background term cancels between (\ref{eq:w2}) and (\ref{eq:w3}), exactly as before. The difference is that after normalisation the mean background is $\bm\mu=D\bm b$, so the old condition $S\bm b\simeq\bm b$ does not by itself imply $S\bm\mu\simeq\bm\mu$. With the rescaled smoother in (\ref{C7}),
\begin{align}
S'\bm\mu&=DSD^{-1}(D\bm b)=DS\bm b\simeq D\bm b=\bm\mu, \label{eq:w5}\\
\E[\bm\rho]&=G'\bm\mu=(I-S')\bm\mu\simeq0. \label{eq:w6}
\end{align}
Thus the residual is again centered on zero. Moreover,
\begin{equation}
\bm\rho=G'\bm u=DGD^{-1}(D\bm x)=DG\bm x=D\bm r,\qquad \rho_i=\frac{r_i}{\hat\sigma_i}.
\label{eq:w7}
\end{equation}
Multiplying (\ref{eq:w7}) by $D^{-1}$ gives, exactly,
\begin{equation}
D^{-1}\bm\rho=D^{-1}(DG\bm x)=(D^{-1}D)G\bm x=G\bm x.
\tag{\ref{eq:w7}a}\label{eq:w7a}
\end{equation}
In the $\sigma_0=0$ limit, $\hat\sigma_i\simeq\hat b_i\hat\sigma_1$, so (\ref{eq:w7}) gives $\rho_i\simeq r_i/(\hat\sigma_1\hat b_i)$. If $\sigma_0\neq0$, one instead keeps $\rho_i=r_i/(\hat\sigma_0+\hat b_i\hat\sigma_1)$, so the residual is no longer proportional to $r_i/\hat b_i$.

The operator $G'$ is generally not shift-invariant because
\begin{equation}
G'_{ij}=\frac{1}{\hat\sigma_i}G_{ij}\hat\sigma_j=G_{ij}\frac{\hat\sigma_j}{\hat\sigma_i},
\label{eq:w8}
\end{equation}
so one cannot replace the old whitening by a direct division by a scalar $|G'(f)|$. However, the similarity form lets us keep the original FFT response $G(f)$ without constructing the full $G'$ matrix. Using (\ref{eq:w7a}) and $\bm x=\bm b+\bm n$,
\begin{equation}
D^{-1}\bm\rho=G\bm x=G\bm b+G\bm n\simeq G\bm n.
\label{eq:w9}
\end{equation}
The last step follows from $S\bm b\simeq\bm b$: $G\bm b=(I-S)\bm b=\bm b-S\bm b\simeq0$. For modes on which $G(f)\neq0$, (\ref{eq:w9}) can be inverted step by step. Since the original $G$ is shift-invariant,
\begin{subequations}\label{eq:w10}
\begin{align}
F(D^{-1}\bm\rho)(f)&\simeq F(G\bm n)(f)=G(f)\tilde n(f), \label{eq:w10a}\\
P_{\mathcal M}\!\left[\frac{F(D^{-1}\bm\rho)}{G}\right]&\simeq P_{\mathcal M}\tilde{\bm n}, \label{eq:w10b}\\
F^\dagger P_{\mathcal M}\!\left[\frac{F(D^{-1}\bm\rho)}{G}\right]&\simeq F^\dagger P_{\mathcal M}F\bm n\equiv Q_{\mathcal M}\bm n, \label{eq:w10c}\\
\bm c\equiv DF^\dagger P_{\mathcal M}\!\left[\frac{F(D^{-1}\bm\rho)}{G}\right]&\simeq DQ_{\mathcal M}\bm n, \label{eq:w10d}
\end{align}
\end{subequations}
with $Q_{\mathcal M}\equiv F^\dagger P_{\mathcal M}F$. Here $F(G\bm n)(f)=G(f)\tilde n(f)$ follows from the convolution theorem (equivalently, the DFT diagonalises the shift-invariant $G$). The approximations in (\ref{eq:w10a})--(\ref{eq:w10d}) originate from $G\bm b\simeq0$. The operator $P_{\mathcal M}$ is only the Fourier-space retain/discard mask defined in Sec.~\ref{sec:fourier}. Correspondingly, $Q_{\mathcal M}=F^\dagger P_{\mathcal M}F$ is the same operation written in the original spectral-bin space: take the DFT, set all modes outside $\mathcal M$ to zero, and inverse-transform. Thus $Q_{\mathcal M}\bm n$ is simply the band-limited version of $\bm n$, not a new physical filter. If all relevant nonzero modes are retained, $P_{\mathcal M}=I$ on that subspace, so $Q_{\mathcal M}=I$ and (\ref{eq:w10d}) reduces to $\bm c\simeq D\bm n=\bm\epsilon$. If modes are discarded, however,
\begin{subequations}
\begin{equation}
\Cov(\bm c)\simeq DQ_{\mathcal M}\,\mathrm{diag}(\sigma_i^2)\,Q_{\mathcal M}^\dagger D\simeq DQ_{\mathcal M}D^{-2}Q_{\mathcal M}^\dagger D,
\label{eq:w11a}
\end{equation}
which is generally not $I$ because the bin-dependent $D$ need not commute with the Fourier projection $Q_{\mathcal M}$. Thus $F^\dagger P_{\mathcal M}F\bm n\neq\bm n$ in general: truncation produces a projected noise field rather than the original $\bm n$. In the no-truncation limit $P_{\mathcal M}=I$, $\hat\sigma_i\simeq\sigma_i$ gives $\Cov(\bm c)\simeq I$, and the final unitary DFT obeys
\begin{equation}
\E[\tilde c(f)\tilde c(f')^*]\simeq\delta_{ff'}.
\label{eq:w11b}
\end{equation}
\end{subequations}
With a hard retained band, the same projection and complete transformation must therefore be applied to the null calibration; one should not claim exact i.i.d.\ coefficients based only on (\ref{eq:w11b}). The division is by the complex $G(f)$, not $|G(f)|$, because here the full filter, including its phase, is being inverted. The approximation $\hat\sigma_i\simeq\sigma_i$ is not needed for the inversion itself, but only when identifying the no-truncation covariance with the identity.

Without normalisation, the original heteroscedastic noise still couples DFT modes. Now $\sigma_j^2=(\sigma_0+b_j\sigma_1)^2$, so
\begin{align}
\E[\tilde n(f)\tilde n(f')^*]&=\frac1N\sum_j(\sigma_0+b_j\sigma_1)^2e^{-2\pi\mathrm{i}(f-f')j/N}\nonumber\\
&\equiv\sigma'^2(f-f'), \label{eq:w12}\\
\E[\tilde r(f)\tilde r(f')^*]&=G(f)\,\sigma'^2(f-f')\,G(f')^*. \label{eq:w13}
\end{align}
Therefore a direct comparison of the unnormalised residual to white noise remains incorrect whenever the noise scale varies with the background.

\begin{itemize}
\item \textbf{Sanity test:}
\item \textbf{(i) Why $S'$ fixes the centering problem:} The old residual mean after normalisation would be
\begin{equation}
\E[G\bm u]=G\bm\mu=\frac{\bm b}{\hat{\bm\sigma}}-S\!\left(\frac{\bm b}{\hat{\bm\sigma}}\right),
\label{eq:w14}
\end{equation}
which need not vanish even when $S\bm b\simeq\bm b$. In contrast, (\ref{eq:w5})--(\ref{eq:w6}) give $G'\bm\mu\simeq0$ directly from the original condition $S\bm b\simeq\bm b$.

\item \textbf{(ii) The revised noise parametrisation:} Under the same local-smoothness approximation used for the variance estimate,
\begin{equation}
\E[r_i^2\mid b_i]\simeq q\sigma_i^2=q(\sigma_0+b_i\sigma_1)^2,\qquad q\equiv\sum_jG_{ij}^2.
\label{eq:w15}
\end{equation}
This is the relation used to fit $\hat\sigma_0$ and $\hat\sigma_1$ in Eq.~(\ref{eq:s6}). In the first approximation $\sigma_0=0$,
\begin{equation}
\sigma_i=b_i\sigma_1,\qquad \E[r_i^2\mid b_i]\simeq q\sigma_1^2b_i^2,\qquad \rho_i\simeq\frac{r_i}{\hat\sigma_1\hat b_i}.
\label{eq:w16}
\end{equation}
The global factor $\hat\sigma_1$ fixes only the overall unit scale. If $\sigma_0\neq0$, the corresponding scaling is $\rho_i=r_i/(\hat\sigma_0+\hat b_i\hat\sigma_1)$.

\item \textbf{(iii) The estimated noise level $\hat\sigma_i$ is accurate:} For independent heteroscedastic noise,
\begin{equation}
\begin{gathered}
\Var(\hat b_i)=\sum_jS_{ij}^2\sigma_j^2\simeq\sigma_i^2\sum_jS_{ij}^2\equiv\frac{\sigma_i^2}{N_{\rm eff}},\\
N_{\rm eff}=\Big(\sum_jS_{ij}^2\Big)^{-1}.
\end{gathered}
\label{eq:w17}
\end{equation}
Hence
\begin{equation}
\frac{\delta\hat b_i}{b_i}\sim\frac{\sigma_i/b_i}{\sqrt{N_{\rm eff}}},\qquad
\frac{\delta\sigma_i}{\sigma_i}=\frac{b_i\sigma_1}{\sigma_0+b_i\sigma_1}\frac{\delta b_i}{b_i}.
\label{eq:w18}
\end{equation}
In the $\sigma_0=0$ limit, the relative uncertainty in $\sigma_i$ is therefore the same as that in $b_i$. As before, the complete $\hat\sigma_i$-estimation $\to$ normalisation $\to$ filtering $\to$ whitening chain should be repeated over mocks to check the final covariance and runs-test calibration.

\end{itemize}
\FloatBarrier
\section{Axion line shape}
\label{app:axion}

For the axion line in the standard halo model~\citep{Diehl2023}, the frequency offset above the axion frequency $f_a$ is set by the kinetic energy, $x=f-f_a=f_a v^2/(2c^2)$, so that $x\propto v^2$, and the speed $v$ has the cumulative distribution
\begin{align}
F(v)&=\frac{\sigma_v}{\sqrt{2\pi}\,v_{\rm lab}}\Big[e^{-\frac{(v+v_{\rm lab})^2}{2\sigma_v^2}}-e^{-\frac{(v-v_{\rm lab})^2}{2\sigma_v^2}}\Big]\nonumber\\
&\quad+\frac12\Big[\mathrm{erf}\frac{v-v_{\rm lab}}{\sqrt2\,\sigma_v}+\mathrm{erf}\frac{v+v_{\rm lab}}{\sqrt2\,\sigma_v}\Big],
\label{eq:axC}
\end{align}
with $\sigma_v=218$~km/s and $v_{\rm lab}=242.1$~km/s, which enters Eq.~(\ref{eq:axCx}). The line has a sharp edge at $f_a$ and a long tail to high frequency. Equation~(\ref{eq:axC}) is the cumulative form of the axion signal power of Ref.~\citep{Diehl2023},
\begin{align}
P(\omega)\,d\omega&=\frac{\rho_a}{m_a^2}\,g_{a\gamma}^2B_e^2A_{\rm disc}\beta^2(\omega)\frac{q_e}{\hbar}\nonumber\\
&\quad\times\sqrt{\frac2\pi}\frac{v(\omega)}{\sigma_v v_{\rm lab}}\exp\!\Big(-\frac{v(\omega)^2+v_{\rm lab}^2}{2\sigma_v^2}\Big)\nonumber\\
&\quad\times\sinh\!\Big(\frac{v(\omega)v_{\rm lab}}{\sigma_v^2}\Big)\,dv(\omega),
\label{eq:Paxion}
\end{align}
\begin{equation}
v(\omega)=\begin{cases}\sqrt{1-\Big(\dfrac{m_ac^2}{\omega h}\Big)^2} & \text{if } \omega h>m_ac^2,\\[6pt] 0 & \text{else.}\end{cases}
\label{eq:vomega}
\end{equation}
The first factor in Eq.~(\ref{eq:Paxion}) sets the height and position of the line: the position is fixed by the axion mass $m_a$, and the height by the local axion density $\rho_a$, the axion--photon coupling $g_{a\gamma}$, the magnetic field $B_e$, the disc area $A_{\rm disc}$ and the power boost factor $\beta^2(\omega)$. The second factor sets the shape: an axion is detected at the frequency that corresponds to its total energy, so axions with different speeds $v(\omega)$ relative to the laboratory, Eq.~(\ref{eq:vomega}), appear at different frequencies, weighted by the speed distribution of the standard halo model. In our simulations only the shape matters, and the integrated strength is set by the amplitude $A$ of Eq.~(\ref{eq:sig}).

\FloatBarrier
\section{Lower bound on the threshold from the boundary term}
\label{app:tausafe}

The minimum $\tau_{\min}$ of the rms autocorrelation (Fig.~\ref{fig:tauscan}) gives 17--19\,\% (homoscedastic) and 20--22\,\% (heteroscedastic) false positives under $\mathcal H_0^{\rm iid}$ (Sec.~\ref{sec:res_pvalues}). We derive a lower bound $\tau_0$ from the filter, the fitted noise and the number of bins. The Savitzky--Golay (SG) filter has degree $n$, half-width $m$ (neighbours on each side) and weights $S_k=S_{-k}$; the residual transfer function is $G(f)=1-\sum_{k=-m}^{m}S_k\cos(2\pi fk)$, with $f$ in cycles per bin and $\tilde x(f)$ the discrete Fourier transform of $x$.

\begin{itemize}
\item \textbf{Linear and circular residual:} The spectrum $x_k$, $k=0,\dots,N+2m-1$, has $N$ analysed bins and $m$ extra bins at each end used only as neighbours. The computed (linear) residual is
\begin{equation}
r_i=x_{i+m}-\sum_{k=-m}^{m}S_k\,x_{i+m+k},\qquad i=0,\dots,N-1.
\label{eq:f1}
\end{equation}
The Fourier transform treats the $N$ bins as periodic~\citep{Gray2006}, so $G\tilde x$ is the transform of the circular residual, in which neighbours beyond an end are taken from the opposite end:
\begin{equation}
r^{\circ}_i=x_{i+m}-\sum_{k=-m}^{m}S_k\,x_{m+[(i+k)\bmod N]} .
\label{eq:f2}
\end{equation}
They differ only for the first and last $m$ bins, whose window reaches past an end:
\begin{equation}
d_i=r_i-r^{\circ}_i=-\sum_{k:\,i+k\notin[0,N)}S_k\big(x_{i+m+k}-x_{m+[(i+k)\bmod N]}\big),
\label{eq:f3}
\end{equation}
so $\widehat r=G\widehat x+\widehat d$, and $d_i$ involves only the set $J$ of $4m$ end bins, $2m$ at each end.

\item \textbf{Boundary term:} Whitening divides $\widehat r$ by $G$ on the retained modes $\mathcal M=\{f:|G(f)|^2\geq\tau\max|G|^2\}$, with $\max|G|\simeq1$,, transforms back and divides by the fitted noise $\widehat\sigma_i$. With $x=b+n$ (background plus noise) and the background part $\simeq0$ (\ref{app:tol}):
\begin{equation}
\begin{aligned}
c_i&=\frac{1}{\widehat\sigma_i}\,\frac1N\sum_{f\in\mathcal M}\frac{\tilde r(f)}{G(f)}\,e^{2\pi ifi}
=\frac{1}{\widehat\sigma_i}\,\frac1N\sum_{f\in\mathcal M}\frac{G(f)\,\tilde n(f)+\tilde d(f)}{G(f)}\,e^{2\pi ifi}\\
&=\underbrace{\frac{1}{\widehat\sigma_i}\,\frac1N\sum_{f\in\mathcal M}\tilde n(f)\,e^{2\pi ifi}}_{\rm whitened\ noise}
+\underbrace{\frac{1}{\widehat\sigma_i}\,\frac1N\sum_{f\in\mathcal M}\frac{\tilde d(f)}{G(f)}\,e^{2\pi ifi}}_{e_i:\ {\rm boundary\ term}} .
\end{aligned}
\label{eq:f4}
\end{equation}
$\mathcal H_0^{\rm iid}$ reproduces the whitened noise but not the boundary term $e_i$. On $\mathcal M$, $|G|^{-1}\leq\tau^{-1/2}$, so $e_i$ grows as $\tau$ decreases.

\item \textbf{Exact variance:} $e_i$ is linear in the noise of the end bins, $e_i=\sum_{j\in J}h_{ij}n_j$, where $h_{ij}$ is $e_i$ from Eqs.~(\ref{eq:f3})--(\ref{eq:f4}) for $n_j=1$ and all other noise zero. The $n_j$ are independent with variance $\widehat\sigma_j^2$, $\widehat\sigma_j=\widehat\sigma_0+\widehat\sigma_1\widehat b_j$ (fitted noise model, $\widehat b_j$ fitted background), so
\begin{equation}
\mathrm{Var}(e_i)=\mathrm{Var}\Big(\sum_{j\in J}h_{ij}n_j\Big)=\sum_{j\in J}h_{ij}^2\,\mathrm{Var}(n_j)=\sum_{j\in J}h_{ij}^2\,\widehat\sigma_j^2 .
\label{eq:f5}
\end{equation}
The whitened noise has variance $\kappa=|\mathcal M|/N$ per bin (the retained fraction). $\beta_{\max}$ is the largest ratio, over all bins, of the standard deviation of the boundary term to that of the whitened noise:
\begin{equation}
\beta_{\max}(\tau)=\max_i\left[\frac{\mathrm{Var}(e_i)}{\kappa}\right]^{1/2}.
\label{eq:f6}
\end{equation}

\item \textbf{Criterion:} Let $f_\tau$ be the lowest retained frequency. $e_i$ is dominated by the modes next to $f_\tau$, where $|G|^{-1}$ is largest, so at each end it is an offset of width $\ell_\tau=1/f_\tau$ bins and standard deviation $\beta_{\max}\sqrt\kappa$. The mean of $\ell_\tau$ bins of whitened noise has variance $\kappa/\ell_\tau$, so the significance of the offset is
\begin{equation*}
\frac{\beta_{\max}\sqrt\kappa}{\sqrt{\kappa/\ell_\tau}}=\beta_{\max}\sqrt{\ell_\tau}.
\end{equation*}
The $N$ analysed bins contain $N/\ell_\tau$ windows of width $\ell_\tau$. For a global false-positive level $\alpha$, each window may be exceeded with probability $\alpha\ell_\tau/N$, which defines the one-sided Gaussian quantile $z_\alpha$ ($\Phi$ is the standard normal distribution function). The bound $\tau_0$ is the smallest $\tau$ at which the offset stays below $z_\alpha$:
\begin{equation}
\begin{gathered}
z_\alpha=\Phi^{-1}\!\Big(1-\frac{\alpha\,\ell_\tau}{N}\Big),\\
\tau_0=\min\big\{\tau:\ \beta_{\max}(\tau)\sqrt{\ell_\tau}\leq z_\alpha\big\}.
\end{gathered}
\label{eq:f7}
\end{equation}
Equations~(\ref{eq:f5})--(\ref{eq:f7}) give $\tau_0$ exactly. 

\item {\textbf{Dependence on $m$:} The SG weights are a fixed shape $s_n$ stretched over $m$ bins, $S_k\simeq m^{-1}s_n(k/m)$. Each $h_{ij}$ is built from these weights, so it has amplitude $\propto m^{-1}$, and the sum in Eq.~(\ref{eq:f5}) has $4m$ terms. Hence
\begin{gather*}
\mathrm{Var}(e_i)\propto4m\times\big(m^{-1}\big)^2\propto m^{-1}\ \Rightarrow\ \beta_{\max}\propto m^{-1/2},\\
G(f)=g_n(mf)\ \Rightarrow\ f_\tau\propto m^{-1}\ \Rightarrow\ \ell_\tau\propto m,\\
\beta_{\max}\sqrt{\ell_\tau}\propto m^{-1/2}\,m^{1/2}=m^0 .
\end{gather*}
The significance does not depend on $m$; $m$ enters $\tau_0$ only through $z_\alpha$.
}

\item {\textbf{Dependence on $\tau$:} For even degree $n$, Eqs.~(\ref{eq:t6})--(\ref{eq:t7}) give at low frequency
\begin{equation*}
|G(f)|^2=\Big(\frac{f}{f_0}\Big)^{2n+4},
\end{equation*}
where $f_0\propto1/m$ is the frequency at which this power law equals 1. At the cut-off $|G(f_\tau)|^2=\tau$:
\begin{equation}
\begin{gathered}
\tau=\Big(\frac{f_\tau}{f_0}\Big)^{2n+4}\ \Rightarrow\ f_\tau=f_0\,\tau^{1/(2n+4)},\\
\ell_\tau=\frac{1}{f_\tau}=\frac{1}{mf_0}\,m\,\tau^{-1/(2n+4)}\equiv L_n\,m\,\tau^{-1/(2n+4)} ,
\end{gathered}
\label{eq:f8}
\end{equation}
where $L_n=1/(mf_0)$ depends only on $n$. Because $d$ is confined to a few bins, $|\tilde d(f)|^2$ is nearly constant at low $f$, so by Eq.~(\ref{eq:f4}) the total power of $e$ is proportional to $\sum_{f\in\mathcal M}|G(f)|^{-2}$:
\begin{equation*}
\begin{aligned}
\sum_{f\in\mathcal M}|G(f)|^{-2}&\propto\int_{f_\tau}^{\infty}\Big(\frac{f}{f_0}\Big)^{-(2n+4)}df
=\frac{f_0}{2n+3}\Big(\frac{f_\tau}{f_0}\Big)^{-(2n+3)}\\
&=\frac{f_0}{2n+3}\,\tau^{-\frac{2n+3}{2n+4}} .
\end{aligned}
\end{equation*}
This power is spread over $\ell_\tau$ bins at each end, so
\begin{equation*}
\beta_{\max}^2\propto\frac{\tau^{-\frac{2n+3}{2n+4}}}{\ell_\tau}
\ \Rightarrow\ \beta_{\max}^2\,\ell_\tau\propto\tau^{-\frac{2n+3}{2n+4}}
\ \Rightarrow\ \beta_{\max}\sqrt{\ell_\tau}\propto\tau^{-\frac{2n+3}{4n+8}} .
\end{equation*}
We therefore write the exact significance of Eq.~(\ref{eq:f5}), for homoscedastic noise, as $A_n\tau^{-s_n}$. The amplitude $A_n$ contains the low-frequency power of $\tilde d$ and has no simple closed form; $A_n$ and $s_n$ are fitted once per degree to Eq.~(\ref{eq:f5}) for $5\times10^{-5}\leq\tau\leq3\times10^{-3}$, and $s_n$ lies within 0.07 of $(2n+3)/(4n+8)$.
}

\item {\textbf{Dependence on the noise:} Let $\widehat\sigma_L$ and $\widehat\sigma_R$ be the fitted noise at the left and right ends. By Eq.~(\ref{eq:f3}) both ends enter every $d_i$ with the same weights, and $e_i$ is divided by the noise $\widehat\sigma_i$ at its own end, so with a geometric factor $C$ independent of the noise,
\begin{equation*}
\mathrm{Var}(e_i)=C\,\frac{\widehat\sigma_L^2+\widehat\sigma_R^2}{\widehat\sigma_i^2}
\ \Rightarrow\ \max_i\mathrm{Var}(e_i)=C\,\frac{\widehat\sigma_L^2+\widehat\sigma_R^2}{\min(\widehat\sigma_L,\widehat\sigma_R)^2}.
\end{equation*}
For homoscedastic noise the fraction equals 2. Heteroscedastic noise therefore multiplies $\beta_{\max}^2$ by
\begin{equation}
r_2=\frac{\widehat\sigma_L^2+\widehat\sigma_R^2}{2\min(\widehat\sigma_L,\widehat\sigma_R)^2}.
\label{eq:f9}
\end{equation}
}

\item {\textbf{Closed form:} Combining the three dependences, $\beta_{\max}\sqrt{\ell_\tau}=A_n\sqrt{r_2}\,\tau^{-s_n}$. Setting it equal to $z_\alpha$ at $\tau=\tau_0$:
\begin{equation}
A_n\sqrt{r_2}\,\tau_0^{-s_n}=z_\alpha\ \Rightarrow\ \tau_0^{s_n}=\frac{A_n\sqrt{r_2}}{z_\alpha}\ \Rightarrow\
\tau_0=\left(\frac{A_n^2\,r_2}{z_\alpha^2}\right)^{1/(2s_n)},
\label{eq:f10}
\end{equation}
where $z_\alpha$ is evaluated at $\ell_\tau$ of Eq.~(\ref{eq:f8}). Since $z_\alpha$ depends on $\tau$ only logarithmically, Eq.~(\ref{eq:f10}) is solved by starting from any $\tau$ and iterating twice. The constants are
\begin{center}\footnotesize
\begin{tabular}{c|ccc}\hline
$n$ & $A_n$ & $s_n$ & $L_n$\\\hline
2 & 0.156 & 0.419 & 1.42\\
4 & 0.0501 & 0.524 & 1.02\\
6 & 0.0946 & 0.429 & 0.791\\\hline
\end{tabular}
\end{center}
}

\begin{figure}[!htbp]
\centering
\begin{minipage}[t]{0.485\textwidth}\centering
\includegraphics[height=0.73\linewidth]{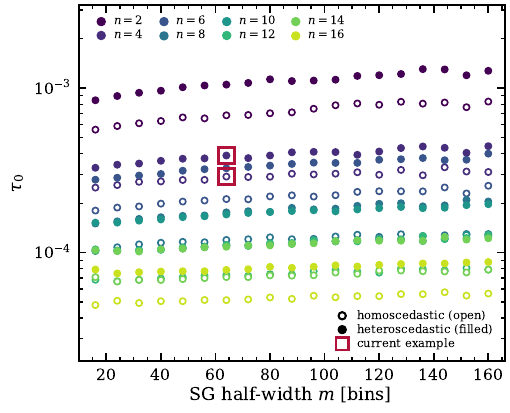}
\caption{Exact lower bound $\tau_0$ (\ref{app:tausafe}) against the SG half-width $m$ for $n=2$--16 (colours), for homoscedastic (open) and heteroscedastic noise (filled) at $\sigma/b_{\rm med}=5\,\%$ and $\alpha=0.05$. The squares mark the filter used here ($n=4$, $m=64$).}
\label{fig:tau_safe_map}
\end{minipage}\hfill
\begin{minipage}[t]{0.485\textwidth}\centering
\includegraphics[height=0.73\linewidth]{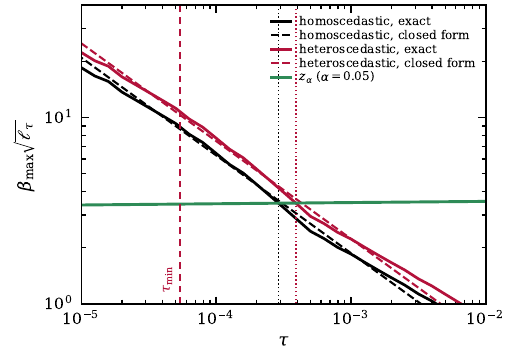}
\caption{Significance $\beta_{\max}\sqrt{\ell_\tau}$ of the boundary term against $\tau$ for SG ($n=4$, $m=64$) at $\sigma/b_{\rm med}=5\,\%$, exact, Eq.~(\ref{eq:f5}) (solid), and in closed form, Eq.~(\ref{eq:f10}) (dashed), for homoscedastic (black) and heteroscedastic noise (red). The green line is the threshold $z_\alpha$ of Eq.~(\ref{eq:f7}); its crossings give $\tau_0$ (dotted lines), and the dashed red line marks $\tau_{\min}$.}
\label{fig:tau_safe_cross}
\end{minipage}
\end{figure}

\end{itemize}
\FloatBarrier
\section{Removal of the boundary term}
\label{app:bdremove}
\begin{figure}[!htbp]
\centering
\includegraphics[width=0.85\textwidth]{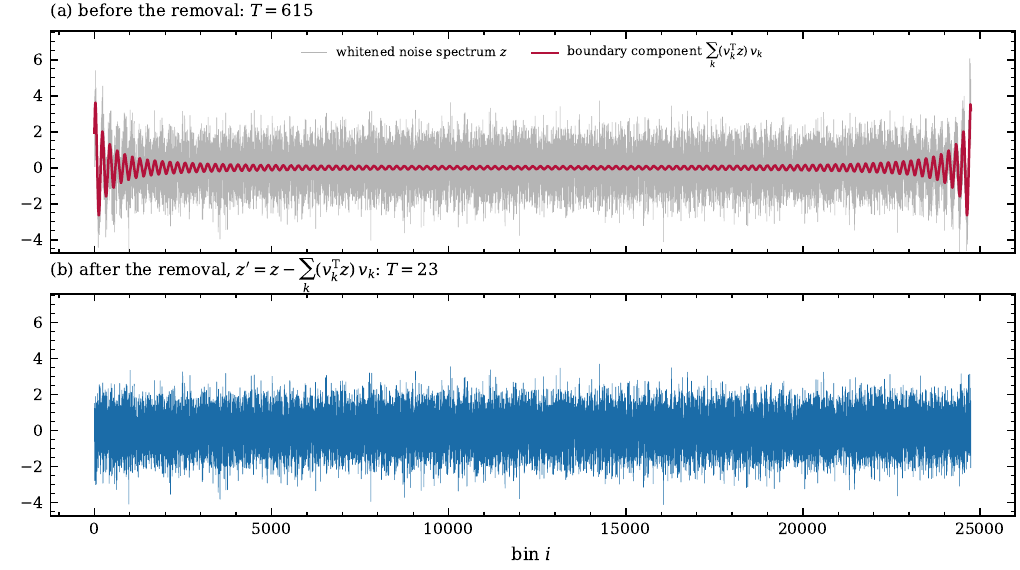}
\caption{{Removal of the boundary term at $\tau=10^{-6}$ (SG, $n=4$, $m=64$, homoscedastic noise). (a) A whitened noise spectrum $\mathbf z$ (grey) and its boundary component $\sum_k(\mathbf v_k^{\rm T}\mathbf z)\mathbf v_k$ from the six leading patterns (red). (b) The spectrum after the removal, Eq.~(\ref{eq:bd3}).}}
\label{fig:bdshapes}
\end{figure}

{
\begin{itemize}
\item The filter acts on the true neighbours of each bin, $\mathbf r=G_{\rm lin}\mathbf x$, while the whitening inverts the circulant filter $G_{\rm circ}$, which the DFT diagonalises, $FG_{\rm circ}=\mathrm{diag}(G)\,F$. The two differ only in the $m$ rows next to each end and only through the $4m$ end bins $J$ of Eq.~(\ref{eq:f4}), $G_{\rm lin}\mathbf x-G_{\rm circ}\mathbf x_{\rm in}=A\,\mathbf x_J$, where $A$ is fixed by the filter weights. Hence
\begin{equation}
\mathbf c=D\,F^\dagger Q_{\mathcal M}\Big[\frac{F G_{\rm lin}\mathbf x}{G}\Big]
=D\,Q_{\mathcal M}\mathbf x_{\rm in}+D\,F^\dagger Q_{\mathcal M}\,\mathrm{diag}(G^{-1})\,F A\,\mathbf x_J
=\mathbf w+M\mathbf x_J .
\label{eq:bd1}
\end{equation}
The first term is the whitened noise described by $P_{\mathcal K}$, and the second is the boundary term $e_i$ of Eq.~(\ref{eq:f4}). The background does not contribute, because $G_{\rm lin}\mathbf b\simeq0$ (\ref{app:tol}).

\item \textbf{Shapes of the boundary term:} With $\mathbf x_J=\mathrm{diag}(\sigma_J)\,\boldsymbol\xi$, $\boldsymbol\xi\sim\mathcal N(0,I)$, the boundary term on the tested bins, in units of the whitened noise, is $\boldsymbol\mu=\widetilde M\boldsymbol\xi$ with $\widetilde M=M\,\mathrm{diag}(\sigma_J)/\sqrt\kappa$. Column $j$ of $\widetilde M$ follows by passing a single spike $\widehat\sigma_j\boldsymbol\delta_j$ through the filter and the whitening, so that $\widetilde M$ depends only on the filter, $\tau$ and $\widehat\sigma_i$. Its singular value decomposition $\widetilde M=USV^{\rm T}$ gives
\begin{equation}
\boldsymbol\mu=\sum_k s_k\,\eta_k\,\mathbf v_k,\qquad \eta_k=\mathbf u_k^{\rm T}\boldsymbol\xi\sim\mathcal N(0,1)\ \text{i.i.d.},
\label{eq:bd2}
\end{equation}
where the $\mathbf v_k$ are fixed patterns, waves pinned at the two ends of the spectrum, and $s_k$ is their rms amplitude. For SG ($n=4$, $m=64$) at $\tau=10^{-6}$ the first two patterns carry 99.98\,\% of the variance with six principal components.

\item \textbf{Removal:} The measured spectrum does not separate the noise from the background in the end bins, so that $M\mathbf x_J$ cannot be subtracted directly. Instead, the six leading patterns are projected out of the whitened residual,
\begin{equation}
\mathbf z'=\mathbf z-\sum_{k=1}^{6}(\mathbf v_k^{\rm T}\mathbf z)\,\mathbf v_k ,
\label{eq:bd3}
\end{equation}
which removes the boundary term up to a remainder of $10^{-6}$ of its variance and costs 6 of the $N=24\,744$ degrees of freedom. By default, we use all singular values.  A line away from the ends does not resemble the $\mathbf v_k$ and is not affected. For the spectrum of Fig.~\ref{fig:bdshapes}, $T$ falls from 615 to 23. The projected spectrum $\mathbf z'$ is tested with $P_{\mathcal K}$; for $\mathcal H_0^{\rm filt}$ the same projection is applied to the null spectra.

\end{itemize}
}

{
\begin{itemize}
\item \textbf{Why the line is lost under $\mathcal H_0^{\rm filt}$ without the removal:} $T$ is the largest run sum, $T=\max_RS_R$ with $S_R=\sum_{i\in R}z_i^2$. Near the ends a positive crest of $\boldsymbol\mu$ with amplitude $A$ and half-period $L$ forms one long run, and the line a short one,
\begin{equation}
\E\,S_{\rm crest}=\sum_{i=1}^{L}\big(\mu_i^2+1\big)\simeq L\Big(\frac{A^2}{2}+1\Big),\qquad
\E\,S_{\rm line}=\sum_{i\in{\rm line}}\big(s_i^2+1\big).
\label{eq:bd4}
\end{equation}
The null spectra of $\mathcal H_0^{\rm filt}$ contain crests of random amplitude, so that their 95\,\% point $t_{0.95}^{\rm filt}$ is set by the crests, and a detection requires $S_{\rm line}>t_{0.95}^{\rm filt}$. At $\tau=10^{-6}$, $S_{\rm line}\simeq50$ while $t_{0.95}^{\rm filt}\simeq1.8\times10^3$, so that the line is detected only at the 5\,\% rate of the crests alone. The condition is met only for $\tau\gtrsim5\times10^{-5}$, where the blue markers of Fig.~\ref{fig:three} rise. After the removal, $t_{0.95}\simeq27$ at every $\tau$.
\end{itemize}
}

\FloatBarrier
\section{Distribution of $T$ after the removal of Fourier modes}
\label{app:tcut}

\begin{figure*}[!htbp]
\begin{minipage}[t]{0.46\textwidth}
\includegraphics[width=\linewidth]{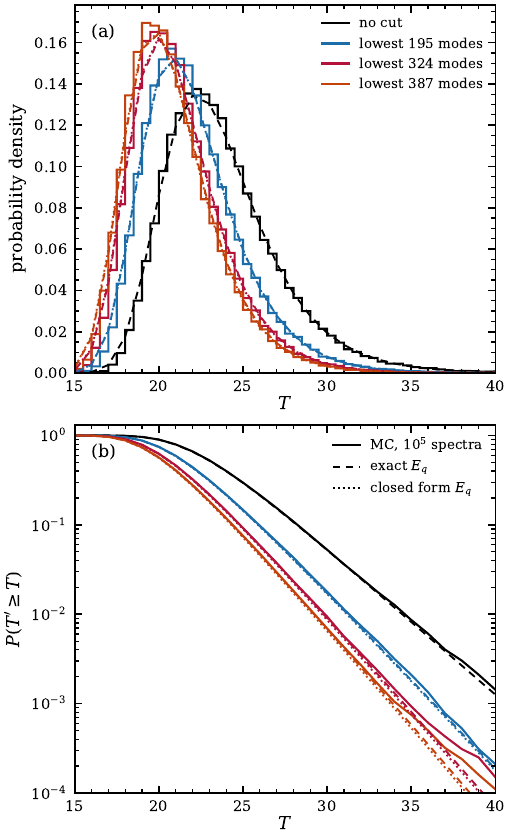}
\caption{Distribution of $T$ for i.i.d.\ unit Gaussian noise of $N=24\,872$ bins with the lowest $n_\tau=195$, 324 and 387 Fourier modes removed, evaluated on $N_g=24\,744$ bins: (a) density and (b) $P(T'\geq T)$. Solid lines show the simulation ($10^5$ spectra), dashed lines Eq.~(\ref{eq:g5}) with the exact $E_q$ of Eq.~(\ref{eq:g6}), and dotted lines the first-order closed form of Eq.~(\ref{eq:g5}). The black line is the case without removed modes, Eq.~(\ref{eq:g1}).}
\label{fig:tcut}
\end{minipage}\hfill
\begin{minipage}[t]{0.48\textwidth}
\includegraphics[width=\linewidth]{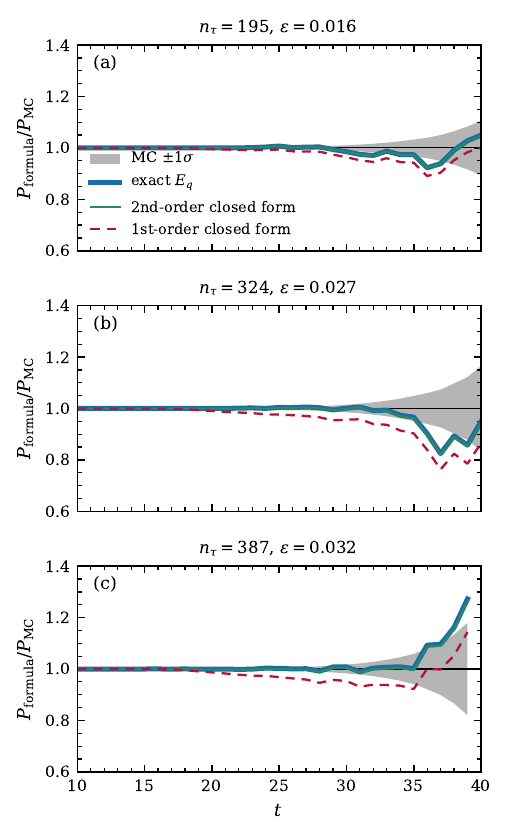}
\caption{Ratio of the survival function $P(T\geq t)$ from Eq.~(\ref{eq:g5}) to that of $5\times10^5$ $\mathcal H_0^{\rm iid}$ replicas, for the lowest $n_\tau=195$, 324 and 387 modes removed. The blue line uses the exact $E_q$ of Eq.~(\ref{eq:g6}), the green line the second-order closed form, Eq.~(\ref{eq:g7}), which lies on top of it, and the red dashed line the first-order closed form. The grey band is the Monte-Carlo $\pm1\sigma$ range.}
\label{fig:g2nd}
\end{minipage}
\end{figure*}

\begin{itemize}
\item \textbf{Starting point:} For $N$ independent unit Gaussian bins the distribution of $T$ is known exactly~\citep{Beaujean2011}. With $\Psi_q(t)=P(\chi^2_q<t)$, $r$ positive bins forming $M$ runs, and the partitions $\mathcal P(r,M)$ of $r$ into run lengths $y_l$ occurring $n_l$ times,
\begin{equation}
\begin{aligned}
&P_{\rm BC}(T<t\mid N)=\frac{1}{2^{N}-1}\sum_{r=1}^{N}\ \sum_{M=1}^{\min(r,N-r+1)}\\
&\quad\times\frac{(N-r+1)!}{(N-r+1-M)!}\sum_{\mathcal P(r,M)}\prod_l\frac{\Psi_{y_l}(t)^{n_l}}{n_l!}.
\end{aligned}
\label{eq:g1}
\end{equation}
For large $N$ we evaluate Eq.~(\ref{eq:g1}) with the exact-approximate expression of the footnote in Sec.~\ref{sec:res_nobkg}, with $L=N_g$, $N=100$ and $n=N_g/N$, which agrees with the exact recursion to within $3\times10^{-12}$ at $N_g=24\,744$.
Under $\mathcal H_0^{\rm iid}$ the modes $\mathcal K=\{f\notin\mathcal M\}$ are removed, the bins are no longer independent and Eq.~(\ref{eq:g1}) does not apply. We want $P_{\mathcal K}(T<t)$.

\item \textbf{Correlation coming from removing the modes:} For $x\sim\mathcal N(0,I_N)$, the cut gives $y=Q_{\mathcal M}x$ and
\begin{equation*}
\begin{aligned}
\Cov(y)&=Q_{\mathcal M}\,I\,Q_{\mathcal M}^\dagger=Q_{\mathcal M},\\
(Q_{\mathcal M})_{ij}&=\delta_{ij}-\frac1N\sum_{f\in\mathcal K}\nu_f\cos\frac{2\pi f(i-j)}{N},
\end{aligned}
\end{equation*}
since, with $a_i=2\pi fi/N$, each removed mode contributes
\begin{equation*}
\frac{\nu_f}N(\cos a_i\cos a_j+\sin a_i\sin a_j)=\frac{\nu_f}N\cos(a_i-a_j),
\end{equation*}
with $\nu_f=1$ for $f=0,N/2$ and $2$ otherwise. Dividing by the variance $\kappa=(Q_{\mathcal M})_{ii}$, the standardised bins $z=y/\sqrt\kappa$ have
\begin{equation}
\begin{aligned}\Cov(z_i,z_j)&=\delta_{ij}+\gamma(i-j),\\
\gamma(\ell)&=-\frac{1}{N\kappa}\sum_{f\in\mathcal K}\nu_f\cos\frac{2\pi f\ell}{N},\ \ \ell\neq0,\quad\gamma(0)\equiv0.\end{aligned}
\label{eq:g2}
\end{equation}
The correlation $\gamma$ is fixed by $\mathcal K$ alone. For the lowest $n_\tau$ modes the sum is a Dirichlet kernel,
\begin{equation*}
\begin{aligned}
\gamma(\ell)&=-\frac{1}{N\kappa}\,\frac{\sin\big((2n_\tau-1)\pi\ell/N\big)}{\sin(\pi\ell/N)}\\
&\simeq-\frac{2n_\tau-1}{N\kappa}\equiv-\varepsilon\quad(\ell\ll N/n_\tau).
\end{aligned}
\end{equation*}

\item \textbf{Counting the runs that reach $t$:} $T<t$ if and only if no run reaches $t$. A run of $q$ bins is decided by $q+2$ consecutive bins $w=(z_-,v_1,\dots,v_q,z_+)$: it exists and reaches $t$ if
\begin{equation*}
w\in A_q(t)=\Big\{z_\pm<0,\ v_j>0,\ \textstyle\sum_jv_j^2\geq t\Big\}.
\end{equation*}
By Eq.~(\ref{eq:g2}), $w\sim\mathcal N(0,R)$ with $R_{ab}=\delta_{ab}+\gamma(a-b)$, and $\pi_q(t)=P(w\in A_q)$. The number of runs reaching $t$, $N_{\rm exc}$, has mean $N_g\sum_q\pi_q$, and since the $\pi_q$ are small and the runs nearly independent it is Poisson~\citep{Aldous1989,Arratia1990}:
\begin{equation*}
P(T<t)=P(N_{\rm exc}=0)\simeq e^{-N_g\sum_q\pi_q(t)}.
\end{equation*}
Without the cut ($R=I$), with $\bar\Psi_q=1-\Psi_q$,
\begin{equation*}
\pi_q^0=\underbrace{\tfrac12}_{z_-<0}\cdot\underbrace{\tfrac12}_{z_+<0}\cdot\underbrace{2^{-q}}_{v>0}\cdot\underbrace{\bar\Psi_q(t)}_{\sum v^2\geq t}=2^{-(q+2)}\bar\Psi_q(t),
\end{equation*}
Dividing the two cases cancels most of the Poisson error, and we keep the exact $P_{\rm BC}$:
\begin{equation*}
\begin{aligned}
\frac{P_{\mathcal K}}{P_{\rm BC}}&=\frac{e^{-N_g\sum_q\pi_q}}{e^{-N_g\sum_q\pi_q^0}}=e^{-N_g\sum_q(\pi_q-\pi_q^0)}\\
&=e^{-N_g\sum_q\pi_q^0(E_q-1)},\qquad E_q\equiv\frac{\pi_q}{\pi_q^0}.
\end{aligned}
\end{equation*}

\item \textbf{The correction factor $E_q$:} With $\varphi_R$, $\varphi_I$ the densities of $\mathcal N(0,R)$, $\mathcal N(0,I)$ and $W=R^{-1}-I$,
\begin{equation}
\begin{aligned}
E_q&=\frac{\int_{A_q}\varphi_R\,dw}{\int_{A_q}\varphi_I\,dw}=\int_{A_q}\frac{\varphi_R}{\varphi_I}\,\frac{\varphi_I\,dw}{\int_{A_q}\varphi_I}\\
&=\mathbb E_0\Big[\frac{\varphi_R}{\varphi_I}\,\Big|\,A_q\Big]
=\mathbb E_0\Big[\frac{\det(R)^{-\frac12}e^{-\frac12w^{\rm T}R^{-1}w}}{e^{-\frac12w^{\rm T}w}}\,\Big|\,A_q\Big]\\
&=\det(R)^{-\frac12}\,\mathbb E_0\Big[e^{-\frac12w^{\rm T}Ww}\,\Big|\,A_q\Big],
\end{aligned}
\label{eq:g6}
\end{equation}
where $\mathbb E_0[\,\cdot\,|A_q]$ is the average over independent unit Gaussian bins in $A_q$. Equation~(\ref{eq:g6}) is exact; evaluated numerically it gives the dashed curves of Fig.~\ref{fig:tcut}.

\item \textbf{Expression of $E_q$ in closed form:} In $A_q$ write $v=\sqrt Y e$, with $Y=\sum v_j^2\sim\chi^2_q$ ($Y\geq t$), the direction $e$ uniform on the positive unit sphere and independent of $Y$, and $z_\pm=-|\zeta_\pm|$. Then
\begin{equation*}
\begin{aligned}
w^{\rm T}Ww&=Y\,e^{\rm T}W_{vv}e+2\sqrt Y\textstyle\sum_\pm z_\pm W_{\pm v}e\\
&\quad+(\text{no factor }t,\ \text{dropped}).
\end{aligned}
\end{equation*}
Since $Y$ and $e$ are independent,
\begin{equation*}
\begin{aligned}
1&=\mathbb E\zeta_j^2=\mathbb E[Y]\,\mathbb E[e_j^2]=q\,\mathbb E[e_j^2],\\
\tfrac2\pi&=\mathbb E|\zeta_i|\,\mathbb E|\zeta_j|=\mathbb E[Y]\,\mathbb E[e_ie_j]=q\,\mathbb E[e_ie_j],\\
\sqrt{\tfrac2\pi}&=\mathbb E|\zeta_j|=\mathbb E[\sqrt Y]\,\mathbb E[e_j]=\sqrt2\,\frac{\Gamma(\frac{q+1}2)}{\Gamma(\frac q2)}\,\mathbb E[e_j],
\end{aligned}
\end{equation*}
and replacing $e$ by its averages gives (the moment $\mathbb E[e_ie_j]=2/(\pi q)$ holds only for $i\neq j$, so that the diagonal enters through ${\rm tr}\,W_{vv}/q$ and the double sum runs over $i\neq j$)
\begin{equation*}
\begin{aligned}
a_q&\equiv\mathbb E[e^{\rm T}W_{vv}e]=\frac{{\rm tr}\,W_{vv}}{q}+\frac{2}{\pi q}\sum_{i\neq j}(W_{vv})_{ij},\\
\eta_\pm&\equiv\sqrt t\,\mathbb E[W_{\pm v}e]=\sqrt t\,\frac{\Gamma(\frac q2)}{\sqrt\pi\,\Gamma(\frac{q+1}2)}\sum_j(W_{\pm v})_j .
\end{aligned}
\end{equation*}
The run part, with $Y'=(1+a_q)Y$:
\begin{equation*}
\begin{aligned}
\mathbb E\big[e^{-\frac12a_qY}\big|Y\geq t\big]&=\frac{\int_t^\infty Y^{\frac q2-1}e^{-\frac12(1+a_q)Y}dY}{\int_t^\infty Y^{\frac q2-1}e^{-\frac12Y}dY}\\
&=\frac{(1+a_q)^{-\frac q2}\int_{t(1+a_q)}^\infty Y'^{\frac q2-1}e^{-\frac12Y'}dY'}{\int_t^\infty Y^{\frac q2-1}e^{-\frac12Y}dY}\\
&=(1+a_q)^{-\frac q2}\,\frac{\bar\Psi_q\big(t(1+a_q)\big)}{\bar\Psi_q(t)} .
\end{aligned}
\end{equation*}
Each neighbour part, completing the square:
\begin{equation*}
\begin{aligned}
\mathbb E\big[e^{\eta|\zeta|}\big]&=2\int_0^\infty\frac{e^{\eta x-x^2/2}}{\sqrt{2\pi}}dx=2e^{\eta^2/2}\int_0^\infty\frac{e^{-(x-\eta)^2/2}}{\sqrt{2\pi}}dx\\
&=2e^{\eta^2/2}\,\Phi(\eta).
\end{aligned}
\end{equation*}

\end{itemize}

\begin{itemize}
\item \textbf{Approximations:} The closed form makes four approximations. (i) It drops the block $W_{zz}$ that couples $z_-$ and $z_+$ to themselves and to each other. (ii) It replaces $u=e^{\rm T}W_{vv}e$ by its mean $a_q$ inside the exponential. (iii) It replaces $\sqrt Ye$ by $\sqrt t\,\mathbb E[e]$ in the neighbour terms. (iv) It factorises the expectation. Steps (ii) and (iii) replace $\mathbb E[e^X]$ by $e^{\mathbb E X}$, which by Jensen's inequality always underestimates $E_q$. The missing factor is about $\exp[Y^2{\rm Var}_e(u)/8]$, which grows like $t^2$ and with $q$. The first-order result below is therefore anti-conservative, and we use the second-order form given after it.

\item \textbf{Result (first order):} Putting the pieces together,
\begin{equation}
\begin{aligned}
P_{\mathcal K}(T<t)&=P_{\rm BC}(T<t\mid N_g)\\
&\quad\times\exp\Big\{-N_g\sum_{q\geq1}2^{-(q+2)}\,\bar\Psi_q(t)\,\big[E_q(t)-1\big]\Big\},\\
E_q(t)&=\det(R)^{-\frac12}\,(1+a_q)^{-\frac q2}\,\frac{\bar\Psi_q\big(t(1+a_q)\big)}{\bar\Psi_q(t)}\\
&\quad\times\prod_{\pm}2e^{\eta_\pm^2/2}\,\Phi(\eta_\pm),
\end{aligned}
\label{eq:g5}
\end{equation}
with $P_{\rm BC}$ from Eq.~(\ref{eq:g1}) and $R$, $W=R^{-1}-I$, $a_q$, $\eta_\pm$ from $\gamma$ of Eq.~(\ref{eq:g2}); $p=1-P_{\mathcal K}(T<T_{\rm obs})$. Only $\mathcal K$, i.e.\ $\tau$, enters. Without a cut $\gamma=0$, $W=0$, $E_q=1$ and $P_{\mathcal K}=P_{\rm BC}$. For the lowest modes $W\simeq-\gamma$ gives $(W_{vv})_{i\neq j}\simeq\varepsilon$ and
\begin{equation*}
\begin{aligned}
a_q&\simeq\frac{2}{\pi q}\,q(q-1)\,\varepsilon=\frac{2\varepsilon}{\pi}(q-1)>0\\
&\Rightarrow\ \bar\Psi_q\big(t(1+a_q)\big)<\bar\Psi_q(t)\ \Rightarrow\ E_q<1:
\end{aligned}
\end{equation*}
long runs become rarer and $T$ decreases.

\item \textbf{Second-order closed form:} With $u=e^{\rm T}W_{vv}e$ and $l_\pm=W_{\pm v}\cdot e$ the exponent of Eq.~(\ref{eq:g6}) is
\begin{equation*}
\begin{aligned}
-\tfrac12w^{\rm T}Ww&=-\tfrac12Yu+\sqrt Y\big(|\zeta_-|\,l_-+|\zeta_+|\,l_+\big)-\tfrac12|\zeta|^{\rm T}W_{zz}|\zeta|\equiv S .
\end{aligned}
\end{equation*}
Instead of $\mathbb E_e[e^S]\simeq e^{\mathbb E_eS}$ we keep the second cumulant,
\begin{equation*}
\begin{aligned}
\mathbb E_e\big[e^S\big]&\simeq\exp\big(\mathbb E_eS+\tfrac12{\rm Var}_eS\big),\\
\tfrac12{\rm Var}_eS&=\tfrac18Y^2V_{uu}-\tfrac12Y^{3/2}\textstyle\sum_\pm|\zeta_\pm|C_{u\pm}+\tfrac12Y\sum_{\pm,\pm'}|\zeta_\pm||\zeta_{\pm'}|C_{\pm\pm'},
\end{aligned}
\end{equation*}
with $V_{uu}={\rm Var}_e(u)$, $C_{u\pm}={\rm Cov}_e(u,l_\pm)$, $C_{\pm\pm'}={\rm Cov}_e(l_\pm,l_{\pm'})$. Since $\zeta=\sqrt Y\,e$ with $Y$ and $e$ independent, all moments of $e$ up to fourth order follow from the half-normal moments $\mathbb E|\zeta|^k$,
\begin{equation*}
\mathbb E\Big[\prod_je_j^{k_j}\Big]=\frac{\prod_j\mathbb E|\zeta|^{k_j}}{\mathbb E\big[Y^{K/2}\big]},\qquad
\mathbb E\big[Y^{s}\big]=\frac{2^s\,\Gamma(\frac q2+s)}{\Gamma(\frac q2)},\quad K=\textstyle\sum_jk_j .
\end{equation*}
\emph{Run part.} The term $\tfrac18Y^2V_{uu}$ is replaced by its tangent at $Y=t$, $Y^2\simeq2tY-t^2$, so that
\begin{equation*}
\begin{aligned}
-\tfrac12a_qY+\tfrac18Y^2V_{uu}&\simeq-\tfrac12\big(a_q-\tfrac12tV_{uu}\big)Y-\tfrac18t^2V_{uu}\\
&=-\tfrac12a_q'Y-\tfrac18t^2V_{uu},\qquad a_q'\equiv a_q-\tfrac12tV_{uu},
\end{aligned}
\end{equation*}
and the $Y$ integral stays exact,
\begin{equation*}
\mathbb E\big[e^{-\frac12a_qY+\frac18Y^2V_{uu}}\big|Y\geq t\big]\simeq e^{-t^2V_{uu}/8}\,(1+a_q')^{-\frac q2}\,\frac{\bar\Psi_q\big(t(1+a_q')\big)}{\bar\Psi_q(t)} .
\end{equation*}
\emph{Neighbour part.} For fixed $Y$ the exponent is quadratic in $x=(|\zeta_-|,|\zeta_+|)$, $\eta^{\rm T}x+\tfrac12x^{\rm T}Cx$, with
\begin{equation*}
\begin{aligned}
\eta_\pm&=\langle Y^{1/2}\rangle\,\mathbb E_e[l_\pm]-\tfrac12\langle Y^{3/2}\rangle\,C_{u\pm},\qquad
C=\langle Y\rangle\,{\rm Cov}_e(l)-W_{zz},
\end{aligned}
\end{equation*}
where $Y^s$ is replaced by its mean over the tilted $\chi^2$ tail,
\begin{equation*}
\begin{aligned}\langle Y^s\rangle&=\frac{\int_t^\infty Y^{s+\frac q2-1}e^{-\frac12(1+a_q')Y}dY}{\int_t^\infty Y^{\frac q2-1}e^{-\frac12(1+a_q')Y}dY}\\
&=\Big(\frac{2}{1+a_q'}\Big)^s\frac{\Gamma(\frac q2+s,\,x_t)}{\Gamma(\frac q2,\,x_t)},\quad x_t=\tfrac12t(1+a_q') .\end{aligned}
\end{equation*}
With $P=I-C$, $\mu=P^{-1}\eta$, $s_k=[(P^{-1})_{kk}]^{1/2}$ and $\rho=(P^{-1})_{12}/(s_1s_2)$, completing the square gives
\begin{equation*}
\begin{aligned}
\mathbb E\big[e^{\eta^{\rm T}x+\frac12x^{\rm T}Cx}\big]&=4\int_{x>0}\frac{e^{-\frac12x^{\rm T}Px+\eta^{\rm T}x}}{2\pi}\,d^2x\\
&=4\,e^{\frac12\eta^{\rm T}P^{-1}\eta}\int_{x>0}\frac{e^{-\frac12(x-\mu)^{\rm T}P(x-\mu)}}{2\pi}\,d^2x\\
&=4\det(P)^{-\frac12}\,e^{\frac12\eta^{\rm T}P^{-1}\eta}\,\Phi_2\Big(\frac{\mu_1}{s_1},\frac{\mu_2}{s_2};\rho\Big),
\end{aligned}
\end{equation*}
with $\Phi_2$ the bivariate normal distribution function. Together,
\begin{equation}
\begin{aligned}
E_q^{(2)}(t)&=\det(R)^{-\frac12}\,e^{-t^2V_{uu}/8}\,(1+a_q')^{-\frac q2}\,\frac{\bar\Psi_q\big(t(1+a_q')\big)}{\bar\Psi_q(t)}\\
&\quad\times4\det(P)^{-\frac12}\,e^{\frac12\eta^{\rm T}P^{-1}\eta}\,\Phi_2\Big(\frac{\mu_1}{s_1},\frac{\mu_2}{s_2};\rho\Big).
\end{aligned}
\label{eq:g7}
\end{equation}
For $V_{uu}=C_{u\pm}=C_{\pm\pm'}=0$, $W_{zz}=0$ and $\langle Y^s\rangle=t^s$ it reduces to Eq.~(\ref{eq:g5}), since then $P=I$ and $4e^{\frac12|\eta|^2}\Phi(\eta_-)\Phi(\eta_+)=\prod_\pm2e^{\eta_\pm^2/2}\Phi(\eta_\pm)$. For long runs $P$ stops being positive definite ($q\geq41$ at $\varepsilon=0.032$, where $\pi_q^0<10^{-12}$); there we set $E_q=0$, which changes $P_{\mathcal K}$ by less than $10^{-7}$. All $p$ values against $\mathcal H_0^{\rm iid}$ in this paper use Eq.~(\ref{eq:g5}) with $E_q$ from Eq.~(\ref{eq:g7}). The result applies for $\tau\geq\tau_0$, where $\mathcal H_0^{\rm iid}$ is a valid null hypothesis (Sec.~\ref{sec:res_corr}).
 Random modes give $\gamma\simeq0$ and no shift; the highest modes give $\gamma(\ell)\simeq-(-1)^\ell\varepsilon$, $a_q<0$ and a slight increase. Figure~\ref{fig:tcut} compares Eq.~(\ref{eq:g5}) with $\mathcal H_0^{\rm iid}$ replicas for the lowest $n_\tau$ modes removed: the mean of $T$ falls from 23.7 without a cut to 22.1, 21.2 and 20.8 for $n_\tau=195$, 324 and 387, and Eq.~(\ref{eq:g5}) reproduces it. The mean, however, is not a sensitive test. Figure~\ref{fig:g2nd} therefore compares the survival function of the formula with that of $5\times10^5$ replicas, and we compare the fraction of replicas with $p<\alpha$ with $\alpha$ for $\alpha=0.05$--$10^{-4}$. With the exact or the second-order $E_q$ the $p$ values are calibrated within about two binomial errors down to $p=10^{-4}$, and the two agree with each other to better than 1\,\%. The first-order form gives 2--5\,\% too many rejections at $\alpha=0.05$ and 0.01, and its deficit in the tail survival grows with $t$ (Fig.~\ref{fig:g2nd}). Without the correction ($P_{\rm BC}$ only) the rejections are 3--50 times too few, so the correction is essential.

\end{itemize}

\FloatBarrier
\section{Additional discussion}
\label{app:autocorr}
\label{app:nulls}
\begin{figure*}[!p]
\centering
{\footnotesize (A) null hypothesis $\mathcal H_0^{\rm filt}$}\\[0.5mm]
\includegraphics[width=0.395\textwidth]{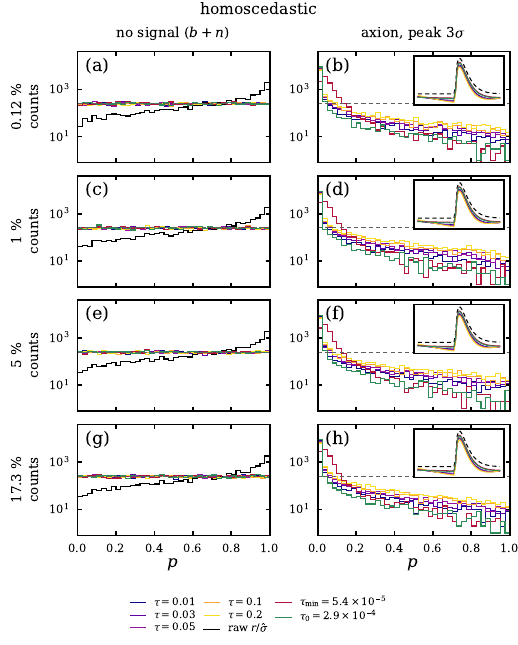}\hspace{3mm}
\includegraphics[width=0.395\textwidth]{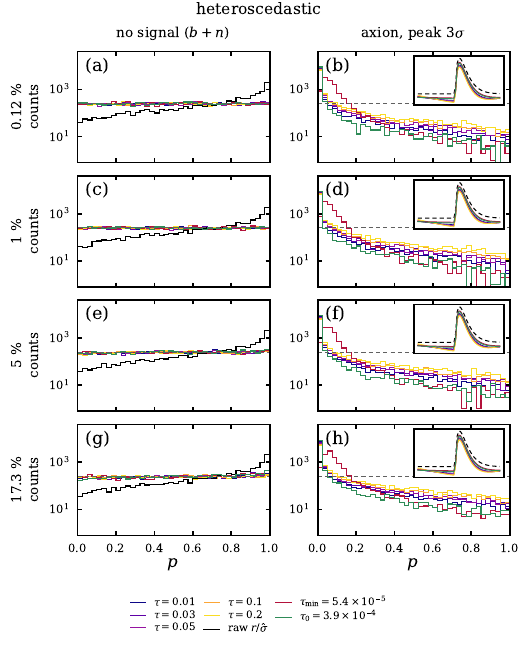}\\[1.5mm]
{\footnotesize (B) null hypothesis $\mathcal H_0^{\rm iid}$}\\[0.5mm]
\includegraphics[width=0.395\textwidth]{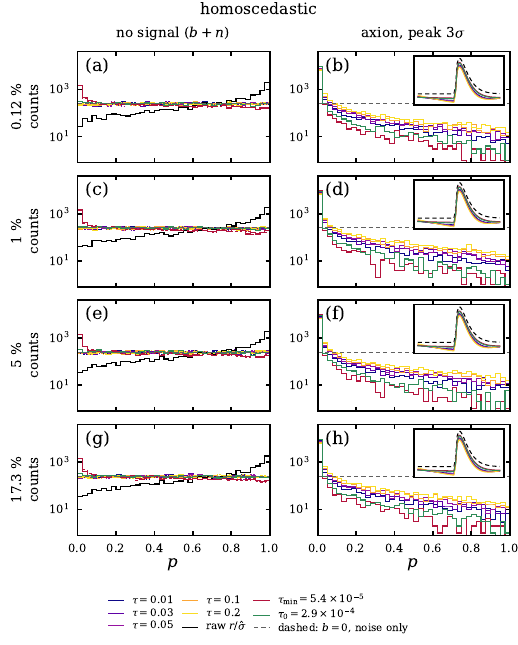}\hspace{3mm}
\includegraphics[width=0.395\textwidth]{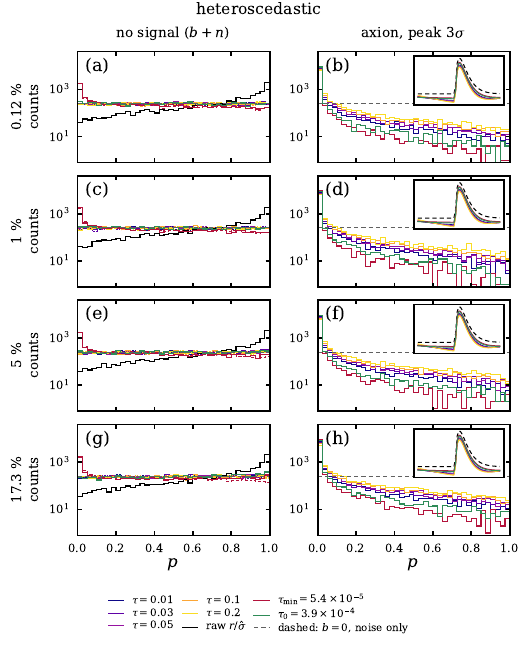}
\caption{The $p$ values under (A) $\mathcal H_0^{\rm filt}$ and (B) $\mathcal H_0^{\rm iid}$ for homoscedastic (left) and heteroscedastic noise (right) at the four noise levels (rows), without signal and with an axion line of peak $3\sigma_i$. \\. The insets show the line after filtering and whitening. Red lines correspond to $\tau_{\min}$, green lines to $\tau_0$ and thin lines to $\tau=0.01$--0.2, and black lines show the raw residual tested against i.i.d.\ noise. In (B), dashed lines show noise only ($b=0$). The dashed horizontal line marks a flat distribution.}
\label{fig:pvals}
\end{figure*}

{
\begin{itemize}
\item \textbf{Correlation from the removed modes.} Removing Fourier modes correlates even white noise; by the Wiener--Khinchin theorem
\begin{equation*}
\rho(\ell)=\frac{\sum_{f\in\mathcal M}w_f\cos(2\pi f\ell)}{\sum_{f\in\mathcal M}w_f},
\end{equation*}
with $w_f=2$ except for $f=0$ and the Nyquist mode. The fewer modes are removed, i.e.\ the smaller $\tau$, the smaller this correlation, so that ideally the whitened spectrum would be least correlated at the smallest $\tau$. No further linear transformation of the retained modes can remove it, since whitening can only rescale modes that are present~\citep{Kessy2018}; it is accounted for by $P_{\mathcal K}$ (\ref{app:tcut}).

\item \textbf{The minimum $\tau_{\min}$ and why it is not enough.} The whitened residual follows this correlation only for $\tau\geq\tau_{\min}$. Below $\tau_{\min}$ the boundary term of the finite spectrum dominates and the rms of the autocorrelation rises steeply, so that $\tau_{\min}$ is where the decreasing amplification of the boundary term meets the increasing correlation from the removed modes. Because $|G(f)|^2$ is fixed by the filter, $\tau_{\min}$ is the same for all noise levels and both noise models. The noise model matters only below $\tau_{\min}$, where the heteroscedastic spectrum has the lower rms, because the boundary term is formed by the noise at the two ends, where the heteroscedastic noise is small. The global rms, however, averages away the offset that the boundary term still leaves at the two ends at $\tau_{\min}$, and the SQUARES statistic is sensitive to exactly such an offset. The lower bound $\tau_0$ of \ref{app:tausafe} therefore follows from the filter and the fitted noise alone. It decreases with the SG degree, because a higher degree gives a steeper low-frequency cut-off, $|G(f)|^2\propto f^{2n+4}$, so that fewer retained modes lie where $|G(f)|$ is small; it grows slowly with the half-width and is larger for heteroscedastic noise (Fig.~\ref{fig:tau_safe_map}).

\item {\color{black}\textbf{Why $\tau_{\min}$ gives false positives under $\mathcal H_0^{\rm iid}$, more for heteroscedastic noise.} At $\tau_{\min}$ the boundary term of the finite spectrum (Sec.~\ref{sec:res_corr}) is still amplified on the weakest retained modes. It adds to $\mathbf c$ a slowly varying offset near the two ends of the spectrum. Such an offset keeps many consecutive bins on the same side of zero, so the runs become longer and $T$ becomes larger than for i.i.d.\ noise with the same modes removed, which has no such offset. Most of the falsely flagged runs therefore lie near the two ends of the spectrum. Instead of background the boundary term is the cause as noise only spectrum  ($b=0$) gives the same false-positive rate, and with a circular filter, for which the boundary term does not exist, the false-positive rate under $\mathcal H_0^{\rm iid}$ at $\tau_{\min}$ falls back to 5\,\%. The rate is higher for heteroscedastic noise because the noise is smaller near the ends of the spectrum, where the background is low. After the normalisation by $D=\mathrm{diag}(\widehat\sigma_i^{-1})$, the boundary term at the ends is therefore larger compared with the whitened noise, and the larger this ratio of boundary term to noise, the more spectra are falsely flagged. For $\tau\geq3\times10^{-4}$ the boundary term is removed together with the weakest modes, and both noise models give a false-positive rate of 3--5\,\% under both null hypotheses.}

\item \textbf{Comparison with the null reference.} Whether a threshold is adequate is decided by the comparison with the null hypothesis, not by the size of the correlation. The removed modes correlate the whitened spectra and the null spectra of $\mathcal H_0^{\rm iid}$ in the same way, so that this common part affects the distribution of $T$ for both alike and does not by itself produce small $p$ values. Figure~\ref{fig:corrdiff} therefore shows the difference between the two, computed with the same 160-bin blocks over the whole band. At small $\tau$ it is the large-scale pattern of the boundary term. Averaged over the band, homoscedastic and heteroscedastic noise give the same difference; the larger effect for heteroscedastic noise is confined to the ends of the band (\ref{app:tausafe}).

\item \textbf{The test against $\mathcal H_0^{\rm filt}$ detects background leakage .} Its null spectra are white noise with the fitted $\widehat\sigma_i$, processed by the same chain as the data (Fig.~\ref{fig:pipeline}). All effects of the processing on the noise, i.e.\ the correlation from the removed modes, the boundary term and the small error of $\widehat\sigma_i$, are therefore the same in the data and in the null spectra and do not change the $p$ values. The only parts of the data that the null spectra do not contain are a signal and the leaked background, so that without a signal an excess of small $p$ values measures the leakage directly. For our filter the false-positive rate agrees with 5\,\% within the binomial error, and the leakage has no visible effect. Under $\mathcal H_0^{\rm iid}$ an excess can also come from the processing, which happens at small $\tau$ even for noise only. Comparing the two tests therefore separates the two causes: an excess under $\mathcal H_0^{\rm iid}$ alone points to the processing, and an excess under $\mathcal H_0^{\rm filt}$ to leakage or a signal.

\item \textbf{$p$ values under both null hypotheses.}\label{sec:res_pvalues} Figure~\ref{fig:pvals} shows the $p$-value distributions for all four noise levels, both noise models and both null hypotheses, at six values of $\tau$ and at $\tau_0$. Under $\mathcal H_0^{\rm filt}$ the distributions without signal are flat for every $\tau$, and with the axion line they peak at $p\to0$; at $\tau_{\min}$ the detection drops, because the null distribution is broad at this threshold. Under $\mathcal H_0^{\rm iid}$ the distributions without signal are flat for large $\tau$, whereas at $\tau_{\min}$ about a fifth of the spectra are flagged, with background and for noise only alike, so that the processing itself creates spurious runs there. At $\tau_0$ the distributions without signal are flat for both noise models, all four levels and both null hypotheses, and the axion line is found more often than at any larger threshold. The homoscedastic and heteroscedastic columns agree: with the noise level estimated from the data, the pre-normalisation of Sec.~\ref{sec:whiten} whitens the heteroscedastic spectrum as well as the homoscedastic one.
\end{itemize}
}

\end{document}